\documentclass{article}
\usepackage[margin=1in]{geometry}
\usepackage{amsmath,amsfonts,amssymb,amsthm,latexsym}
\usepackage{mathtools}
\usepackage{enumitem}
\usepackage[T1]{fontenc}
\usepackage{lmodern}
\usepackage{microtype}
\usepackage[hidelinks]{hyperref}
\hypersetup{
  pdftitle={Fast Distributed (Delta+1)-Coloring with Near-Linear Total Communication},
  pdfauthor={Magn\'us M. Halld\'orsson and Amirhossein Janfaza}
}

\newtheorem{theorem}{Theorem}
\newtheorem{lemma}{Lemma}

\newtheorem{remark}{Remark}
\newtheorem{corollary}{Corollary}
\newtheorem*{restatedmain}{Theorem~\ref{thm:main}}
\newtheorem*{restatedchernoff}{Lemma~\ref{lem:acd-chernoff}}
\newtheorem*{restatedpcprogress}{Lemma~\ref{lem:pc-progress}}
\newtheorem*{restatedpchighslack}{Lemma~\ref{lem:pc-high-slack}}
\newcommand{\Sd}{S_{\mathrm{dense}}}
\newcommand{\Vs}{V_{\mathrm{sparse}}}
\newcommand{\Prob}{\mathbb{P}}
\newcommand{\E}{\mathbb{E}}
\newcommand{\ID}{\operatorname{ID}}
\newcommand{\CONGEST}{\mathsf{CONGEST}}
\newcommand{\LOCAL}{\mathsf{LOCAL}}
\newcommand{\ACD}{\textsc{NearLinearComputeACD}}
\newcounter{acdalgorithm}
\newenvironment{acdpseudocode}[1]{%
  \par\medskip\noindent\begin{minipage}{\linewidth}\small
  \refstepcounter{acdalgorithm}%
  \hrule\vspace{0.5em}%
  \textbf{Algorithm \theacdalgorithm.} #1\par\vspace{0.4em}\hrule\vspace{0.5em}
}{\vspace{0.3em}\hrule\end{minipage}\par\medskip}
\setlist[enumerate]{itemsep=0.3em,topsep=0.4em}
\newcommand{\polylog}{\operatorname{polylog}}
\allowdisplaybreaks[1]

\title{Fast Distributed $(\Delta+1)$-Coloring with Near-Linear Total Communication}
\author{Magnús M. Halldórsson\thanks{Department of Computer Science, Reykjavík University, Iceland.
Email: \texttt{mmh@ru.is}.}
\and
Amirhossein Janfaza\thanks{Department of Computer Science, Reykjavík University, Iceland.
Email: \texttt{amirhossein26@ru.is}.}}
\date{}

\begin{document}

\maketitle

\begin{abstract}
Fast randomized algorithms for $(\Delta+1)$-coloring in the $\CONGEST$ model
send messages over essentially every edge, so on a graph with $m$ edges their
total communication is $\Omega(m)$, which can be $\Theta(n\Delta)$. We show
that this is unnecessary. In the $KT_1$ variant of $\CONGEST$ with shared
randomness, every $n$-vertex graph can be $(\Delta+1)$-colored with high
probability using $\widetilde O(n)$ bits in total. The algorithm runs in
$O(\log^* n)$ rounds when $\Delta\ge\log^{2+\delta}n$ for a constant
$\delta>0$, and in $O(\log^3\log n)$ rounds otherwise, matching the algorithms
of Halld\'orsson, Nolin, and Tonoyan, which communicate on all edges. This
strengthens the answer, implicit in the distributed palette sparsification of
Flin et al., to the coloring question of Pai, Pandurangan, Pemmaraju, and
Robinson in the shared-randomness setting. %
Our contribution is the range $\Delta\ge C_\star\log^5 n$ for a
sufficiently large constant $C_\star$, where the graph can have
$\Theta(n^2)$ edges; for smaller $\Delta$ the graph has $\widetilde O(n)$
edges and existing algorithms already transmit $\widetilde O(n)$ bits. For
large $\Delta$, we compute an almost-clique decomposition with $O(n\log n)$
messages, let each cluster leader learn its full membership list and install
two-hop routes through distinct relays, and restrict every color trial to
edges on which color lists sampled with shared randomness intersect. Unlike
distributed palette sparsification, our algorithm also communicates outside
the sparsified graph, while keeping the total communication near-linear. %
\end{abstract}

\tableofcontents
\newpage

\section{Introduction}
\label{sec:introduction}

In the $(\Delta+1)$-coloring problem, every vertex of an $n$-vertex graph of
maximum degree $\Delta$ chooses one of $\Delta+1$ colors, and adjacent vertices
must choose different colors. It is a central symmetry-breaking problem of
distributed computing, and its round complexity has been studied since the work
of Linial~\cite{Lin92}. Simple randomized algorithms take $O(\log n)$
rounds~\cite{Lub86,Lin92}, and graph shattering led to sublogarithmic
randomized algorithms~\cite{BEPS16,HSS18,CLP20}. In the $\CONGEST$ model, where
each edge carries $O(\log n)$ bits per round, the first $\polylog\log n$-round
algorithm is due to Halld\'orsson, Kuhn, Maus, and Tonoyan~\cite{HKMT21}.
Halld\'orsson, Nolin, and Tonoyan~\cite{HNT21} color every graph in
$O(\log^3\log n)$ rounds, using the deterministic algorithm of~\cite{GK21} after
shattering~\cite[Theorems~2 and~4]{HNT21}, and every graph with
$\Delta\ge\log^{2+\delta}n$, for a constant $\delta>0$, in $O(\log^* n)$
rounds~\cite[Theorem~1 and Corollary~2]{HNT21}.
For a long time, the only lower bound was the $\Omega(\log^* n)$ bound for
coloring cycles~\cite{Lin92,Nao91}. Very recently, Balliu et al.~\cite{BBD26}
showed that randomized $O(\Delta)$-coloring needs
$\Omega(\min\{\log\Delta/\log\log\Delta,\log_\Delta\log n\})$ rounds, even in the
$\LOCAL$ model and even with shared randomness~\cite[Theorem~13]{BBD26}. As a
function of $n$ alone, this gives $\Omega(\sqrt{\log\log n/\log\log\log n})$
rounds~\cite[Corollary~14]{BBD26}. The bound concerns small degrees: it is
$O(1)$ when $\Delta\ge\log n$.

These fast algorithms send messages along essentially every edge in most
rounds. Their total communication is therefore $\Omega(m)$, where $m$ is the
number of edges, and $m$ can be $\Theta(n\Delta)$. The total number of messages
is a classical complexity measure in the $KT_1$ model, where every vertex knows
the identifiers of its neighbors. Awerbuch, Goldreich, Vainish, and
Peleg~\cite{AGVP90} showed that broadcast needs $\Omega(m)$ messages in this
model when algorithms only compare identifiers. King, Kutten, and
Thorup~\cite{KKT15} constructed spanning trees and minimum spanning trees with
$\widetilde O(n)$ messages by hashing identifiers, and Gmyr and
Pandurangan~\cite{GP18} traded messages against rounds for such global
problems.

For symmetry breaking, Pai, Pandurangan, Pemmaraju, and
Robinson~\cite{PPPR21} showed that comparison-based $(\Delta+1)$-coloring
algorithms send $\Omega(n^2)$ messages~\cite[Theorems~2.10 and~2.12]{PPPR21},
and that every algorithm sends $\Omega(n)$ messages~\cite[Theorem~2.17]{PPPR21};
the latter bound is proved for private randomness. %
They gave a $(\Delta+1)$-coloring algorithm with $\widetilde O(n^{1.5})$
messages and $\widetilde O(D+\sqrt n)$ rounds, where $D$ is the
diameter~\cite[Theorem~3.3]{PPPR21}. With shared randomness, they gave a
$(1+\varepsilon)\Delta$-coloring algorithm with $O(n\log^3n/\varepsilon^2)$
messages and $O(\log n/\varepsilon)$ rounds~\cite[Lemma~3.5 and
Theorem~3.8]{PPPR21}. Communication alone is not the right measure, however. By
conveying information through silence, every graph problem can be solved in
$KT_1$ with $\widetilde O(n)$ messages, but only in exponentially many rounds,
as observed in~\cite{PPPR21}. Pai et al.\ asked for $\widetilde
O(n)$-message algorithms for $(\Delta+1)$-coloring with polynomially many
rounds, and whether their algorithms can run in polylogarithmically many rounds
with the same message bounds~\cite[Section~5]{PPPR21}.

Palette sparsification~\cite{ACK19} shows how communication can be restricted.
If every vertex samples a small set of colors and uses only those, colors can
conflict only on edges whose samples intersect, and there are $\widetilde O(n)$
such edges. Flin, Ghaffari, Halld\'orsson, Kuhn, and Nolin~\cite{FGHKN23}
turned this into a distributed algorithm that runs on the sparsified graph and
computes a $(\Delta+1)$-coloring in $O(\log^2\Delta+\log^3\log n)$
rounds~\cite[Theorem~1]{FGHKN23}. Each vertex communicates with only
$O(\log^4n)$ neighbors there, so the algorithm sends $\widetilde O(n)$ messages;
this bound is implicit in~\cite{FGHKN23}. Flin et al.\ also showed that, in
the $\LOCAL$ model, every algorithm that runs on the sparsified graph and
colors it from the sampled lists needs $\Omega(\log\Delta/\log\log n)$ rounds,
even when the input is a $(\Delta+1)$-clique~\cite[Theorem~2; see Theorem~7
for the precise statement]{FGHKN23}. For $\Delta=n^{\Theta(1)}$, algorithms in
that setting thus need $\Omega(\log n/\log\log n)$ rounds, far more than
$O(\log^* n)$.

This raises the question that motivates this paper: can a network
$(\Delta+1)$-color itself with $\widetilde O(n)$ total communication as fast as
the fastest algorithms that communicate on all edges?

\subsection{Our results}
\label{sec:intro-results}

We answer this question in the shared-randomness $KT_1$ variant of $\CONGEST$,
defined in Section~\ref{sec:pre-model}.

\begin{theorem}[Main result]
\label{thm:main}
For every fixed $c\ge1$ and $\delta>0$, there is a randomized algorithm in the
shared-randomness $KT_1$-$\CONGEST$ model that, with probability at least
$1-n^{-c}$, computes a proper $[\Delta+1]$-coloring while using
$\widetilde O(n)$ total bits. Let $C_\star$ be a sufficiently large constant
depending on $c$. The algorithm runs in
\begin{enumerate}[label=(\roman*)]
\item $O(\log^* n)$ rounds if $\Delta\ge C_\star\log^5 n$;
\item $O(\log^* n)$ rounds if $\log^{2+\delta}n\le\Delta<C_\star\log^5 n$;
\item $O(\log^3\log n)$ rounds in all other cases.
\end{enumerate}
In case~(i) it is the algorithm of
Sections~\ref{sec:acd}--\ref{sec:finishing}; in cases~(ii) and~(iii) it runs
the algorithms of~\cite{HNT21}.
\end{theorem}

Our contribution is case~(i), the range $\Delta\ge C_\star\log^5 n$. There the graph may have $\Theta(n\Delta)$ edges,
as many as $\Theta(n^2)$, and our algorithm colors it in $O(\log^* n)$ rounds
while transmitting $\widetilde O(n)$ bits. For $\Delta<C_\star\log^5 n$ the
graph has $O(n\log^5 n)$ edges, and every $\CONGEST$ algorithm with
$\polylog(n)$ rounds transmits $\widetilde O(n)$ bits. In that range we use the
algorithms of~\cite{HNT21} unchanged (Section~\ref{sec:composition}). In
particular, with shared randomness, $\widetilde O(n)$ messages and
$\polylog\log n$ rounds are achievable together. For $(\Delta+1)$-coloring in
this model, distributed palette sparsification~\cite{FGHKN23} already answers
the question of~\cite[Section~5]{PPPR21} implicitly, with $\widetilde O(n)$
messages and $O(\log^2\Delta+\log^3\log n)$ rounds; our result strengthens
this answer by matching the round complexity of~\cite{HNT21}. %
Table~\ref{tab:intro-comparison} compares the result with previous algorithms.

\begin{table}[ht]
\centering
\small
\begin{tabular}{lllll}
\hline
Algorithm & Randomness & Colors & Rounds & Communication\\
\hline
\cite{HNT21} & private & $\Delta+1$ &
\begin{tabular}[t]{@{}l@{}}$O(\log^* n)$ if $\Delta\ge\log^{2+\delta}n$;\\
$O(\log^3\log n)$ otherwise\end{tabular} & $\Omega(m)$\\
\cite[Thm.~3.3]{PPPR21} & private & $\Delta+1$ & $\widetilde O(D+\sqrt n)$ &
$\widetilde O(n^{1.5})$ messages\\
\cite[Thm.~3.8]{PPPR21} & shared & $(1+\varepsilon)\Delta$ &
$O(\log n/\varepsilon)$ & $O(n\log^3n/\varepsilon^2)$ messages\\
\cite{FGHKN23} & shared & $\Delta+1$ & $O(\log^2\Delta+\log^3\log n)$ &
$\widetilde O(n)$ messages\\
Theorem~\ref{thm:main} & shared & $\Delta+1$ &
\begin{tabular}[t]{@{}l@{}}$O(\log^* n)$ if $\Delta\ge\log^{2+\delta}n$;\\
$O(\log^3\log n)$ otherwise\end{tabular} & $\widetilde O(n)$ bits\\
\hline
\end{tabular}
\caption{Randomized coloring algorithms and their total communication.
Messages have $O(\log n)$ bits, $D$ is the diameter, and $\delta>0$ is any
constant. The bound $\widetilde O(n)$ for~\cite{FGHKN23} is implicit there.}
\label{tab:intro-comparison}
\end{table}

\paragraph{No loss in rounds.}
In every degree range, our round complexity equals that of the algorithms
of~\cite{HNT21}, which communicate on all edges. Near-linear communication
thus costs nothing in rounds, asymptotically. Any future improvement of the
round complexity for $\Delta<C_\star\log^5 n$ carries over with
$\widetilde O(n)$ bits, since in that range every algorithm with $\polylog(n)$
rounds transmits $\widetilde O(n)$ bits.

\paragraph{Leaving the sparsified graph.}
For $\Delta=n^{\Theta(1)}$, our algorithm runs in $O(\log^* n)$ rounds with
near-linear communication, as in distributed palette sparsification, whereas
$\LOCAL$ algorithms that color the sparsified graph from the sampled lists need
$\Omega(\log n/\log\log n)$ rounds~\cite[Theorem~2]{FGHKN23}. Our algorithm
is not in the setting of that lower bound. Part of its communication leaves the
sparsified graph, for example in the decomposition and on the routes to the
leaders, and every vertex starts with more information: the identifiers of its
neighbors in $G$ and the shared random tape, from which it reconstructs the
sampled lists of its neighbors. %

\paragraph{Relation to the new lower bound.}
By~\cite[Corollary~14]{BBD26}, no algorithm colors every graph in
$O(\log^* n)$ rounds, whatever its communication. The hard instances have small
maximum degree, where communication is not the bottleneck. In the range where
communication matters, our algorithm runs in $O(\log^* n)$ rounds.

\paragraph{Results of independent interest.}
Two components may be useful elsewhere. %
 Theorem~\ref{thm:acd-main} computes
an almost-clique decomposition in $O(1)$ rounds with $O(n\log n)$ messages,
using private randomness only; the decomposition
of~\cite[Lemma~4.4]{FGHKN23} takes $O(\log\Delta)$ rounds.
Section~\ref{sec:acd-routing} lets every leader learn the complete membership
list of its almost-clique and install two-hop routes through distinct relays,
with $O(n\log^2 n)$ bits in total and without learning the edges inside the
almost-cliques.

\subsection{Model assumptions} %
\label{sec:intro-model}

\paragraph{Neighbor identifiers.}
$KT_1$ is the standard setting for message complexity below
$m$~\cite{AGVP90,KKT15,GP18,PPPR21}. In our algorithm, it lets a vertex find,
without communication, the neighbors whose sampled color lists intersect its
own.

\paragraph{Shared randomness.} %
All vertices read a common random tape; this is also called public randomness.
We use it in three ways: each vertex
reconstructs the color lists of its neighbors, probes and short reports use
shared random bits, and slack generation is simulated without messages
(Section~\ref{sec:technical-overview}). Distributed palette sparsification
makes the same assumption to identify the edges of the sparsified graph, or
alternatively uses an existential construction~\cite[Section~1.3 and
Appendix~C.3]{FGHKN23}. The $(1+\varepsilon)\Delta$-coloring
of~\cite[Theorem~3.8]{PPPR21} also uses shared randomness. Our decomposition
needs only private randomness. Shared randomness is known to reduce the round
complexity of some locally checkable problems in the $\LOCAL$
model~\cite{BGK25}. The lower bounds of~\cite{BBD26} hold even with shared
randomness~\cite[Theorem~13]{BBD26}, so they also apply to our model.

\subsection{Further related work}
\label{sec:intro-related}

\paragraph{Message complexity.}
Pai, Pandurangan, Pemmaraju, Riaz, and Robinson~\cite{PPPRR17} computed
2-ruling sets with $O(n\log^2 n)$ messages and proved an $\Omega(n^2)$ message
lower bound for maximal independent set in the $KT_0$ model. %
 Dufoulon, Pai, Pandurangan,
Pemmaraju, and Robinson~\cite{DPPPR24} studied the message complexity of exact
and approximate graph optimization problems. Ji and Pemmaraju~\cite{JP24}
constructed danners in the $KT_2$ model, with consequences for
$(\Delta+1)$-coloring there. In the $\LOCAL$ model, where messages are
unbounded, every $t$-round algorithm can be simulated in $O(t)$ rounds with
$O(t\cdot n^{1+\varepsilon})$ messages with high probability~\cite{BEIK19}.

\paragraph{Coloring with little communication in other models.}
Palette sparsification gives semi-streaming, sublinear-time, and massively
parallel algorithms for $(\Delta+1)$-coloring~\cite{ACK19}, and it extends to
other coloring problems~\cite{AA20}. When the edges are partitioned between two
players, $(\Delta+1)$-coloring has randomized communication complexity
$\Theta(n)$~\cite{FM24}, and $O(n)$ bits in expectation suffice in
$O(\log\log n\cdot\log\Delta)$ rounds~\cite{CMNS25}. When every vertex
broadcasts one $O(\log n)$-bit message per round to all its neighbors,
$(\Delta+1)$-coloring takes $O(\log^3\log n)$ rounds, and $O(\log^* n)$ rounds
when $\Delta\in\Omega(\log^3 n)$~\cite{FGHKN23b}. In our measure, such a
message counts once for every edge it crosses.

\subsection{Organization}
\label{sec:intro-organization}

Section~\ref{sec:technical-overview} gives an overview of the algorithm, and
Section~\ref{sec:preliminaries} fixes the model, notation, and tools.
Section~\ref{sec:acd} computes the almost-clique decomposition,
Section~\ref{sec:acd-routing} builds membership lists and routes,
Section~\ref{sec:preconditioning} performs the preconditioning,
Section~\ref{sec:finishing} colors the residual clusters, and
Section~\ref{sec:composition} proves Theorem~\ref{thm:main}. Some proofs are
deferred to Appendices~\ref{app:pre-probability}--\ref{app:fin-matching}.

\section{Technical overview}
\label{sec:technical-overview}

Our algorithm transmits $\widetilde O(n)$ bits in total and, when
$\Delta\ge C_\star\log^5 n$, runs in $O(\log^* n)$ rounds. On average a vertex
can thus afford only $\polylog(n)$ bits, although it must avoid the colors of
up to $\Delta$ neighbors. This section describes the algorithm at a high level
and points out its new ingredients. The model and notation are fixed in
Section~\ref{sec:preliminaries}, formal statements are in
Sections~\ref{sec:acd}--\ref{sec:composition}, and some proofs are deferred to
the appendices.

\paragraph{Two natural approaches and their limits.}
The first approach restricts communication to the edges on which colors can
actually conflict. Suppose that every color $v$ may ever try is drawn in
advance, using shared randomness, from a list of polylogarithmic size. Then
$v$ needs to talk only to the neighbors whose lists intersect its own. With
shared randomness and neighbor identifiers, $v$ finds these neighbors without
communication, and there are only $\widetilde O(n)$ such edges
(Lemma~\ref{lem:pre-sampled-edges}). This is the communication pattern of
palette sparsification~\cite{ACK19,FGHKN23}, and the same principle underlies
the $(1+\varepsilon)\Delta$-coloring of~\cite[Section~3.2]{PPPR21}. As recalled
in Section~\ref{sec:introduction}, however, $\LOCAL$ algorithms that color the
sparsified graph from the sampled lists cannot run in $O(\log^* n)$ rounds when
$\Delta=n^{\Theta(1)}$~\cite[Theorem~2]{FGHKN23}. %

The second approach centralizes, but with near-linear communication it meets
four obstacles. In the fastest high-degree algorithms, a
leader coordinates the color choices inside its almost-clique~\cite{HNT21}, and
palette sparsification colors each almost-clique through a matching between its
vertices and their sampled colors~\cite{ACK19}. Three of these obstacles
concern communication. A vertex does not know which of its
neighbors belong to its almost-clique, and a leader does not know the members
that are not adjacent to it. Collecting one message from every member requires
two-hop routes that do not overload a common relay. Finally, the leader does
not know the edges inside its almost-clique and cannot afford to learn them. A
fourth obstacle concerns correctness: colors chosen inside one almost-clique
may conflict with colors chosen at the same time in neighboring almost-cliques.
Flin et al.~\cite[Section~2.1]{FGHKN23} point out that, for this reason,
learning the topology of an almost-clique does not by itself yield a coloring
algorithm.

\paragraph{Our approach.}
We combine the two approaches: every color trial communicates only on edges
where sampled color lists intersect, and all coordination inside an almost-clique
goes through its leader. This coordination uses an infrastructure that we build with
near-linear communication: every member learns its cluster identifier and its
leader, every leader learns its complete membership list, and fixed two-hop
routes through distinct relays let the leader gather one packet from, or send
one packet to, every member in two rounds. The leader can then operate its
almost-clique almost as if it were a single node. All of this communication is
sparse, but part of it leaves the sparsified graph: the routes to
the leaders are not edges of the sparsified graph, and in the decomposition,
sampled vertices and label holders send messages to all their neighbors, which
is why it takes only $O(1)$ rounds. With this communication structure, and with
the initial knowledge provided by $KT_1$ and shared randomness, the algorithm
lies outside the setting of the lower bound of~\cite[Theorem~2]{FGHKN23}.

A step of palette isolation
(Section~\ref{sec:fin-pruning}) removes the fourth obstacle. After it, no
conflict between different clusters is possible, and each leader colors its
cluster by a local computation.

\paragraph{The three stages.}
For $\Delta\ge C_\star\log^5n$ the algorithm has three stages, summarized in
Table~\ref{tab:overview-stages}; Section~\ref{sec:acd-routing} provides the
routing primitives used by all of them. The decomposition partitions the
vertices into a sparse part and almost-cliques with leaders. Preconditioning
colors all sparse vertices and enough dense vertices that the uncolored
vertices form residual clusters: each has at most $(1+\varepsilon)\Delta$
vertices, and each member has at least $(1-\varepsilon)\Delta$ neighbors in
its cluster but only $O(\Delta/\log n)$ uncolored neighbors in other
clusters, for a small constant $\varepsilon>0$. Finishing colors the residual
clusters. For $\Delta<C_\star\log^5n$ the graph has $\widetilde O(n)$ edges,
and we use the algorithms of~\cite{HNT21} (Section~\ref{sec:composition}).

\begin{table}[ht]
\centering
\begin{tabular}{llll}
\hline
Stage & Result & Rounds & Total bits\\
\hline
Almost-clique decomposition & Theorem~\ref{thm:acd-main} & $O(1)$ & $O(n\log^2n)$\\
Preconditioning & Theorem~\ref{thm:preconditioning} & $O(\log^*n)$ & $O(n(\log n)^5(\log^*n)^3)$\\
Finishing & Theorem~\ref{thm:fin-main} & $O(1)$ & $O(n\log^3n)$\\
\hline
\end{tabular}
\caption{The stages of the algorithm for $\Delta\ge C_\star\log^5 n$. The
preconditioning bound includes the construction of membership lists and routes
for the original and the residual clusters.}
\label{tab:overview-stages}
\end{table}

\subsection{Almost-cliques as single nodes}

\paragraph{Decomposition with $O(n\log n)$ messages.}
Our starting point is the constant-round decomposition of Halld\'orsson, Kuhn,
Maus, and Tonoyan~\cite[Section~9.1]{HKMT21}. It samples each vertex with
probability $p$ and decides whether two sampled vertices $u,v$ are similar by
counting the common neighbors that forward the identifier of $u$ to $v$. Two
quantities must concentrate: sampled neighborhoods, of size about $p\Delta$,
and the number of reports for two similar vertices, about $1/p$. The choice
$p=1/\sqrt\Delta$ in~\cite[Algorithm~7]{HKMT21} balances them. Before
verification, every message of the algorithm is sent by or to a sampled
vertex, so we take $p=\Theta(\log n/\Delta)$ instead. Both scales remain
$\Omega(\log n)$ when $\Delta=\Omega(\log^2n)$, and sampling, gossip, and
label proposals cost $O(n\log n)$ messages (Section~\ref{sec:acd-messages}).
The second change concerns verification. Each label holder $w$ learns the size
of its class from unit counts, which adopters send to a relay that proposed
$w$ and the relays add up. It then queries its own neighbors once. Only
classes of size close to $\Delta$ send queries, so verification costs $O(n)$
messages. A single internal-degree test suffices because adoption already makes
every member similar to $w$ (Lemma~\ref{lem:acd-leader}); hence the degree of
$w$ inside its class bounds the degree of every member inside it
(Lemma~\ref{lem:acd-verification}). The label holders serve as leaders in the
later stages.

\paragraph{A recurring tool: short reports on known candidates.}
Several steps share one situation: the leader already knows a short list of
candidates, computed from shared randomness and data it holds, and it must
learn which of them are adjacent to a given member. Sending these neighbors one
identifier at a time could put many messages on a single route. Instead, the
member sends one short report: the XOR of shared random codewords assigned to
its adjacent candidates. The leader knows the candidate list, and random
codewords are linearly independent with high probability, so the report
determines the adjacent candidates exactly (Lemma~\ref{lem:pre-rank}). Its
length depends on the number of candidates, not on the degree of the member.
The use of XOR to identify edges with few messages goes back to King, Kutten,
and Thorup~\cite{KKT15}; see also the linear graph sketches of~\cite{AGM12}. We
use such reports to learn sampled relay edges
(Lemma~\ref{lem:acd-balanced-routing}) and to find anti-edges when building
colorful matchings (Section~\ref{sec:fin-colorful}).

\paragraph{Membership lists.}
A leader learns its neighbors in its cluster by querying them once; the hard
part is the members that are not adjacent to it. There are few of
them, a small fraction of $\Delta$, but the leader has no candidate list for them.
Lemma~\ref{lem:acd-membership} relies on the fact that each such member is
adjacent to almost all of the leader's neighbors in the cluster, and works in
the spirit of non-adaptive group testing~\cite{DH00}. Every identifier has a
shared random pattern of $O(\log n)$ positions, spread over the leader's
neighbors. A member probes the neighbors at which its pattern has positions,
and each neighbor of the leader reports the union of the patterns that reached
it. The leader then tests every identifier of the universe against the reports.
A member finds almost all positions of its pattern in the reports, because it
is adjacent to almost all of the leader's neighbors. Any other identifier finds
only a small fraction, because its pattern is independent of the reports and
each report merges the patterns of few members. A threshold between the two
cases is correct for all identifiers with high probability. The construction
takes four rounds and $O(n\log^2n)$ bits; testing all identifiers is local
computation.

\paragraph{Routes through distinct relays.}
To gather one packet from every member, the members not adjacent to the leader
must use distinct relays; otherwise many packets would cross a single relay
edge. Lemma~\ref{lem:acd-balanced-routing} therefore looks for a matching that
saturates these members in the bipartite graph between them and the leader's
neighbors in the cluster. Each such member is adjacent to almost all of the
leader's neighbors, and there are few such members, so
Hall's condition holds with room to spare. It still holds after keeping each
potential relay edge independently with probability $\Theta(\log n/\Delta)$,
which leaves each member only $O(\log n)$ candidate relays. The leader knows
the candidates of each relay, since it knows the membership list and the shared
coins, but not which candidates are actual neighbors of that relay; each relay
tells it with one short report. The leader computes a matching locally and
installs the routes. Afterwards, a gather or a scatter takes two rounds and
$O(n)$ messages in total, and every directed edge carries at most one packet
per round on every random outcome. Lemma~\ref{lem:acd-concentrated-routing}
extends the construction to a few vertices that hold many packets. Building
lists and routes costs $O(n\log^2n)$ bits. We build them for the original
almost-cliques and again for the residual clusters
(Lemma~\ref{lem:pc-residual-setup}).

\subsection{Preconditioning in \texorpdfstring{$O(\log^*n)$}{O(log* n)} rounds}

\paragraph{Goal and outline.}
The finishing stage needs each uncolored vertex to have only
$O(\Delta/\log n)$ uncolored neighbors in other clusters, whereas the
decomposition may leave a constant fraction of $\Delta$. The preconditioning
of~\cite[Theorem~3 and Appendix~B.2]{FGHKN23} achieves such a bound, and we
keep its classification. A dense vertex is marked when it has many neighbors
in other almost-cliques. An almost-clique with few marked vertices is
\emph{retained} (introverted in~\cite{FGHKN23}); its unmarked core is
protected, stays uncolored, and becomes a residual cluster. Every other
almost-clique is \emph{removed} (extroverted in~\cite{FGHKN23}) and colored entirely.

We reach $O(\log^*n)$ rounds with the tools of the high-degree algorithm of
Halld\'orsson, Nolin, and Tonoyan~\cite{HNT21}: multi-color trials, a leader
for each removed almost-clique, outliers, and a synchronized color trial.
The order of operations is outlined in Section~\ref{sec:pc-coloring-order}.
The vertices colored first have effective slack $\Omega(\Delta)$
(Lemma~\ref{lem:pc-two-phases}): sparse vertices from their sparsity, marked
vertices of retained cliques from the protected cores, and unmarked
vertices of removed cliques from their inactive marked neighbors. The
marked vertices of removed cliques have slack only proportional to their
sparsity, which may be only of order $\Delta/\log n$, while their degrees may
be $\Theta(\Delta)$. A synchronized trial reduces their internal degrees
before the last multi-trial call. The new difficulty is to implement every
step with near-linear communication.

\paragraph{Color trials on intersecting lists, with exact availability.} %
Every color that a vertex may adopt during preconditioning is drawn in advance
from a list sampled with shared randomness. The list consists of sub-lists: one color for slack generation, one
ordered sub-list for each trial iteration, and one sub-list for the synchronized
trial, of polylogarithmic total length. Two observations make these sub-lists
sufficient for multi-color trials that are uniform over current palettes.
First, availability is exact and cheap. A neighbor $u$ can hold a color of the
current sub-list of $v$ only if that sub-list intersects the list of $u$, because
every permanent color of $u$ comes from its own list. By querying exactly
these neighbors, $v$ learns in two rounds which entries of its sub-list lie in its
current palette, without ever learning the palette. Second, the first $k$
available entries of the sub-list are $k$ independent uniform samples from the
current palette, and the sub-list contains enough available entries because the
slack is large (Section~\ref{sec:pc-implementation}). Each vertex can therefore
run the multi-color trials of~\cite[Lemma~1]{HNT21} with exactly the
distribution the analysis requires.

All messages travel on
list-intersecting edges, of which there are $\widetilde O(n)$
(Lemma~\ref{lem:pre-sampled-edges}). Conflicts are resolved by identifier
(Lemma~\ref{lem:pc-progress}), so offers flow only from higher to lower
identifiers. An offer is sent only as its intersection with the receiver's
sub-list, encoded by positions in that sub-list. Since the slack is at least of order
$\log^4 n$, such an intersection is rarely nonempty, and an $O(\log n)$-bit
packet suffices with high probability. The schedule of
Lemma~\ref{lem:pc-high-slack} is fixed in advance, so vertices never measure
or broadcast their degrees.

For comparison, the shared-randomness algorithm
of~\cite[Lemma~3.7 and Theorem~3.8]{PPPR21} lets a vertex check only the
neighbors that may have chosen the same color, for single trials over the
whole color space; this suffices when $\varepsilon\Delta$ extra colors are
available. The $\CONGEST$ multi-trials of~\cite[Section~5]{HNT21} use
representative hash functions and send their encoded offers to all neighbors.
Our trials are uniform over current palettes, offer up to $O(\log n)$ colors,
and communicate only on list-intersecting edges.

\paragraph{Slack generation without messages.}
Slack generation~\cite[Lemma~6.1]{HKMT21} is a single random color trial. With
shared randomness and neighbor identifiers, each vertex computes the
activation and the proposed color of every neighbor, and hence its own
outcome, locally. The trial costs no messages. We run it virtually on all
vertices, including the protected cores, but install the resulting colors only
outside the cores. Lemma~\ref{lem:pc-virtual} shows that this can only
increase effective slack relative to the vertices being colored. The cores
thus remain uncolored for the finishing stage, while every other vertex
receives the slack that the trial would have provided.

\paragraph{Leaders of near-minimum sparsity.}
In~\cite[Section~3]{HNT21}, the leader of an almost-clique is a vertex of
minimum anti-degree, and outliers are vertices whose neighborhoods differ much
from that of the leader. In each removed almost-clique we instead choose
as leader an uncolored marked vertex of approximately minimum sparsity. Its
estimated sparsity sets a common scale: every other candidate has sparsity at
least a constant fraction of it. Sparsity is estimated by sampling paths of
length two. A vertex $v$ queries random neighbors, each returns a random entry
of its neighbor list padded to length $\Delta$, and $v$ checks membership in
$N(v)$, which it knows under $KT_1$ (Lemma~\ref{lem:pc-sparsity-estimates}).
The overlap of $N(v)$ with the neighborhood of the leader is estimated in the
same way, by asking sampled neighbors whether they are adjacent to the leader.
Each vertex probes only polylogarithmically many neighbors. The resulting
main sets have $\Omega(\Delta)$ vertices, their members have sparsity of the
order of the common scale, and each outlier has $\Omega(\Delta)$ neighbors in
its main set, which provide temporary slack while the outliers are colored
(Lemma~\ref{lem:pc-main-set}).

\paragraph{A synchronized trial with candidates from sampled sub-lists.}
The synchronized color trial of~\cite[Algorithm~5 and Lemma~6]{HNT21} gives
the members of a main set distinct colors of the leader's palette, through a
uniformly random injection. A member keeps its candidate if it is available
and no external neighbor tries it. A member lacks only few of the leader's
available colors and has only few external neighbors, both of the order of the
common scale, so only that many members fail
(Lemma~\ref{lem:pc-syn-progress}).

For sparse conflict checks, each candidate
must also lie in the synchronized sub-list of its vertex. The leader must therefore
produce a uniformly random injection supported on these sub-lists. It first checks
that the bipartite graph between the main set and the leader's palette given
by the sub-lists has a matching saturating the main set; by Hall's theorem this
holds with high probability (Lemma~\ref{lem:pc-syn-existence}). It then scans
the members in identifier order and gives each the first entry of its sub-list
that still extends to a saturating matching of the remaining members. This
deterministic rule commutes with every permutation of the leader's palette,
and the law of the sub-lists is invariant under these permutations. The output law
is therefore invariant under all these permutations, which act transitively on
the injections, so it is uniform (Lemma~\ref{lem:pc-syn-assignment}).
Uniformity comes from symmetry, without sampling a random matching. The leader
computes the assignment locally and sends the candidates along the routes;
availability and conflicts are then checked on list-intersecting edges.

\subsection{Finishing at the leaders}

\paragraph{Palette isolation.}
The finishing stage samples fresh color sets for every vertex, with
$O(\log n)$ colors in total per vertex (Lemma~\ref{lem:pre-fin-sampling}),
and first isolates the residual clusters from each other.
Before any color is chosen, each residual vertex removes from its sampled sets
every color in the finishing list of an uncolored neighbor in another residual
cluster, and every permanent color of a colored neighbor. Since
preconditioning leaves each vertex only $O(\Delta/\log n)$ such external
neighbors, external lists remove only a small fraction of the colors, and the
admissible palette keeps almost all of them (Lemma~\ref{lem:fin-retention}).
In return, a color of an admissible sampled palette can never conflict across
clusters. Each residual cluster can therefore be colored independently of all
others, and its leader can compute the coloring alone. This removes the
obstacle to centralization noted in~\cite[Section~2.1]{FGHKN23}. Isolation is
affordable only because of preconditioning: with a constant fraction of
$\Delta$ external neighbors, each holding $\Theta(\log n)$ sampled colors,
external lists could remove all colors. Isolation takes two rounds on
list-intersecting edges and on notification edges from colored vertices, and
$O(n\log^3n)$ bits. The members then send their admissible sampled palettes to
the leader as bit masks, one packet each.

\paragraph{Colorful matchings without the edges of the cluster.}
A residual cluster may have more than $\Delta+1$ vertices, so its members
cannot all receive distinct colors. As in~\cite{ACK19,FGHKN23}, the leader
first builds a colorful matching: vertex-disjoint anti-edges with distinct
colors, each in the admissible sampled palettes of both endpoints.
Theorem~\ref{thm:fin-colorful} gives one whose size is a large constant
multiple of the average anti-degree of the cluster, which is what the final
step needs. The leader knows all sampled palettes but not the edges of $G[C]$,
so anti-edges must be discovered by communication.

For high average anti-degree we use the singleton proposals
of~\cite[Algorithm~8]{FGHKN23}: in each phase, a vertex whose sample for that
phase is a single admissible unused color proposes it. A class of vertices
proposing the same color has only $O(\log n)$ members
(Lemma~\ref{lem:pre-fin-sampling}). Vertices with the same singleton sample
recognize each other from shared randomness, so one exchange on
list-intersecting edges tells each active vertex its neighbors in its class.
It then sends the leader one short report on its class, from which the leader
recovers every anti-edge inside every class. A constant number of phases
suffices, by the progress bound of Lemma~\ref{lem:fin-high-progress}.

For low average anti-degree, a \emph{record} is a nonadjacent pair of members
together with a color in the admissible sampled palettes of both; pairwise
compatible records form a colorful matching. For each member $v$, the leader
computes its candidates: the members of larger identifier that share an
admissible sampled color with $v$, each paired with such a color. The vertex
$v$ counts the candidates whose member is adjacent to it, after one exchange of
palette masks on list-intersecting edges, and the leader subtracts this count
from the number of candidates to obtain the number of records owned by $v$:
non-edges are counted without listing non-neighbors. The leader selects owners
holding $O(\log^3n)$ records in total, recovers their records from short
reports on the candidates, gathers them with
Lemma~\ref{lem:acd-concentrated-routing}, and selects records greedily. A
second-moment argument shows that every maximal colorful matching in the full
low-case sample is large enough (Lemma~\ref{lem:fin-low-maximal}). The greedy
choice therefore needs no further structure; and if enough records were
recovered, enough compatible ones exist because each record conflicts with
only $O(\log^2n)$ others.

\paragraph{The final palette matching.}
The leader then colors the set $U_C$ of members of $C$ not covered by the
colorful matching. It needs a matching that assigns every member of $U_C$ a distinct color of
its final admissible sampled palette, avoiding the colors of the colorful
matching. By Hall's theorem, this is a condition on every subset of $U_C$.
Assadi, Chen, and Khanna~\cite[Section~3.3]{ACK19} prove a statement of this
type for palette sparsification.

Two features of our setting require a new
argument. First, palette isolation removes the lists of external neighbors,
which correlates the palettes of different members of $C$.
Lemma~\ref{lem:fin-hall-one-color} handles this color by color. A fixed color
is removed at a member only by external neighbors that sampled it, and each
external vertex has only $O(\Delta/\log n)$ neighbors in $C$, by the guarantee
of preconditioning applied at that vertex. Hence a color is missing from the
union of the final palettes of a fixed set with probability exponentially
small in the number of its members that could use it, independently across
colors. Second, the colorful matching was chosen from the samples. It uses
only the sets sampled for the matching, so it is independent of the final sets
(Theorem~\ref{thm:fin-colorful}). Small sets in Hall's condition are handled
conditionally on the matching, and large sets by an expansion bound that holds
simultaneously for all sets (Lemma~\ref{lem:fin-hall-large}), proved with an
exponential moment and a convexity estimate. Lemma~\ref{lem:fin-hall} combines
the two. The leader computes the palette matching locally and sends the final
colors along the routes in two rounds.

\subsection{Comparison with previous algorithms} %
Compared with distributed palette sparsification~\cite{FGHKN23}, we share the
sampled palettes, the classification of almost-cliques, and the colorful
matchings, but not the confinement to the sparsified graph. There,
almost-cliques are colored by augmenting trees on the sparsified graph in
$O(\log^2\Delta)$ rounds. Here the decomposition takes $O(1)$ rounds instead of
$O(\log\Delta)$, preconditioning takes $O(\log^*n)$ rounds instead of
$O(\log\Delta+\log\log n)$, and each residual cluster is isolated and colored
by its leader in $O(1)$ rounds. Compared with the high-degree algorithms
of~\cite{HKMT21,HNT21}, we follow the same template, consisting of a
decomposition, slack generation, leaders and outliers, a synchronized trial,
and multi-color trials. We replace each of its steps that communicates on all
edges: the decomposition by sampling at rate $\Theta(\log n/\Delta)$ with
verification at the label holder, slack generation by a virtual trial,
multi-color trials by list-restricted trials with exact availability, the
synchronized trial by candidates from sampled sub-lists with exact uniformity, and
aggregation inside almost-cliques by routes through distinct relays.

\section{Preliminaries}
\label{sec:preliminaries}

\subsection{Model and basic notation}
\label{sec:pre-model}

The communication network is a simple graph $G=(V,E)$ with
$n\ge2$ vertices and maximum degree $\Delta$.
Every vertex initially knows $n$, $\Delta$, its own unique identifier, and
the identifiers of its neighbors; this is the $KT_1$ assumption.
Vertex identifiers belong to a known universe $\mathcal I$ of size
at most $n^{a_{\mathrm{ID}}}$, for a fixed constant
$a_{\mathrm{ID}}\ge1$.
All vertices have free access to a common random tape independent of
the input graph. Disjoint portions of this tape supply the independent
random choices specified below, including choices indexed by identifiers.
Local computation is unrestricted.
In each synchronous round, each directed edge can carry
$O(\log n)$ bits. We count all transmitted bits, including probes,
replies, and forwarded packets; an $O(\log n)$-bit packet is also
called a message. Colored vertices continue to participate in
communication.
Unless stated otherwise, our algorithms assume $KT_1$ and shared randomness.

Write $N(v)$ for the open neighborhood of $v$, $d(v)=|N(v)|$,
and $G[X]$ for the subgraph induced by $X\subseteq V$.
For a positive integer $k$, write $[k]=\{1,\ldots,k\}$, and put
$Q=[\Delta+1]$.
All logarithms are base two, except for $\ln$ and exponential tail
bounds written with base $e$. We use $\ell=\lceil\log n\rceil$;
thus $\log n\le\ell\le2\log n$ for $n\ge2$.
The iterated logarithm $\log^* n$ counts the applications of the
base-two logarithm needed to obtain a value at most one.
The notation $\widetilde O(n)$ suppresses factors polynomial in
$\log n$. Expectations and probabilities are over the random choices of the algorithm, with the input graph fixed.

\paragraph{Failure probabilities and constants.}
Fix a desired failure exponent $c\ge1$. A statement holds
\emph{with high probability} if its failure probability is at most
$n^{-c}$, after choosing its constants sufficiently large.
When polynomially many events or several subroutines must succeed,
we choose their constants for a larger exponent before taking a
union bound. Constants in $O(\cdot)$ may depend on $c$ and the fixed
accuracy parameters, but not on $n$ or $\Delta$.
Different stages and invocations use disjoint portions of the random
tape. Sampling constants and degree thresholds with different roles
retain separate names; their required inequalities are specified
where they are used.

\paragraph{Ideal execution and conditioning.} %
\label{par:pc-ideal-history}
We analyze an \emph{ideal execution}: the combinatorial process of color
trials, matchings, and structural decisions in which every message is
delivered. The implementation agrees with it unless a sampled sub-list is too
short, an encoding exceeds its size cap, or a construction fails; we bound
these events separately. Conditioning on the \emph{ideal history} before a
step fixes the input graph, the colors assigned so far, and the structural
choices and measurements already made, and hence the current participants
and their available palettes. It fixes neither the random samples of the
current or later steps nor the communication transcript; any further
exposure within a step is stated where it occurs. Vertices may read later
parts of the shared tape, but only to decide where to send messages: no
coloring decision depends on the samples of a later step. Likewise,
conditioning on the palettes outside a fixed cluster means conditioning on the
raw sampled lists of the vertices outside it, not on their admissible palettes
or on later decisions that may depend on samples inside the cluster. Such
conditioning does not reveal the fresh samples inside the cluster;
Appendix~\ref{app:fin-high} states the local conditioning used in the
finishing stage. %

\subsection{Dense neighborhoods and almost-cliques}
\label{sec:pre-acd}

For $\gamma\in(0,1)$, vertices $u,v$ are \emph{$\gamma$-similar} if
$|N(u)\cap N(v)|\ge(1-\gamma)\Delta$. They are
\emph{$\gamma$-friends} if they are also adjacent. Define
\[
 R_\gamma(v)=\{u\in N(v):|N(u)\cap N(v)|\ge(1-\gamma)\Delta\}.
\]
A vertex is \emph{$\gamma$-dense} if
$|R_\gamma(v)|\ge(1-\gamma)\Delta$.
For parameters $\alpha,\theta\in(0,1)$, an
\emph{$(\alpha,\theta)$-almost-clique decomposition} is a partition
\[
 V=\Vs\mathbin{\dot\cup}D_1\mathbin{\dot\cup}\cdots
                   \mathbin{\dot\cup}D_k
\]
such that $\Vs$ contains no $\theta$-dense vertex and
\begin{equation}
 (1-\alpha)\Delta\le|D_i|\le(1+\alpha)\Delta,
 \qquad |N(v)\cap D_i|\ge(1-\alpha)\Delta\quad(v\in D_i).
 \label{eq:pc-input}
\end{equation}
We call $\Vs$ the sparse part and the $D_i$ the original
almost-cliques. A vertex belonging to an original almost-clique is
called dense. If $U_{\mathrm p}$ is the uncolored set after the
partial coloring produced by preconditioning, the residual part of
$D_i$ is $D_i\cap U_{\mathrm p}$. We discard empty residual parts
and relabel the nonempty ones as $C_1,\ldots,C_t$. Thus each $C_i$
is precisely the part of its corresponding original almost-clique
that remains uncolored after preconditioning. A generic residual
cluster is denoted by $C$, and its leader, a designated member of $C$, by
$\ell_C$. %

For $v\in C$, an \emph{anti-neighbor} is a distinct vertex of $C$
not adjacent to $v$. An \emph{anti-edge} is an unordered pair of
distinct nonadjacent vertices, and $\overline E(C)$ is the set of
anti-edges in $C$. Define the anti-degree and average anti-degree by
\[
 a_C(v)=|C|-1-|N(v)\cap C|,
 \qquad \bar a_C=\frac1{|C|}\sum_{v\in C}a_C(v).
\]
Thus $|\overline E(C)|=|C|\bar a_C/2$.
The external degree of $v$ relative to $C$ is $|N(v)\setminus C|$.
For an original almost-clique $D_i$, we also use the more restricted
quantity
\begin{equation}
 e_D(v)=\left|N(v)\cap\bigcup_{j\ne i}D_j\right|
 \quad(v\in D_i).
 \label{eq:pc-dense-external}
\end{equation}
It counts neighbors in other original almost-cliques and excludes
sparse vertices, which preconditioning will color.

\subsection{Palettes, slack, and sparsity}
\label{sec:pre-slack}

A proper partial coloring $\chi$ assigns colors in $Q$ to some
vertices, with different colors on adjacent colored vertices.
Write $U$ for its uncolored set and
\[
 \Psi(v)=Q\setminus\{\chi(u):u\in N(v)\setminus U\}
\]
for the currently available palette. Its size is denoted by $L_v$
when needed.
The \emph{slack} at an uncolored vertex is
$\sigma(v)=|\Psi(v)|-|N(v)\cap U|$.
For a fixed set $A$ whose uncolored vertices are being processed,
define the \emph{effective slack}
\[
 \sigma_A(v)=|\Psi(v)|-|N(v)\cap A\cap U|.
\]
The vertices of $U\setminus A$ are inactive for this coloring step;
they may still assist in communication. In particular,
$\sigma_V(v)=\sigma(v)$.

The \emph{sparsity} of a vertex, always measured in the original
graph rather than the current uncolored subgraph, is
\begin{equation}
 \zeta_v=\frac{\binom\Delta2-|E(G[N(v)])|}{\Delta}.
 \label{eq:pre-sparsity}
\end{equation}
Given prescribed color lists at the vertices of $C$, a
\emph{colorful matching} is a family of vertex-disjoint anti-edges
assigned pairwise distinct colors, each belonging to the prescribed
lists of both endpoints. Assigning a pair's color to its two
endpoints saves one color for that pair.

\subsection{Structural facts about slack, density, and sparsity}
\label{sec:pre-structure}

\begin{lemma}[Effective slack]
\label{lem:pre-slack}
For every uncolored vertex $v$ in a proper partial $Q$-coloring,
\begin{equation}
 \sigma_A(v)\ge1+|N(v)\cap(U\setminus A)|.
 \label{eq:pc-temporary-slack}
\end{equation}
While only vertices of a fixed set $A$ are colored, effective slack
relative to $A$ never decreases at a vertex left uncolored.
\end{lemma}
\begin{proof}
Colored neighbors remove at most one color each, so
\[
 |\Psi(v)|\ge\Delta+1-|N(v)\setminus U|
            \ge |N(v)\cap U|+1,
\]
where the second inequality uses $d(v)\le\Delta$. Subtracting
$|N(v)\cap A\cap U|$ gives the inequality.
When a neighbor in $A$ is colored, the participating degree decreases
by one and the palette size decreases by at most one. Coloring a
nonneighbor has no effect on either quantity.
This proves monotonicity.
\end{proof}

\begin{lemma}[Elementary almost-clique bounds]
\label{lem:pre-cluster-bounds}
Let $0<\alpha<1$, and suppose a nonempty set $C$ satisfies
$|C|\le(1+\alpha)\Delta$ and
$|N(v)\cap C|\ge(1-\alpha)\Delta$ for every $v\in C$.
Then
\[
 |C|\ge(1-\alpha)\Delta+1,\qquad
 a_C(v)\le2\alpha\Delta-1,\qquad
 |N(v)\setminus C|\le\alpha\Delta.
\]
For any $u,v\in C$,
\[
 |N(u)\cap N(v)\cap C|\ge(1-3\alpha)\Delta.
\]
\end{lemma}
\begin{proof}
A vertex has at most $|C|-1$ neighbors inside $C$, proving the
size bound. Subtract its internal degree from $|C|-1$ and from
$d(v)\le\Delta$ to obtain the next two bounds. Finally, intersect
$N(u)\cap C$ and $N(v)\cap C$ inside $C$; their intersection has
size at least $2(1-\alpha)\Delta-(1+\alpha)\Delta$.
\end{proof}

\begin{lemma}[Friends of a dense vertex are dense]
\label{lem:acd-dense-friends}
Let $\gamma\in(0,1/2)$ and let $v$ be $\gamma$-dense.
Then every vertex of $R_\gamma(v)$ is $2\gamma$-dense.
Furthermore, any two vertices of $R_\gamma(v)$ are $2\gamma$-similar.
\end{lemma}

\begin{proof}
For $w,z\in R_\gamma(v)$, both $N(w)\cap N(v)$ and $N(z)\cap N(v)$
have size at least $(1-\gamma)\Delta$. Since $|N(v)|\le\Delta$,
\[
 |N(w)\cap N(z)|\ge(1-2\gamma)\Delta.
\]
Also, $R_\gamma(v)\subseteq N(v)$ and
$|R_\gamma(v)|\ge(1-\gamma)\Delta$, so
\[
 |N(w)\cap R_\gamma(v)|\ge(1-2\gamma)\Delta.
\]
Every vertex in this intersection is adjacent and $2\gamma$-similar to
$w$. Hence $w$ has at least $(1-2\gamma)\Delta$ $2\gamma$-friends.
\end{proof}

\begin{lemma}[Neighborhood identities and sparsity comparison]
\label{lem:pre-sparsity-comparison}
For every vertex $w$,
\[
 \sum_{v\in N(w)}\bigl(\Delta-|N(v)\cap N(w)|\bigr)
 =\Delta\bigl(2\zeta_w+1-(\Delta-d(w))\bigr).
\]
For any vertices $u,v$, the sparsity comparison
of~\cite[Observation~1]{HNT21} is
\[
 \zeta_v\le\zeta_u+|N(u)\setminus N(v)|.
\]
\end{lemma}
\begin{proof}
Put $d_w=d(w)$ and $m_w=|E(G[N(w)])|$. For each $v\in N(w)$,
the quantity $|N(v)\cap N(w)|$ is the degree of $v$ inside
$G[N(w)]$. Every edge of this induced graph contributes once at
each endpoint. Therefore
\[
 \sum_{v\in N(w)}|N(v)\cap N(w)|=2m_w.
\]
There are $d_w$ summands in the asserted identity, so its left-hand
side is $\Delta d_w-2m_w$. By the definition of sparsity,
\[
 2m_w=\Delta(\Delta-1)-2\Delta\zeta_w.
\]
Substitution gives
\begin{align*}
 \Delta d_w-2m_w
 &=\Delta d_w-\Delta(\Delta-1)+2\Delta\zeta_w\\
 &=\Delta\bigl(2\zeta_w+1-(\Delta-d_w)\bigr),
\end{align*}
which proves the identity, including the correction for a vertex
whose degree is smaller than $\Delta$.

For the comparison, put $A=N(u)$, $B=N(v)$, and $X=A\setminus B$.
Delete the vertices of $X$ from $G[A]$. Each deleted vertex is
incident to at most $\Delta$ edges, so at most $\Delta|X|$ edges
are removed in total. This remains an upper bound if an edge has
both endpoints in $X$, since counting it twice only overestimates
the loss. The surviving graph is $G[A\cap B]$, which is an
induced subgraph of $G[B]$. Consequently,
\[
 |E(G[B])|\ge |E(G[A\cap B])|
             \ge |E(G[A])|-\Delta|X|.
\]
Replacing the edge counts by
$\binom\Delta2-\Delta\zeta_v$ and
$\binom\Delta2-\Delta\zeta_u$, respectively, and canceling
$\binom\Delta2$ yields
\[
 -\Delta\zeta_v\ge-\Delta\zeta_u-\Delta|X|.
\]
Since $\Delta\ge1$, rearranging and dividing by $\Delta$ gives
$\zeta_v\le\zeta_u+|N(u)\setminus N(v)|$.
\end{proof}

\begin{lemma}[Sparsity lower bounds] %
\label{lem:pc-sparsity}
Let $V=\Vs\mathbin{\dot\cup}D_1\mathbin{\dot\cup}\cdots
\mathbin{\dot\cup}D_k$ be an $(\alpha,\theta)$-almost-clique
decomposition with $0<\alpha<1/2$, $0<\theta<1$, and
$\theta\Delta\ge4$. Every vertex $v\in D_i$ satisfies
$\zeta_v\ge(1-2\alpha)e_D(v)$, and every $v\in\Vs$ satisfies
$\zeta_v\ge\theta^2\Delta/16$.
\end{lemma}
\begin{proof}
If $v\in D_i$ and $u\in D_j\cap N(v)$ with $j\ne i$, then
$u$ has at most $\alpha\Delta$ neighbors outside $D_j$.
It is consequently nonadjacent to at least $(1-2\alpha)\Delta$
vertices of $N(v)\cap D_i$. Summing over these $e_D(v)$ neighbors
counts distinct missing edges in $N(v)$. Dividing by $\Delta$ proves
the first assertion.

For the second, put $d=|N(v)|$. If
$d<(1-\theta/2)\Delta$, then
\[
 \zeta_v\ge
 \frac{\binom\Delta2-\binom d2}{\Delta}
 =\frac{(\Delta-d)(\Delta+d-1)}{2\Delta}
 \ge\theta\Delta/8\ge\theta^2\Delta/16.
\]
Otherwise, because $v$ is not $\theta$-dense, more than
$\theta\Delta/2$ of its neighbors $u$ satisfy
$|N(u)\cap N(v)|<(1-\theta)\Delta$.
Each such $u$ has more than $\theta\Delta/2-1\ge\theta\Delta/4$
nonneighbors in $N(v)\setminus\{u\}$, taking $\theta\Delta\ge4$.
Every missing edge is counted at most twice. There are therefore at
least $\theta^2\Delta^2/16$ missing edges, proving the claim.
\end{proof}

\subsection{Parameters and sampled color lists}
\label{sec:pre-sampling}

The full algorithm uses a fixed accuracy parameter
$0<\varepsilon\le\varepsilon_0$, where $\varepsilon_0$ is a
sufficiently small absolute constant with $\varepsilon_0<1/4000$.
Choose $\varepsilon_0$ small enough for the density estimates
and colorful-matching guarantees used below.
The explicit restriction $\varepsilon_0<1/4000$ ensures that the
interval for $K_{\mathrm{mat}}$ below is nonempty.
Its stage parameters are related by
\[
 \psi=\varepsilon/270,\qquad
 \alpha=\varepsilon/10=27\psi,\qquad
 \theta=\varepsilon/1080=\psi/4.
\]
The decomposition algorithm is also stated for a general
$\psi\in(0,1/80)$; in that standalone statement it uses
$\alpha=27\psi$ and $\theta=\psi/4$ and returns an
$(\alpha,\theta)$-decomposition. This range is sufficient for
the label-agreement and verification inequalities in its
correctness proof.
The full algorithm's choice $\psi=\varepsilon/270$ lies in this
range automatically. Routing uses a density parameter
$\varepsilon_{\mathrm r}$, set to $\alpha$ for original almost-cliques
and to $\varepsilon$ for residual clusters.
Preconditioning uses $\eta=\lceil C_\eta\log n\rceil$ for a fixed
constant $C_\eta>0$. The working threshold for the residual external
degree is
\begin{equation}
 e_0=\Delta/\eta.
 \label{eq:pre-working-threshold}
\end{equation}
The degree thresholds $C_{\mathrm{pre}}$, $C_0$, and $C_\star$ belong, respectively,
to the preconditioning theorem, the finishing stage, and the final
composition. They are chosen after the sampling constants they must
accommodate. Local counters, active sets, and test thresholds are
defined at their point of use.

\paragraph{Preconditioning lists.}
For fixed schedule parameters $r,k_{\max}$ and slack lower bound
$s_0>0$, reserve the following shared random objects for every vertex,
including vertices that will later be inactive. The values of these
parameters are fixed in Section~\ref{sec:preconditioning} before
the associated random choices are used.
The virtual slack-generation trial has a uniform color $P_{1,0}(v)\in Q$
and an independent activation indicator of mean $1/20$; the color
is sampled even when the vertex does not activate.
For each scheduled ordered-trial iteration $t\in[r]$, let the ordered sub-list be
\begin{equation}
 P_{1,t}(v)=(c_{t,1}(v),\ldots,c_{t,J}(v)),\qquad
 J=\left\lceil C_J\frac{\Delta+1}{s_0}(k_{\max}+\ell)\right\rceil,
 \label{eq:pc-list-size}
\end{equation}
where the entries are independent uniform samples from $Q$, with
replacement. Independently reserve an ordered synchronized sub-list
$P_{1,\mathrm{syn}}(v)$ with
$J_{\mathrm{syn}}=\lceil C_{\mathrm{syn}}\ell\rceil$ such samples.
These sub-lists are sampled independently for each vertex and each sub-list
index. They are independent of the structural probes and decomposition.
The constants $C_J$ and
$C_{\mathrm{syn}}$ are chosen for the required failure exponent;
$C_{\mathrm{syn}}$ may also depend on $\alpha$.
Define the \emph{preconditioning list} of $v$, the union of these sub-lists, and its
deterministic size cap by %
\begin{equation}
 \begin{gathered}
 P_1(v)=\{P_{1,0}(v)\}\cup P_{1,\mathrm{syn}}(v)
                              \cup\bigcup_{t=1}^r P_{1,t}(v),\\
 M=1+rJ+J_{\mathrm{syn}},\qquad |P_1(v)|\le M.
 \end{gathered}
 \label{eq:pc-pool-size}
\end{equation}
In set operations a list denotes its distinct entries; its order
and repetitions are retained for sampling and selection. Shared
randomness and neighbor IDs let each vertex reconstruct its neighbors'
sampled color lists locally. Independence refers to the original sampling law,
without conditioning on colors selected later.

\paragraph{Finishing lists.}
Fix the partial coloring and residual clusters before sampling fresh
lists for Section~\ref{sec:finishing}. Choose a fixed target-size
constant $K_{\mathrm{mat}}$ satisfying
\[
 4\le K_{\mathrm{mat}}<\frac1{1000\varepsilon}.
\]
Define
\[
 T=\lceil5000K_{\mathrm{mat}}\rceil,\qquad \beta=C_\beta\log n.
\]
Here $T$ is the number of high average anti-degree matching phases,
and $\beta$ is the threshold separating the high and low anti-degree
ranges in their analysis. In particular, $T$ is a constant independent
of $n$ and $\Delta$.
For every vertex $v$, let $P_{2,1}(v),\ldots,P_{2,T}(v),P_{2,*}(v),P_{2,F}(v)$
be Bernoulli color sets: each color of $Q$ is included independently,
with probabilities
\begin{equation}
 p_i=\frac1{4\Delta},\qquad
 p_*=\frac{\gamma\beta}{\Delta},\qquad
 p_F=\frac{C_F\log n}{\Delta}.
 \label{eq:pre-fin-sampling-rates}
\end{equation}
The color-inclusion trials, indexed by vertex $v$, color $c'$, and
sample index $j$, are mutually independent. They are also independent
of every preconditioning random choice.
Here $P_{2,i}$ serves the high anti-degree matching phases, $P_{2,*}$ the
low anti-degree routine, and $P_{2,F}$ the final palette matching.
These lists are used under $\Delta\ge C_0\log^4 n$, with $C_0$
large enough that the probabilities are at most one.
The constants $\gamma,C_\beta,C_F$ are fixed before sampling.
Define the \emph{finishing list} of $v$ and the probability that it contains
a fixed color $c'$ by
\[
 P_2(v)=\bigcup_{j\in[T]\cup\{*,F\}}P_{2,j}(v),\qquad
 q=\Prob[c'\in P_2(v)]
   =1-(1-p_F)(1-p_*)\prod_{i=1}^T(1-p_i).
\]
The marginal $q$ is the same for all vertices and colors.
For a fixed color, membership in $P_2(v)$ is the union of its
membership events in the $T+2$ sampled color sets. The union bound,
which does not require independence, therefore gives
\begin{equation}
 \begin{aligned}
 q\Delta
 &\le\Delta\left(\sum_{i=1}^T p_i+p_*+p_F\right)\\
 &=T/4+(\gamma C_\beta+C_F)\log n\\
 &\le a_{\mathrm{fin}}\log n,
 \qquad a_{\mathrm{fin}}=T/4+\gamma C_\beta+C_F.
 \end{aligned}
 \label{eq:pre-q-bound}
\end{equation}
The last inequality uses $\log n\ge1$; all terms defining
$a_{\mathrm{fin}}$ are constants. This explains why
$q\Delta=O(\log n)$ even though $P_2(v)$ combines several sampled color sets.
Lemma~\ref{lem:pre-fin-sampling} uses $L=\lceil C_L\log n\rceil$
to bound the sum of the sizes of the sampled color sets at each vertex
and the multiplicity of each color.
The constant $C_L$ is chosen after the finishing sampling constants,
and may be enlarged so that $q\Delta\le L$.

At the start of finishing, let $\Psi_0(v)$ be the available palette
of the fixed partial coloring. For $v\in C$, write
$N_{\mathrm{ext}}(v)$ for its uncolored neighbors in other residual
clusters, and define
\begin{equation}
 A(v)=\Psi_0(v)\setminus\bigcup_{u\in N_{\mathrm{ext}}(v)}P_2(u),
 \qquad S_j(v)=P_{2,j}(v)\cap A(v).
 \label{eq:fin-pruning}
\end{equation}
Thus $A(v)$ is a full admissible palette, and $S_j(v)$ is the admissible
sampled palette obtained from $P_{2,j}(v)$. Already colored neighbors forbid
their actual colors through $\Psi_0(v)$; uncolored external neighbors forbid
their finishing lists $P_2(u)$. The preconditioning lists
$P_1(u)$ do not enter this isolation rule. The first
stage, Section~\ref{sec:acd}, uses vertex and communication samples
but no sampled color lists.

\subsection{Communication on list-intersecting edges} %
\label{sec:pre-comm-edges}

For any family of sampled color lists $\mathcal R=(R(v))_{v\in V}$, define
\begin{equation}
 \widetilde{E}(\mathcal R)=\{uv\in E:R(u)\cap R(v)\ne\varnothing\}.
 \label{eq:pre-sampled-edges}
\end{equation}
These are the edges on which colors from the lists can conflict.
We write $\widetilde{E}_{\mathrm{pre}}=\widetilde{E}(P_1)$ and
$\widetilde{E}_{\mathrm{fin}}=\widetilde{E}(P_2)$ for the two stages.
If a partial coloring $\chi$ is fixed before the lists are sampled,
let $W=\operatorname{dom}(\chi)$ and also define the directed
notification edges
\begin{equation}
 \widetilde{F}_\chi(\mathcal R)
 =\{(u,v):uv\in E,\ u\in W,\ \chi(u)\in R(v)\}.
 \label{eq:pre-notification-edges}
\end{equation}
The sender can test $\chi(u)\in R(v)$ from $v$'s ID and the shared
tape. The count includes messages to already colored neighbors.
A permanent color may lie outside its owner's fresh list.
For finishing, abbreviate
$\widetilde{F}_\chi(P_2)$ by $\widetilde{F}_\chi$.

Lemma~\ref{lem:pre-sampled-edges} below gives a common bound for
these edge sets. In preconditioning, $J=O(\eta\ell)$ and
$M=O(\eta\ell\log^* n)$ by Section~\ref{sec:pc-implementation}.
Since $\eta=\Theta(\log n)$, the degree threshold
$\Delta\ge C_{\mathrm{pre}}\log^5 n$ of Theorem~\ref{thm:preconditioning} ensures
$M\le\Delta+1$ for sufficiently large $C_{\mathrm{pre}}$.
A union bound over the $M$ draws gives
$\Prob[c'\in P_1(v)]\le M/(\Delta+1)$ for each color $c'\in Q$.
It follows that, with high probability,
\begin{equation}
 \max_v\deg_{\widetilde{E}_{\mathrm{pre}}}(v)=O(M^2+\ell),\qquad
 |\widetilde{E}_{\mathrm{pre}}|=O\bigl(n(M^2+\ell)\bigr).
 \label{eq:pre-pre-edge-bound}
\end{equation}
For finishing, Lemma~\ref{lem:pre-fin-sampling} bounds all finishing
list sizes by $L$, and~\eqref{eq:pre-q-bound} gives $q\Delta\le L$
after choosing $C_L$ sufficiently large. Hence, with high probability,
\begin{equation}
 \begin{gathered}
 \max_v\deg_{\widetilde{E}_{\mathrm{fin}}}(v)=O(L^2+\ell),\qquad
 |\widetilde{E}_{\mathrm{fin}}|=O\bigl(n(L^2+\ell)\bigr),\\
 \max_{u\in W}\deg^+_{\widetilde{F}_\chi}(u)=O(\ell),\qquad
 |\widetilde{F}_\chi|=O(n\ell).
 \end{gathered}
 \label{eq:pre-fin-edge-bound}
\end{equation}
These estimates apply to the sampled lists as drawn and therefore
bound the size and degrees of any subsets of the displayed edge sets,
including subsets chosen later from the samples.

\begin{lemma}[Sizes and multiplicities of finishing samples]
\label{lem:pre-fin-sampling}
Fix a family of disjoint clusters of size at most
$(1+\varepsilon)\Delta$, independently of the finishing lists.
For every desired exponent $c\ge1$ and sufficiently large $C_L$,
with probability at least $1-n^{-c}$,
\begin{equation}
 \begin{gathered}
 \sum_j|P_{2,j}(v)|\le L\quad(v\in V),\\
 |\{u\in C:c'\in P_2(u)\}|\le L,\qquad
 |\{u\in N(v):c'\in P_2(u)\}|\le L
 \quad(C,v,c').
 \end{gathered}
 \label{eq:fin-sampling-event}
\end{equation}
The sum ranges over $j\in[T]\cup\{*,F\}$, and colors range over $Q$.
In particular, $|P_2(v)|\le L$ for every vertex.
With $a_{\mathrm{fin}}$ from~\eqref{eq:pre-q-bound}, it suffices to take
\[
 C_L\ge\max\{2e^2a_{\mathrm{fin}},\ (c+4)\ln2\}.
\]
This choice also ensures $q\Delta\le L$.
\end{lemma}
\begin{proof}
We bound each quantity in~\eqref{eq:fin-sampling-event} by a sum
of independent Bernoulli variables, and then take a union bound.
For a fixed vertex $v$, let
\[
 X_v=\sum_j|P_{2,j}(v)|
     =\sum_{j}\sum_{c'\in Q}\mathbf 1_{\{c'\in P_{2,j}(v)\}}.
\]
All indicators in this sum are independent, even when they refer
to the same color in sets with different indices $j$. Thus, by
\eqref{eq:pre-q-bound} and $\Delta+1\le2\Delta$,
\[
 \E[X_v]=(\Delta+1)\sum_jp_j %
 \le2a_{\mathrm{fin}}\log n.
\]
For a fixed color $c'$, membership in the union $P_2(u)$ has
probability $q$ and is independent across vertices $u$.
Consequently, the cluster and neighborhood multiplicities are
binomial variables, with respective means at most
\[
 (1+\varepsilon)\Delta q\le2a_{\mathrm{fin}}\log n,
 \qquad \Delta q\le a_{\mathrm{fin}}\log n.
\]
Here the clusters are fixed before sampling and $\varepsilon<1$.
No independence between different multiplicity counts is needed.

Let $Y$ be any one of these quantities and write $\mu=\E[Y]$. %
If $\mu=0$, the claimed bound is deterministic. Otherwise,
$L\ge e^2\mu$ by the stated choice of $C_L$. The exponential
upper-tail Chernoff estimate gives
\[
 \Prob[Y>L]\le\Prob[Y\ge L]
 \le\left(\frac{e\mu}{L}\right)^L
 \le e^{-L}\le n^{-(c+4)}.
\]
For completeness, the middle estimate follows by applying Markov's
inequality to $e^{tY}$ with $t=\ln(L/\mu)$ and using
$\E[e^{tY}]\le\exp(\mu(e^t-1))$. %
There are $n$ sample-size counts, at most $n|Q|$ cluster--color
counts, and $n|Q|$ neighborhood--color counts. Since $|Q|\le n$,
their total is at most $3n^2$. The probability that any bound fails
is therefore at most
\[
 3n^2n^{-(c+4)}=3n^{-(c+2)}\le n^{-c}
 \qquad(n\ge2).
\]
Finally, $|P_2(v)|\le X_v$, and
$q\Delta\le a_{\mathrm{fin}}\log n\le L$ by
\eqref{eq:pre-q-bound} and $C_L\ge a_{\mathrm{fin}}$.
\end{proof}

\begin{lemma}[Communication edges from independent sampled lists]
\label{lem:pre-sampled-edges}
Let $\mathcal R=(R(v))_{v\in V}$ be random subsets of $Q$,
independent across vertices, and suppose that
\[
 \Prob[c'\in R(v)]\le\rho
 \quad(v\in V,\ c'\in Q)
\]
for some $\rho\in[0,1]$. No independence within an individual
list is required. Let $B\ge0$ be deterministic and suppose
\[
 \Prob[\max_v|R(v)|>B]\le\tau.
\]
For every $c\ge1$, set $h=3\ln(2n^{c+1})$. With probability at
least $1-\tau-n^{-c}$,
\begin{equation}
 \begin{gathered}
 \max_v\deg_{\widetilde{E}(\mathcal R)}(v)
       \le2\Delta\min\{1,\rho B\}+h,\\
 |\widetilde{E}(\mathcal R)|\le\frac n2
                \bigl(2\Delta\min\{1,\rho B\}+h\bigr).
 \end{gathered}
 \label{eq:pre-generic-edge-bound}
\end{equation}
If a partial coloring $\chi$ is fixed independently of these lists,
then, with the same probability, simultaneously
\begin{equation}
 \max_{u\in\operatorname{dom}(\chi)}
       \deg^+_{\widetilde{F}_\chi(\mathcal R)}(u)\le2\Delta\rho+h,
 \qquad |\widetilde{F}_\chi(\mathcal R)|\le n(2\Delta\rho+h).
 \label{eq:pre-generic-notification-bound}
\end{equation}
An empty maximum is interpreted as zero. In particular, using
$O(\log n)$-bit packets on these edges for $t$ rounds costs
$O(t\log n)$ times the displayed edge bounds in total bits.
\end{lemma}
\begin{proof}
Fix $v$ and expose only its own list $R(v)=S$, with $|S|\le B$.
For a neighbor $u$, a union bound over the colors in $S$ gives
\[
 \Prob[R(u)\cap S\ne\varnothing\mid R(v)=S]
 \le\min\{1,\rho|S|\}\le\min\{1,\rho B\}.
\]
The intersection indicators for different neighbors are independent
under this exposure, because their lists are independent.
Thus the conditional expected degree is at most
$\mu_*=\Delta\min\{1,\rho B\}$.
For any sum $Z$ of independent indicators of mean at most $\mu_*$,
the upper-tail Chernoff bound implies
\[
 \Prob[Z>2\mu_*+h]\le e^{-h/3}
                         =\frac1{2n^{c+1}}.
\]
Indeed, for a positive mean $\mu\le\mu_*$, the additive deviation
is at least $\mu+h$, and the exponent
$\min\{(\mu+h)^2/\mu,\mu+h\}/3$ is at least $h/3$.
If the mean is zero, the assertion is deterministic.
Averaging over $S$ and taking a union bound over $v$ bounds the
probability of a degree violation together with $|R(v)|\le B$
by $n^{-c}/2$. Importantly, we have conditioned on only one list,
not on the event that all list sizes are bounded.

For a fixed colored vertex $u$, its notification count is a sum
of independent indicators indexed by all its neighbors $v$.
Each indicator tests $\chi(u)\in R(v)$ and has probability at most
$\rho$, since $\chi$ was fixed before sampling. Its mean is at
most $\Delta\rho$. The same tail bound and a union bound over $u$
give failure probability at most $n^{-c}/2$ for the notification
degree bounds. Combining these two estimates with the size-failure
probability $\tau$ proves the simultaneous probability claim.
The edge-count bounds follow by summing degrees (and dividing by
two for the undirected graph). Summing the packet costs proves the
last assertion, with a fixed number of packets per direction per round.
\end{proof}

\begin{corollary}[Size of the sampled communication edge sets] %
\label{cor:pre-edge-sets}
Let $P_1$ and $P_2$ be sampled as above, with $M\le\Delta+1$ and
$M=\polylog(n)$. Let $\chi$ be the partial coloring fixed before
sampling the fresh finishing lists $P_2$. With high probability,
\[
 \left|\widetilde{E}_{\mathrm{pre}}\cup
       \widetilde{E}_{\mathrm{fin}}\cup\widetilde{F}_\chi\right|
 =O\bigl(n(M^2+L^2+\ell)\bigr)=\widetilde O(n).
\]
The bound also applies when each directed notification is identified
with its underlying undirected edge.
\end{corollary}
\begin{proof}
Apply Lemma~\ref{lem:pre-sampled-edges} to $P_1$ with $B=M$,
$\rho=M/(\Delta+1)$, and $\tau=0$ to obtain
\eqref{eq:pre-pre-edge-bound}. For $P_2$, condition on the preceding
history, which fixes $\chi$ and preserves the independent sampling
law of the finishing lists. Apply the lemma with $B=L$ and $\rho=q$,
using Lemma~\ref{lem:pre-fin-sampling} to bound the size-failure
probability. Since $q\Delta\le L$, this gives
\eqref{eq:pre-fin-edge-bound}. Taking each bound with failure
exponent $c+2$ and applying a union bound shows that the three
cardinality bounds hold simultaneously with probability at least
$1-n^{-c}$.

The union has size at most the sum of those cardinalities. Since
$L=O(\ell)$ and $M=\polylog(n)$ by hypothesis, the resulting bound is
$\widetilde O(n)$.
\end{proof}

\subsection{Probabilistic tools}
\label{sec:pre-probability}
\label{sec:acd-concentration}

We use the following form of Lemma~A.1 of~\cite{HKMT21}.
The proof is in Appendix~\ref{app:pre-probability}.

\begin{lemma}[Generalized Chernoff bound]
\label{lem:acd-chernoff}
Let $X_1,\ldots,X_r\in\{0,1\}$, let $X=\sum_{i=1}^r X_i$, and let
$q\in[0,1]$.
\begin{enumerate}[label=(\roman*)]
  \item If, for every $i$ and every history of positive probability,
  \[
    \Prob[X_i=1\mid X_1=x_1,\ldots,X_{i-1}=x_{i-1}]\ge q,
  \]
  then, for every $\xi\in(0,1)$,
  \[
    \Prob[X\le(1-\xi)qr]\le \exp(-\xi^2qr/2).
  \]
  \item If, for every $i$ and every history of positive probability,
  \[
    \Prob[X_i=1\mid X_1=x_1,\ldots,X_{i-1}=x_{i-1}]\le q,
  \]
  then, for every $\xi>0$,
  \[
    \Prob[X\ge(1+\xi)qr]
       \le \exp\bigl(-\min\{\xi^2,\xi\}qr/3\bigr).
  \]
\end{enumerate}
\end{lemma}

\begin{lemma}[Bounded differences; {\cite{McD89}}]
\label{lem:pre-bounded-differences}
Let $\xi_1,\ldots,\xi_m$ be independent random variables and
$W=f(\xi_1,\ldots,\xi_m)$. Suppose that replacing only the $j$th
input changes $f$ by at most $a_j$. If $\sum_j a_j^2>0$, then,
for every $t>0$,
\[
 \Prob[W\le\E[W]-t]\le %
       \exp\!\left(-\frac{2t^2}{\sum_{j=1}^m a_j^2}\right),
 \qquad
 \Prob[W\ge\E[W]+t]\le %
       \exp\!\left(-\frac{2t^2}{\sum_{j=1}^m a_j^2}\right).
\]
\end{lemma}

This bounds fluctuations of a function of independent choices when
no one choice has much influence. The function need not be a sum of
independent indicators. If all sensitivities are zero, the function
is constant on the support and both strict deviation events are
impossible.

\begin{lemma}[Independent binary sketches]
\label{lem:pre-rank}
Let $z_1,\ldots,z_s$ be independent uniform vectors in
$\mathbb F_2^b$. Then
\begin{equation}
 \Prob[z_1,\ldots,z_s\text{ are linearly dependent}]
 \le(2^s-1)2^{-b}<2^{s-b}.
 \label{eq:acd-rank-bound}
\end{equation}
When the columns are independent, the XOR of an unknown subset
uniquely determines that subset and can be decoded by linear algebra.
\end{lemma}
\begin{proof}
For each fixed nonempty subset of columns, its XOR is uniform in
$\mathbb F_2^b$ and hence zero with probability $2^{-b}$.
A union bound over the $2^s-1$ nonempty subsets proves the estimate.
Independent columns make the map from subset indicators to their
XOR injective, proving the decoding claim.
\end{proof}

\section{Almost-clique decomposition with near-linear communication}
\label{sec:acd}

The first stage modifies the constant-round almost-clique decomposition
algorithm in~\cite[Section~9.1]{HKMT21}
to use $O(n\log n)$ messages with high probability. It reduces
the vertex-sampling probability to $\Theta(\log n/\Delta)$ and replaces the
final degree checks at all component vertices by a single check at each
component's label holder.

We use the similarity, friendship, and decomposition definitions from
Section~\ref{sec:pre-acd}. Every vertex must learn whether
it belongs to $\Vs$ and, otherwise, the common identifier of its part.

\subsection{The algorithm}
\label{sec:acd-algorithm}

Fix a constant $\psi\in(0,1/80)$ and a desired failure exponent $c\ge1$.
Choose sufficiently large constants $K=K(\psi,c)$ and
$K_0=K_0(\psi,c)$, and suppose that $\Delta\ge K_0\log^2 n$. Set
\begin{equation}
 p=\frac{K\log n}{\Delta},\qquad \bar{d}=p\Delta=K\log n,
 \qquad \alpha=27\psi,\qquad
 \theta=\psi/4.
 \label{eq:acd-parameters}
\end{equation}
The constants are chosen so that $p\le1$ and both
\begin{equation}
 \psi^2\bar{d}\ge C_{\mathrm{dec}}\log n
 \qquad\text{and}\qquad
 \frac{\psi^2}{p}\ge C_{\mathrm{dec}}\log n
 \label{eq:acd-scales}
\end{equation}
hold for a sufficiently large $C_{\mathrm{dec}}=C_{\mathrm{dec}}(c)$. For example, it suffices to take
$K\ge C_{\mathrm{dec}}/\psi^2$ and $K_0\ge C_{\mathrm{dec}}K/\psi^2$, increasing $K_0$ if necessary %
to ensure $p\le1$.

\begin{theorem}
\label{thm:acd-main}
For every fixed $\psi\in(0,1/80)$ and $c\ge1$, there are constants
$K,K_0>0$ such that, on every graph satisfying
$\Delta\ge K_0\log^2 n$, Algorithm~\ref{alg:acd} computes a
$(27\psi,\psi/4)$-almost-clique decomposition with probability at least
$1-n^{-c}$. It uses $O(1)$ $\CONGEST$ rounds and, with probability at least
$1-n^{-c}$, $O(n\log n)$ messages, or $O(n\log^2 n)$ bits in total.
The algorithm uses only private randomness. %
\end{theorem}

An identifier $w$ below denotes both a vertex and its unique ID. A vertex
that proposes $w$ is adjacent to $w$. After provisional labels have been
chosen, each adopting vertex retains one proposer as its relay to the label
holder $w$. This information suffices for the verification phase; it is
unnecessary to exchange provisional labels along every edge of $G$.

\begin{acdpseudocode}{$\ACD(\psi)$}
\label{alg:acd}
\textbf{Parameters:} $p,\bar{d}$ as in~\eqref{eq:acd-parameters};
$\tau_{\mathrm{sim}}=(1-2\psi)/(2p)$ and
$\tau_{\mathrm{join}}=(1-11\psi)\bar{d}$.
\begin{enumerate}[label=\arabic*:,leftmargin=2em,itemsep=0.45em]
\item \textbf{Sample.} Each vertex independently joins $S$ with probability
  $p$. Each vertex in $S$ sends its ID to all its neighbors.
\item \textbf{Gossip.} Each $x$ with $d_S(x):=|N(x)\cap S|>0$ chooses
  $a(x)$ uniformly from $N(x)\cap S$. For each $y\in N(x)\cap S$,
  independently send $\ID(a(x))$ from $x$ to $y$ with probability
  $q_x:=\min\{1,d_S(x)/(2\bar{d})\}$. All choices at distinct vertices are independent.
\item \textbf{Detect friendship.} Each $v\in S$ marks a sampled neighbor
  $u$ if it received $\ID(u)$ at least $\tau_{\mathrm{sim}}$ times.
  Sampled endpoints exchange these marks. Put $\{u,v\}$ in $F$ if at least
  one endpoint marked the other.
\item \textbf{Detect density.} Set
  $\Sd:=\{v\in S:\deg_F(v)>(1-2\psi)\bar{d}\}$.
  Sampled vertices exchange their $\Sd$-membership flags along $F$-edges.
  Let $H$ be the subgraph of $(S,F)$ induced by $\Sd$.
\item \textbf{Propose labels.} Each $x\in\Sd$ with $N_H(x)\ne\varnothing$
  sets $b(x):=\arg\min_{u\in N_H(x)}\ID(u)$ and sends $b(x)$ to all its
  neighbors. All other vertices make no proposal.
\item \textbf{Adopt labels.} Each $v$ sets $\mathrm{lab}(v):=w$ if it receives $w$
  from at least $\tau_{\mathrm{join}}$ distinct neighbors; if no such $w$
  exists, set $\mathrm{lab}(v):=\bot$. Break ties by minimum ID.
  If $\mathrm{lab}(v)=w\ne\bot$, choose one neighbor $r(v)$ that proposed $w$.
  Write $D_w:=\{v:\mathrm{lab}(v)=w\}$ and keep these labels fixed during verification.
\item \textbf{Count.} Each $v$ with $\mathrm{lab}(v)\ne\bot$ sends a unit count to
  $r(v)$. Each relay $x$ receiving counts records their senders and sends
  their sum to $b(x)$. Each label holder $w$ sums its received counts to
  obtain $m_w=|D_w|$.
\item \textbf{Verify.} For each nonempty $D_w$, reject if
  $m_w\notin[(1-\psi)\Delta,(1+27\psi)\Delta]$.
  Otherwise, $w$ queries all its neighbors and counts the replies satisfying
  $\mathrm{lab}(v)=w$. Accept exactly when this count is at least $(1-14\psi)\Delta$.
\item \textbf{Report.} Each label holder sends its decision to the relays
  that reported a count, which forward it to their recorded senders.
  Output the accepted sets $D_w$ as almost-cliques; all other vertices join $\Vs$.
\end{enumerate}
\end{acdpseudocode}

All vertices execute each phase simultaneously, and all thresholds are
interpreted literally as comparisons of an integer count with a real
number. An isolated vertex of $H$ makes no proposal. The tie-breaking rule
only makes the algorithm well-defined on every outcome; with high
probability no vertex has two eligible labels.

\subsection{Correctness}
\label{sec:acd-correctness}

We follow \textsc{ComputeACD}~\cite[Section~9.1]{HKMT21} through
label adoption, with the gossip probability and thresholds rescaled
for sampling probability $p$. The two concentration scales are
$p\Delta$ for sampled neighborhoods and $1/p$ for detecting
friend edges. Indeed, conditional on the sampled-degree bound,
each common neighbor of sampled vertices $u,v$ forwards the ID of
$u$ to $v$ with probability $1/(2p\Delta)$. A pair with
$\Theta(\Delta)$ common neighbors therefore gives $\Theta(1/p)$
reports in expectation. The Chernoff bounds have exponents of
order $\psi^2p\Delta$ and $\psi^2/p$, so for fixed $\psi$
it suffices that both scales exceed sufficiently large multiples
of $\log n$, as in~\eqref{eq:acd-scales}.

The choice $p=1/\sqrt{\Delta}$ in~\cite[Algorithm~7]{HKMT21}
equalizes the two scales and maximizes their minimum, since their
product is $\Delta$. To reduce communication, we choose
$p=K\log n/\Delta$. Then $p\Delta=K\log n$ and
$1/p\ge (K_0/K)\log n$ when $\Delta\ge K_0\log^2 n$. This meets
both concentration requirements and gives $O(n\log n)$ messages
through label adoption with high probability. For final verification,
we test the class size and one internal degree at its label holder.
Appendix~\ref{app:acd-correctness} analyzes sampling, friendship and
density detection, and label adoption before proving that these
verification tests suffice.

\subsection{Round complexity}
\label{sec:acd-rounds}

Sampling notifications, gossip, friendship-mark exchange, density-flag
exchange, and label proposals each take one round. Every message contains
only a constant number of identifiers, flags, or counts of at most $n$,
and therefore fits in $O(\log n)$ bits. Adopting a label and selecting a
relay are local operations.

Verification uses six further rounds. First, every adopting vertex sends
its unit count to its selected relay. Next, each used relay sends one
aggregate count to the neighbor whose label it proposed. In the next two
rounds, only label holders whose classes pass the size test query their
neighbors and receive membership replies. Finally, label holders send
their decisions to the relays that reported to them, and those relays
forward the decisions to the corresponding adopting vertices.

This schedule respects the bandwidth limit even when different classes
use the same vertices as intermediaries. Each vertex chooses at most one
relay, each relay proposes at most one label, and each vertex holds at
most one label of its own. In each of the six verification rounds, each
directed edge carries at most one message of the relevant type. A vertex
can simultaneously serve as an adopter, a relay, and a label holder;
these roles use separate phases. Even if a label holder adopts its own
label, its unit contribution travels through its chosen relay and is
counted once. The entire algorithm therefore takes at most eleven rounds,
and in particular $O(1)$ rounds, on every outcome of its random choices.

\subsection{Total communication}
\label{sec:acd-messages}

We count directed $O(\log n)$-bit messages. Since
$\E[|S|]=np$ and $np\ge p\Delta=K\log n$, Chernoff's bound gives
\begin{equation}
 |S|\le 2np=O\!\left(\frac{n\log n}{\Delta}\right)
 \label{eq:acd-sample-size}
\end{equation}
with probability at least $1-\tfrac12 n^{-c}$, for a sufficiently large
$K$. On this event,
\begin{equation}
 \sum_{x\in V}d_S(x)=\sum_{s\in S}\deg_G(s)
       \le\Delta|S|=O(n\log n).
 \label{eq:acd-sampled-incidences}
\end{equation}

\paragraph{Sampling and gossip.}
The notification phase uses exactly $\sum_{s\in S}\deg_G(s)$ messages.
In the gossip phase, each vertex sends at most one message to each
sampled neighbor, so it uses at most $\sum_{x\in V}d_S(x)$ messages.
Both costs are $O(n\log n)$ by~\eqref{eq:acd-sampled-incidences}.

\paragraph{Friendship, density, and label proposals.}
Exchanging friendship marks along sampled edges and density flags along
$F$-edges costs $O(|E(G[S])|+|F|)=O(\Delta|S|)$ messages.
Only vertices of $\Sd\subseteq S$ broadcast a proposed label to all
their neighbors, so proposals also cost at most
$\sum_{s\in S}\deg_G(s)=O(n\log n)$ messages.

\paragraph{Verification.}
At most $n$ vertices send unit counts, and at most $n$ relays forward
aggregates. The two reporting rounds similarly use at most $2n$
messages. These operations cost $O(n)$ messages altogether.
Before any neighbor queries are sent, classes of size less than
$(1-\psi)\Delta$ are rejected. Since provisional classes are disjoint,
the number $k'$ of label holders that send queries satisfies
\[
 k'\le\frac{n}{(1-\psi)\Delta}.
\]
Each such holder sends at most $\Delta$ queries and receives at most
$\Delta$ replies. Thus these queries and replies use at most
\[
 2k'\Delta\le\frac{2n}{1-\psi}=O(n)
\]
messages. In particular, the entire verification phase uses $O(n)$
messages, without a probabilistic assumption.

Summing all phases gives $O(n\log n)=\widetilde O(n)$ messages with high
probability. Since each message has $O(\log n)$ bits, total bit
communication is $O(n\log^2 n)=\widetilde O(n)$.
Combining this event with the correctness event completes the proof of
Theorem~\ref{thm:acd-main}.

\section{Membership lists and routes to the leaders} %
\label{sec:acd-routing}

We next construct the membership lists and routes needed by the
preconditioning and finishing stages.
Consider a vertex-disjoint family of clusters $C$ such that, for
a fixed $0<\varepsilon_{\mathrm r}<1/5$,
\begin{equation}
 |C|\le(1+\varepsilon_{\mathrm r})\Delta,\qquad
 |N(v)\cap C|\ge(1-\varepsilon_{\mathrm r})\Delta\quad(v\in C).
 \label{eq:acd-routing-clusters}
\end{equation}
Each cluster has a designated leader $\ell_C\in C$.
Every member knows its cluster label and leader ID. By Lemma~\ref{lem:acd-membership}, we first construct the
leaders' membership lists in $O(1)$ $\CONGEST$ rounds and
$O(n\log^2 n)$ total bits with high probability. The leader need not know the edges of $G[C]$.
The model and message conventions are those stated above.
Fix a failure exponent $c\ge1$ and assume
$\Delta\ge K_{\mathrm r}\log n$ for a sufficiently large constant
$K_{\mathrm r}$, as holds in all applications below.
All routing randomness is independent of preceding choices,
including sampled palettes. Different invocations use fresh randomness.

For each cluster $C$, put
\[
 R=N(\ell_C)\cap C,\qquad
 W=C\setminus(R\cup\{\ell_C\}).
\]
The cluster properties imply
\begin{equation}
 |W|\le2\varepsilon_{\mathrm r}\Delta,\qquad
 |N(v)\cap R|\ge(1-3\varepsilon_{\mathrm r})\Delta
 \quad(v\in C\setminus\{\ell_C\}).
 \label{eq:acd-common-neighbors}
\end{equation}
Both inequalities follow from Lemma~\ref{lem:pre-cluster-bounds},
with density parameter $\varepsilon_{\mathrm r}$.
Write $\lambda_{\mathrm r}=2\varepsilon_{\mathrm r}$ and
$\kappa_{\mathrm r}=1-3\varepsilon_{\mathrm r}$.

\subsection{Membership lists}
\label{sec:acd-membership-lists}

\begin{lemma}[Constructing membership lists]
\label{lem:acd-membership}
Fix constants $0<\varepsilon_{\mathrm r}<1/5$ and $c\ge1$.
Let $G$ be a simple $n$-vertex graph, with $n\ge2$ and maximum degree
$\Delta\ge1$, and let $\mathcal C$ be a vertex-disjoint family of
nonempty clusters such that
\[
 |C|\le(1+\varepsilon_{\mathrm r})\Delta,
 \qquad
 |N(v)\cap C|\ge(1-\varepsilon_{\mathrm r})\Delta
 \quad(C\in\mathcal C,\ v\in C).
\]
Each cluster $C$ has a designated leader $\ell_C\in C$.
Every vertex knows $n,\Delta$, its neighbors' IDs, and whether it
belongs to a cluster; each cluster member additionally knows its
cluster identifier and its leader's ID. The identifier universe and
shared randomness are as specified in the model.
Then, in four $\CONGEST$ rounds, all leaders can simultaneously
construct their complete membership lists. With probability at least
$1-n^{-c}$, every list is correct and the total communication is
$O(n\log^2 n)$ bits.
No leader initially needs a membership list or knowledge of the
edges inside its cluster.
\end{lemma}

\begin{proof}
Fix the graph, clusters, and leaders, and use fresh shared randomness
independent of all choices that produced them. For a cluster $C$, let
$R$, $W$, $\lambda_{\mathrm r}$, and $\kappa_{\mathrm r}$ be as defined before the lemma; %
by~\eqref{eq:acd-common-neighbors}, $|W|\le\lambda_{\mathrm r}\Delta$ and
$|N(x)\cap R|\ge\kappa_{\mathrm r}\Delta$ for every $x\in W$.
Set $g=\kappa_{\mathrm r}-\lambda_{\mathrm r}=1-5\varepsilon_{\mathrm r}>0$ and
\[
 b=\left\lceil\frac{12(c+a_{\mathrm{ID}}+4)}{g^2}\ln n\right\rceil,
 \qquad
 \tau=\frac{\kappa_{\mathrm r}+\lambda_{\mathrm r}}{2}\,b.
\]
Thus $b=O(\log n)$. Independently for every leader ID $\ell_C$,
receiver ID $r$, candidate ID $z\in\mathcal I$, and $j\in[b]$,
generate a shared random bit
\[
 A_{\ell_C,r,j}(z)\sim\operatorname{Bernoulli}(1/\Delta).
\]
This family is defined on the entire ID universe, so its evaluation
does not require knowing which IDs belong to the graph or to $C$.

\paragraph{Protocol.}
In the first round, every leader queries all its neighbors.
In the second round, queried vertices return their cluster identifiers,
using a special symbol if they belong to no cluster. This gives each
leader the exact set $R$.

Each member can determine whether it belongs to $W$ locally:
$x\in W$ exactly when $x\ne\ell_C$ and $\ell_C\notin N(x)$.
In the third round, each $x\in W$ sends a probe $(\ell_C,\ID(x))$
to each actual neighbor $r$ for which
\[
 A_{\ell_C,r,j}(x)=1\quad\text{for at least one }j\in[b].
\]
The sender need not know whether $r\in R$.
A receiver retains a probe only if it belongs to the same cluster
as the specified leader and is adjacent to that leader.
These conditions are locally testable.

In the fourth round, every $r\in R$ sends its leader the $b$-bit
vector whose coordinates are
\[
 Y_{r,j}=\bigvee_{x\in W\cap N(r)}A_{\ell_C,r,j}(x),
 \qquad j\in[b].
\]
The relay reconstructs the patterns of its retained senders from
shared randomness and takes their bitwise OR. An omitted probe has
the all-zero pattern, so this computes exactly the displayed vector.
An OR over an empty set is zero.

The leader enumerates all
$z\in\mathcal I\setminus(R\cup\{\ell_C\})$ and computes
\[
 Z(z)=\sum_{r\in R}\sum_{j=1}^{b}A_{\ell_C,r,j}(z)Y_{r,j}.
\]
It declares $z$ a member of $W$ if and only if $Z(z)\ge\tau$,
and outputs the union of all declared IDs with $R\cup\{\ell_C\}$.
The enumeration and all evaluations of shared randomness are local.

\paragraph{Correctness.}
For a true member $x\in W$, each sampled bit at a relay adjacent to
$x$ also appears in that relay's OR. Therefore
\[
 Z(x)\ge X_x:=
 \sum_{r\in N(x)\cap R}\sum_{j=1}^{b}A_{\ell_C,r,j}(x).
\]
The variable $X_x$ is binomial with mean $\mu_x$ satisfying
$\kappa_{\mathrm r} b\le\mu_x\le b$. Since
$\mu_x-\tau\ge gb/2$, the lower-tail Chernoff bound gives
\begin{equation}
 \Prob[Z(x)<\tau]
 \le\Prob[X_x<\tau]
 \le\exp\!\left(-\frac{(\mu_x-\tau)^2}{2\mu_x}\right)
 \le\exp(-g^2b/8).
 \label{eq:acd-membership-false-negative}
\end{equation}

Now fix a candidate $z\notin W$, outside the already known set
$R\cup\{\ell_C\}$. Its bit $A_{\ell_C,r,j}(z)$ is independent of
$Y_{r,j}$, because only IDs in $W$ contribute to that OR.
Furthermore, a union bound gives
\[
 \Prob[Y_{r,j}=1]
 \le\frac{|W\cap N(r)|}{\Delta}\le\lambda_{\mathrm r}.
\]
Consequently
\[
 \Prob[A_{\ell_C,r,j}(z)Y_{r,j}=1]\le\lambda_{\mathrm r}/\Delta,
 \qquad \mu_z:=\E[Z(z)]\le\lambda_{\mathrm r} b. %
\]
The summands defining $Z(z)$ are independent over $(r,j)$, since
different positions use disjoint collections of shared random bits.
If $\mu_z=0$, the candidate is never accepted. Otherwise, put
$t=\tau-\mu_z\ge gb/2$. Using $\mu_z\le b$ and $0<g<1$,
the upper-tail Chernoff bound yields
\begin{align}
 \Prob[Z(z)\ge\tau]
 &\le\exp\!\left(-\frac13\min\{t^2/\mu_z,t\}\right)
 \le\exp(-g^2b/12).
 \label{eq:acd-membership-false-positive}
\end{align}
This estimate also applies to candidate IDs not assigned to any vertex.
There are at most $n|\mathcal I|\le n^{a_{\mathrm{ID}}+1}$ leader--candidate
pairs. Hence, by the choice of $b$, the probability that any
membership list is incorrect is at most
\[
 n^{a_{\mathrm{ID}}+1}\exp(-g^2b/12)\le n^{-(c+3)}.
\]
No independence between different candidate tests is needed for this
union bound, and the analysis does not condition on the number of probes.

\paragraph{Communication and bandwidth.}
For a fixed source $x$ and neighbor $r$, the probability of sending
a probe is
\[
 1-(1-1/\Delta)^b\le b/\Delta.
\]
These events are independent over the neighbors of $x$.
Thus its number $Q_x$ of probes is a sum of independent indicators
with mean at most $b$, and
\[
 \Prob[Q_x\ge2b]\le\exp(-b/3).
\]
The assertion is immediate if the event is impossible or the mean
is zero; otherwise it follows from the additive form of the
upper-tail Chernoff bound.
A union bound over sources shows that all probes together number
$O(n\log n)$, except with probability at most
$n\exp(-b/3)\le n^{-(c+3)}$.

Every nonempty cluster has size at least $(1-\varepsilon_{\mathrm r})\Delta+1$,
so there are $O(n/\Delta)$ leaders. Their queries and replies use
$O(n)$ packets in total. The relay sets $R$ are vertex-disjoint,
so the final sketches use at most $n$ additional packets.
All probes, replies, and sketches contain $O(\log n)$ bits.
The total communication is therefore $O(n\log^2 n)$ bits on the
stated event.

In each of the four rounds, each directed edge carries at most one
packet. In particular, a source sends at most one probe per neighbor,
and every relay sends one fixed-length sketch to its own leader.
Thus the bandwidth bound holds on every random outcome.
Combining the decoding and communication failure probabilities gives
at most $2n^{-(c+3)}\le n^{-c}$, as required.
\end{proof}

If a leader already knows $N(\ell_C)\cap C$, the first two rounds
can be omitted. In particular, a label holder can retain this set
from the neighbor replies in the ACD verification phase.

\subsection{Routes through distinct relays}
\label{sec:acd-relay-routes}

\begin{lemma}[One packet from every vertex]
\label{lem:acd-balanced-routing}
In $O(1)$ $\CONGEST$ rounds, all clusters can simultaneously construct
paths of length at most two to their leaders such that every vertex of
$W$ uses a distinct relay in $R$.
With probability at least $1-n^{-c}$, the construction succeeds and
uses $O(n\log^2 n)$ bits.
Afterward, gathering one packet from every vertex, or sending one
individually specified packet to every vertex, takes two rounds and
$O(n\log n)$ bits.
\end{lemma}

\begin{proof}
The leader retains the exact set $R$ from the cluster-ID replies in
the membership-list routine. It forms the candidate list for $W$ by
deleting $R\cup\{\ell_C\}$ from the decoded membership list. The
probability analysis below assumes this candidate list is correct.

Choose a sufficiently large constant $C_{\mathrm{relay}}$ and set
$p=C_{\mathrm{relay}}\log n/\Delta\le1$.
For each ordered triple $(\ell_C,x,w)$ with distinct $x,w$, generate an
independent shared Bernoulli variable $\chi_{\ell_C,x,w}$ of mean $p$.
Only $x\in W$ initiates probes for leader $\ell_C$.
Such a vertex knows that it lies in $W$, because it knows $\ell_C$ and
can test whether $\ell_C\in N(x)$.

\paragraph{Discovering sampled relay edges.}
In one round, $x\in W$ sends a probe containing $\ell_C$ to each actual
neighbor $w$ for which $\chi_{\ell_C,x,w}=1$.
The receiver keeps the probe only if it belongs to $C$ and is adjacent
to $\ell_C$. These tests use its own cluster identifier and neighbor IDs.
Consequently a kept probe represents exactly an edge of the bipartite
graph $J$ between $W$ and $R$, where
\[
 xw\in E(J)
 \quad\Longleftrightarrow\quad
 xw\in E(G)\text{ and }\chi_{\ell_C,x,w}=1.
\]
No sender needs to know the membership list of $R$.

For $w\in R$, the leader can compute the candidate set
\[
 T_w=\{x\in W:\chi_{\ell_C,x,w}=1\}.
\]
The relay knows the subset $A_w=T_w\cap N(w)$ from its received probes,
but need not know $T_w$ itself.
Because $|W|\le\lambda_{\mathrm r}\Delta$, Chernoff bounds imply
$|T_w|\le b_0\log n$ simultaneously for all relays, with failure
probability at most $n^{-(c+3)}$, for a suitable constant $b_0$.

Independently generate shared random vectors
$z_{\ell_C,w,x}\in\mathbb F_2^b$, with
$b=\lceil(b_0+c+10)\log_2 n\rceil$.
Relay $w$ sends
\[
 y_w=\bigoplus_{x\in A_w}z_{\ell_C,w,x}
\]
directly to $\ell_C$ in one packet. The leader forms the matrix with
columns $z_{\ell_C,w,x}$, $x\in T_w$, and solves for the indicator vector
of $A_w$ over $\mathbb F_2$.
Lemma~\ref{lem:pre-rank} bounds the rank-deficiency probability
by~\eqref{eq:acd-rank-bound}.
Conditional on the probe choices, the vectors are still independent.
Thus the leader recovers every $A_w$, and hence all of $J$, except with
probability at most $n^{-(c+3)}$, after another union bound.

\paragraph{Existence of distinct relays.}
We prove Hall's condition for $J$.
Fix $X\subseteq W$ with $|X|=s\ge1$ and $Y\subseteq R$ with
$|Y|=s-1$.
By~\eqref{eq:acd-common-neighbors}, each $x\in X$ has at least
\[
 \kappa_{\mathrm r}\Delta-(s-1)\ge(\kappa_{\mathrm r}-\lambda_{\mathrm r})\Delta
\]
neighbors in $R\setminus Y$. Therefore
\[
 \Prob[E_J(X,R\setminus Y)=\varnothing]
 \le(1-p)^{s(\kappa_{\mathrm r}-\lambda_{\mathrm r})\Delta}
 \le n^{-C_{\mathrm{relay}}(\kappa_{\mathrm r}-\lambda_{\mathrm r})s},
\]
after absorbing the logarithm-base constant into $C_{\mathrm{relay}}$.
There are at most $n^{2s}$ choices of $X,Y$.
If Hall's condition fails for $X$, its neighborhood is contained in
some such $Y$, since $|R|\ge|W|$.
Hence the failure probability for one cluster is at most
\[
 \sum_{s\ge1}n^{-[C_{\mathrm{relay}}(\kappa_{\mathrm r}-\lambda_{\mathrm r})-2]s}.
\]
Choose $C_{\mathrm{relay}}$ so that this sum, even after a union bound over clusters,
is at most $n^{-(c+3)}$.
The leader computes a matching covering $W$ locally.

\paragraph{Installing and using the routes.}
For every matched pair $xw$, the leader sends $\ID(x)$ to $w$.
Relay $w$ installs the second hop and notifies $x$ only if it retained
a probe from $x$ for this leader in the current invocation. The probe
certifies that $x$ is a same-cluster neighbor of $w$. Otherwise the
relay stays silent. These checks use the stored probes, and installation
takes two rounds. Each relay is assigned at most one vertex. With
correct membership lists and successful decoding and matching, every
assigned pair passes the check.

Vertices in $R$ use their direct edges to $\ell_C$. A vertex in $W$
uses its route only after receiving the installation notice. In the
first gather round, each direct sender sends its packet to $\ell_C$,
and each sender with an installed two-hop route sends its packet to
its relay. In the second round, each relay forwards a received packet
only for its installed route. Thus an edge $w\ell_C$ carries at most
one packet in either round. The scatter reverses this schedule, with
each relay forwarding only on its installed route. The leader's own
packet is handled locally.

\paragraph{Communication and bandwidth.}
For each probing vertex, the number of probes is stochastically bounded
by $\operatorname{Bin}(\Delta,p)$ and is $O(\log n)$ simultaneously
for all vertices with high probability.
Hence there are $O(n\log n)$ probes, each containing $O(\log n)$ bits.
The sketches, route instructions, and acknowledgments contribute
$O(n)$ further packets. Subsequent gathers or scatters use at most
two packets per vertex.

Each vertex initiates probes for only its own cluster, so every directed
edge carries at most one probe in the probe round.
Probes reaching another cluster are discarded.
The use of the exact set $R$ and the relay checks keep all later
routing edges inside a cluster, even if the membership list is
incorrect. Simultaneous constructions do not interfere. All vector
lengths are fixed at $O(\log n)$ bits. The leader treats an oversized
candidate set, a rank deficiency, an inconsistent sketch system, or
failure of Hall's condition as a failed construction and sends no
route instructions for that invocation.
Increasing the constants absorbs all failure events into $n^{-c}$.
\end{proof}

\subsection{Many packets at few vertices}
\label{sec:acd-concentrated}

\begin{lemma}[Packets concentrated at a few vertices]
\label{lem:acd-concentrated-routing}
Fix $0<\rho<\kappa_{\mathrm r}$. In each cluster, suppose vertex $v$ holds $q_v$
packets, the leader knows these counts, and
\[
 Q_C:=\sum_{v\in C\setminus\{\ell_C\}}q_v\le\rho\Delta.
\]
All packets can be collected at their leaders in $O(1)$ $\CONGEST$
rounds. With probability at least $1-n^{-c}$, the construction and
delivery succeed and use $O(\sum_C Q_C\log^2 n)$ bits.
Counts not initially known to the leader can first be gathered using
Lemma~\ref{lem:acd-balanced-routing}; this preliminary step incurs
that lemma's additional communication cost.
\end{lemma}

\begin{proof}
For $v\ne\ell_C$, replace vertex $v$ by $q_v$ virtual sources
$(v,1),\ldots,(v,q_v)$. Packets already at the leader stay there.
A virtual source can use any relay in $N(v)\cap R$.
Thus each has at least $\kappa_{\mathrm r}\Delta$ possible relays, while there are
at most $\rho\Delta$ virtual sources.
Sample each virtual-source--relay pair independently with probability
$p=C_{\mathrm{relay}}\log n/\Delta$, using fresh shared randomness.

The Hall calculation in Lemma~\ref{lem:acd-balanced-routing} applies
verbatim with $\lambda_{\mathrm r}$ replaced by $\rho$: for sets of size $s$ and
$s-1$, at least $s(\kappa_{\mathrm r}-\rho)\Delta$ potential edges cross the cut.
For sufficiently large $C_{\mathrm{relay}}$, a matching assigns a distinct relay to
every virtual source with high probability.

It remains to discover this sampled graph without sending one probe
per virtual source over the same physical edge.
For each neighbor $w$, vertex $v$ sends a single header
$(\ell_C,q_v)$ if at least one of its virtual sources sampled $w$.
From this header and shared randomness, $w$ reconstructs every sampled
index $j\le q_v$. As before, it discards headers for another cluster
or if it is not adjacent to the specified leader.

The leader uses the exact set $R$ from the cluster-ID replies. It
knows the candidate virtual sources at each relay from the counts
and shared randomness. Each candidate set has size $O(\log n)$
with high probability. Relays encode the virtual sources from their
retained headers by the same independent-vector XOR construction,
with fixed-length sketches sized for this candidate bound.
Equation~\eqref{eq:acd-rank-bound} gives exact reconstruction with
high probability. A relay with no retained header stays silent,
which represents an empty received set.

The leader sends no assignments if a candidate set exceeds the
chosen size limit, a received sketch has a rank-deficient or
inconsistent decoding system, or the recovered graph has no matching
covering the virtual sources. Otherwise it sends each used relay its
assigned pair $(v,j)$. The relay requests packet $j$ only if it retained
a header from $v$ for this leader in the current invocation and
reconstructed index $j$ from that header. This certifies that $v$ is
a same-cluster neighbor and that the pair was sampled. The source
responds only if it has the requested packet, and the relay forwards
only that response. The leader detects failure if an assigned relay
does not deliver its packet. On the success event every assignment
passes these checks. Delivery uses four scheduled rounds with at
most one packet per directed edge in each round.
In particular, packets of the same source use distinct relays, and
no leader--relay edge carries two collected packets.

The number of virtual probes to actual graph neighbors is a sum of
independent indicators with mean at most
$Q_C\Delta p=C_{\mathrm{relay}}Q_C\log n$. %
For $Q_C\ge1$, Chernoff bounds make it $O(Q_C\log n)$ with high
probability.
The number of physical headers and nonempty relay sketches is at most
the number of virtual probes, and delivery uses $O(Q_C)$ packets.
This proves the stated bit bound.
The header aggregation is essential for respecting CONGEST bandwidth
when many packets have one source.
\end{proof}

\section{Preconditioning the almost-cliques}
\label{sec:preconditioning}

The second stage prepares the almost-cliques for simultaneous coloring.
The decomposition of Section~\ref{sec:acd} can leave
$\Theta(\varepsilon\Delta)$ external neighbors at a dense vertex.
Their sampled palettes could exclude too many colors in the final
stage. We therefore color all sparse vertices and enough dense
vertices that each remaining vertex has at most
$\Delta/\eta$ uncolored neighbors in other clusters,
while retaining at least $(1-\varepsilon)\Delta$ internal neighbors.
The parameter $\eta$ controls the external-degree reduction.

We mark dense vertices with many neighbors in other almost-cliques.
If an almost-clique has few marked vertices, we color those vertices
and protect its unmarked core; otherwise, we color the entire
almost-clique. A virtual slack-generation trial supplies effective
slack outside the protected cores. We first color a set with slack
$\Omega(\Delta)$. In each removed almost-clique, we then select a
leader of approximately minimum sparsity, color its outliers, and
perform one synchronized trial on the remaining nonleader vertices.
This leaves a set whose participating degrees are at most a constant
multiple of its effective slack. Three calls to an ordered-trial
procedure, with rapidly increasing numbers of offers, complete the
preconditioning in $O(\log^* n)$ rounds.

To keep communication near-linear, we reserve independent color lists,
sampled with shared randomness, and send trial messages only on edges whose
relevant lists intersect. The synchronized candidates also belong to these
lists: each leader computes a covering matching in a graph of sampled
sub-lists by a deterministic first-extendable-color rule. Symmetry under
color permutations gives the distribution needed for its analysis.
The classification and protected cores follow the preconditioning
approach of~\cite[Theorem~3 and Appendix~B.2]{FGHKN23};
increasing the number of color trials and synchronizing assignments
inside almost-cliques are also used in the high-degree coloring
work of Halld\'{o}rsson, Nolin, and Tonoyan~\cite{HNT21}.
We give the analysis and sparse implementation needed for the
near-linear communication bound.
At the end of this stage, we also initialize leaders, membership
lists, and routes for the residual clusters.

The input is the decomposition from Section~\ref{sec:acd}, whose
labels identify leaders belonging to their almost-cliques.
We use the common model stated above. All vertices know their own
decomposition labels and the parameters of this stage; membership
lists and routes are constructed below.

\begin{theorem}[Preconditioning]
\label{thm:preconditioning}
Fix sufficiently small $\varepsilon>0$, a failure exponent $c\ge1$, and a
constant $C_\eta>0$. Set $\eta=\lceil C_\eta\log n\rceil$ and suppose
$\Delta\ge C_{\mathrm{pre}}\log^5 n$ for a sufficiently large constant
$C_{\mathrm{pre}}=C_{\mathrm{pre}}(\varepsilon,c,C_\eta)$.
Given an $(\varepsilon/10,\varepsilon/1080)$-almost-clique
decomposition with a designated member as leader of each almost-clique,
known to that clique's members, there is a randomized algorithm in
the stated model that, with probability at least $1-n^{-c}$, computes a
proper partial $[\Delta+1]$-coloring whose uncolored vertices form
disjoint sets $C_1,\ldots,C_t$, each contained in an original
almost-clique, such that
\begin{align}
 |C_i|&\le(1+\varepsilon)\Delta,
 \label{eq:pc-size}\\
 |N(v)\cap C_i|&\ge(1-\varepsilon)\Delta
       &&(v\in C_i),
 \label{eq:pc-density}\\
 \left|N(v)\cap\bigcup_{j\ne i}C_j\right|
       &\le\Delta/\eta
       &&(v\in C_i).
 \label{eq:pc-external}
\end{align}
The algorithm uses $O(\log^* n)$ rounds and, with probability at
least $1-n^{-c}$,
\[
 O\!\left(n(\log n)^5(\log^* n)^3\right)=\widetilde O(n)
\]
total bits.
Each remaining vertex learns its residual cluster identifier and
the identifier of a designated leader belonging to that cluster.
Each residual leader learns its complete membership list, and
the two-round gather and scatter routes of
Lemma~\ref{lem:acd-balanced-routing} are installed.
These initialization costs are included in the stated bounds.
\end{theorem}

Since $\eta\le(C_\eta+1)\log n$ and $\ell\le2\log n$, the degree
hypothesis gives
\[
 e_0\ge\frac{C_{\mathrm{pre}}}{16(C_\eta+1)}\,\ell^4,
 \qquad
 \frac{\Delta}{\eta^2\ell}
 \ge\frac{C_{\mathrm{pre}}}{2(C_\eta+1)^2}(\log n)^2 .
\]
Increasing $C_{\mathrm{pre}}$ supplies the slack lower bounds and keeps the
structural probe probabilities at most one.

Use the notation and parameter conventions of
Sections~\ref{sec:pre-acd}--\ref{sec:pre-sampling}. In particular,
$D_i$ denotes an original almost-clique,
$\alpha=\varepsilon/10$, $\theta=\varepsilon/1080$, and
$e_0=\Delta/\eta$.
The input decomposition satisfies~\eqref{eq:pc-input};
Section~\ref{sec:acd} supplies it with $\psi=\varepsilon/270$.
We condition on a valid input decomposition and use fresh randomness
independent of its construction. Apply
Lemmas~\ref{lem:acd-membership} and~\ref{lem:acd-balanced-routing}
to the input almost-cliques with routing parameter
$\varepsilon_{\mathrm r}=\alpha$.
In $O(1)$ rounds and $O(n\log^2 n)$ bits with high probability,
their leaders obtain complete membership lists and every member
obtains a route to its leader. We retain these routes throughout
preconditioning, including after some of their vertices are colored.
All conditional analyses follow the conventions of
Section~\ref{par:pc-ideal-history}. The working threshold is given
by~\eqref{eq:pre-working-threshold}.

\subsection{Effective slack and fast color trials}
\label{sec:pc-slack}

Use the available palettes and effective slack from
Section~\ref{sec:pre-slack}. Lemma~\ref{lem:pre-slack} supplies
monotonicity and the temporary slack provided by inactive vertices.

We use an ID-ordered variant of the usual color trial to reduce the
participating degrees before running trials with multiple offers.

\begin{lemma}[Constant progress for an ID-ordered color trial]
\label{lem:pc-progress}
In a degree-plus-one list-coloring instance, perform one \textnormal{\textsc{OrderedColorTrial}}:
each participating vertex independently chooses a uniform available
color, retaining it if no participating neighbor with a larger ID
chose the same color.
There is a constant $\rho>0$ such that, for any set $X$ of at least
$K\log n$ participating vertices, fixed before the random choices of
this trial and all with available palettes of size at least $K\log n$,
at least $\rho|X|$ vertices of $X$ are colored with high probability.
Here $K$ is sufficiently large for the desired failure exponent.
\end{lemma}

Only higher-ID neighbors can block a proposal. Accordingly,
Section~\ref{sec:pc-implementation} sends offers from higher-ID
vertices to lower-ID neighbors. Appendix~\ref{app:pc-ordered-trials}
gives the proof of the progress guarantee.

\begin{lemma}[Slack generation; {\cite[Lemma~6.1]{HKMT21}}]
\label{lem:pc-slack-generation}
Initially give every vertex the palette $Q$.
Independently activate every vertex with probability $1/20$, let
activated vertices choose uniform colors in $Q$, and retain a color
only if no activated neighbor chose it. With sparsity defined
by~\eqref{eq:pre-sparsity}, the following holds.
With high probability, every vertex $v$ with $\zeta_v\ge K\log n$
is either colored or has $\sigma_V(v)\ge a_{\mathrm{sg}}\zeta_v$,
for an absolute $a_{\mathrm{sg}}>0$ and a sufficiently large $K$.
\end{lemma}

The use of increasing numbers of simultaneous color trials when
slack is proportional to degree follows the approach
of~\cite[Lemma~1 and Section~5]{HNT21}. We use the following
ID-ordered variant in Section~\ref{sec:pc-implementation}.

\begin{lemma}[Fast ordered trials with constant relative slack]
\label{lem:pc-high-slack}
Suppose only vertices in a fixed set $W$ are to be colored.
For every initially uncolored $v\in W$, let $s_v$ be a fixed
analysis parameter such that
\[
 \sigma_W(v)\ge s_v\ge s_0,
 \qquad d_v\le C_{\mathrm{rel}}s_v,
 \qquad s_0\ge C_{\mathrm{fast}}\ell^2,
\]
where $d_v$ is its initial participating degree and
$C_{\mathrm{rel}}$ is a constant. For sufficiently large
$C_{\mathrm{fast}}$, there is an ideal procedure coloring all
uncolored vertices of $W$ with high probability in
$O(\log^* n)$ iterations. Each iteration offers at most
$k_{\max}=O(\ell)$ independent uniform available colors per vertex.
The schedule depends only on $n,C_{\mathrm{rel}}$, and the failure
exponent; vertices need not know $s_v$ or their current degrees.
\end{lemma}

\paragraph{The ordered-trial schedule.}
In \textnormal{\textsc{OrderedMultiTrial}}$(k)$, each participant
independently draws $k$ uniform colors from its current available
palette, with replacement. It keeps the first offered color absent
from the offers of all higher-ID participating neighbors, if one
exists.

First run a fixed number $r_0=O(1)$ of
\textnormal{\textsc{OrderedColorTrial}} iterations, chosen so that
$(1-\rho)^{r_0}C_{\mathrm{rel}}\le 1/64$, with $\rho$ from
Lemma~\ref{lem:pc-progress}. Then set
\[
 k_{\max}=\max\{64,\lceil C_k\ell\rceil\},\qquad
 b_0=64,\qquad b_{j+1}=\min\{2k_{\max},2^{b_j/8}\},
\]
where $C_k$ is sufficiently large for the desired failure exponent.
For each $j$ with $b_j<2k_{\max}$, run one
\textnormal{\textsc{OrderedMultiTrial}}$(\lfloor b_j/2\rfloor)$.
When the sequence reaches $2k_{\max}$, run one final
\textnormal{\textsc{OrderedMultiTrial}}$(k_{\max})$.
The schedule is fixed in advance. The vertices need no measurements
of current degrees or slack and send no degree-update broadcasts.
Appendix~\ref{app:pc-ordered-trials} proves the guarantee.

\subsection{Classifying the almost-cliques}
\label{sec:pc-classification}

Recall $e_D(v)$ from~\eqref{eq:pc-dense-external} and the
working threshold $e_0$ from~\eqref{eq:pre-working-threshold}.
Only neighbors in other original almost-cliques contribute to
$e_D(v)$; sparse vertices will be colored during this stage.

Use independent edge samples to mark a set $H$ of dense vertices such
that, simultaneously with high probability,
\begin{equation}
 v\in H\Longrightarrow e_D(v)\ge e_0/2,
 \qquad v\notin H\Longrightarrow e_D(v)\le e_0.
 \label{eq:pc-classification}
\end{equation}
For completeness, each dense vertex samples incident edges with
probability $p=K_2\ell/e_0$, for a sufficiently large constant $K_2$, and %
queries the other endpoint's
decomposition label. It is marked if at least $3K_2\ell/4$ samples
lead to other almost-cliques. Means at most $K_2\ell/2$ and greater
than $K_2\ell$ are separated by Chernoff bounds. The assumption on
$e_0$ ensures $p\le1$. Each vertex samples at most
$O(\eta\ell)$ incident edges with high probability, by
Chernoff's bound. Queries and replies therefore take two rounds and
$O(n\eta\ell^2)$ total bits with high probability.

Write $H_i=H\cap D_i$ and classify an original almost-clique as
\begin{equation}
 \begin{cases}
 \text{retained},& |H_i|\le 5\alpha\Delta,\\
 \text{removed},& |H_i|>5\alpha\Delta.
 \end{cases}
 \label{eq:pc-clique-classes}
\end{equation}
These names describe the intended outcome, not a removal from the
communication network. In a retained clique, protect its \emph{core}
$F_i=D_i\setminus H_i$. Put
\[
 F=\bigcup_{i:\,D_i\text{ retained}}F_i,
 \qquad A=V\setminus F.
\]
No vertex of $F$ will ever receive a permanent color during
preconditioning. On success, the cores are exactly the residual clusters
$C_1,\ldots,C_t$ of Section~\ref{sec:pre-acd} (see the proof of
Theorem~\ref{thm:preconditioning}). Applying Lemma~\ref{lem:pc-aggregation}
to the bits $\mathbf 1_{\{v\in H\}}$ makes every dense vertex learn its
clique's classification in four rounds and $O(n\log n)$ bits. %

\begin{lemma}[Learning the retained/removed classification]
\label{lem:pc-aggregation}
Let $D_1,\ldots,D_k$ be the input almost-cliques, with the
leaders and routes constructed above.
Suppose every dense vertex knows whether it belongs to $H$,
and write $H_i=H\cap D_i$. In four additional $\CONGEST$ rounds
and $O(n\log n)$ total bits, every vertex of $D_i$ learns whether
its cluster is retained or removed, according
to~\eqref{eq:pc-clique-classes}. %
\end{lemma}

\begin{proof}
Each vertex $v\in D_i$ knows its bit
$b_v=\mathbf 1_{\{v\in H_i\}}$.
Let $w_i$ be the leader of $D_i$.

Use the two-round gather schedule of
Lemma~\ref{lem:acd-balanced-routing}.
In the first round, each nonleader adjacent to $w_i$ sends its own
bit directly to $w_i$, and every other member sends its bit to its
assigned relay.
In the second round, each used relay forwards only the bit received
from its assigned vertex; the relay's own bit was already sent in
the first round. Distinct relays serve distinct nonadjacent members.
The leader adds all received bits and its own bit, obtaining exactly
\[
 h_i=\sum_{v\in D_i}b_v=|H_i|.
\]
It then broadcasts the bit
$\mathbf 1_{\{h_i>5\alpha\Delta\}}$ along the reverse routes
in two further rounds. Thus every member learns whether
$D_i$ is retained or removed.

Every vertex contributes exactly once.
In either gather round, each directed edge carries at most one
packet; the reverse schedule has the same property.
The gather and scatter use $O(n)$ packets, each fitting in
$O(\log n)$ bits. Thus the procedure takes four rounds and
$O(n\log n)$ total bits.
\end{proof}

\subsection{Virtual slack generation and the coloring order}
\label{sec:pc-coloring-order}

Partition $A$ into the following two fixed sets:
\begin{align*}
 S&=\Vs
   \ \cup\!\bigcup_{i:\,D_i\text{ retained}}H_i
   \ \cup\!\bigcup_{i:\,D_i\text{ removed}}(D_i\setminus H_i),\\
 R&=\bigcup_{i:\,D_i\text{ removed}}H_i.
\end{align*}
The following outline gives the order of operations. The sets $M_i$
and $O_i$ and the leaders $w_i$ are defined by the construction below;
all unions over $i$ in the outline concern removed almost-cliques.
An inactive vertex does not try or adopt a permanent color in that
step, but may still assist in communication. Already colored vertices
keep their colors and may also relay messages.

\begin{acdpseudocode}{Preconditioning after classification}
\begin{enumerate}[leftmargin=*,label=\arabic*.]
 \item \textbf{Generate slack.} Run the virtual trial on all of $V$,
 including $F$, but install successful colors only on $A=V\setminus F$.
 The protected vertices $F$ remain uncolored.
 \item \textbf{Color $S$.} Apply the ordered-trial procedure to its
 uncolored vertices. All uncolored vertices of $R\cup F$ are inactive.
 \item \textbf{Choose leaders and outliers.} In each removed $D_i$,
 let $R_i$ be its remaining uncolored vertices, choose $w_i$, and
 partition $R_i=M_i\mathbin{\dot\cup}O_i\mathbin{\dot\cup}\{w_i\}$.
 All uncolored vertices are inactive during these structural operations.
 \item \textbf{Color the outliers.} Apply the ordered-trial procedure
 to $O=\bigcup_i O_i$. The vertices of $F$ and every
 $M_i\cup\{w_i\}$ remain inactive.
 \item \textbf{Run the synchronized trial.} All sets $M_i$ try their
 assigned colors simultaneously. The leaders $w_i$ and $F$ are inactive.
 \item \textbf{Color the survivors.} Apply the ordered-trial procedure
 to $R'$, consisting of the uncolored survivors in the $M_i$ and all
 leaders $w_i$. The protected set $F$ remains inactive and is the
 uncolored set passed to the finishing stage.
\end{enumerate}
\end{acdpseudocode}

Perform the random experiment of Lemma~\ref{lem:pc-slack-generation} on
\emph{all} vertices, including $F$. Call its resulting proper partial
coloring $\varphi^{\mathrm{virt}}$. Install a virtual color as a real
permanent color only at vertices of $A$. Vertices of $F$ remain
uncolored even if they succeeded virtually.

This operation needs no messages under the stated model assumptions:
from a neighbor's ID and shared randomness, a vertex knows that
neighbor's activation and proposed color. It can determine its own
virtual success locally. The actual coloring is a restriction of the
virtual coloring, and so is proper.

\begin{lemma}[Keeping cores uncolored preserves effective slack]
\label{lem:pc-virtual}
For every vertex $v\in A$ left uncolored after this operation,
\[
 \sigma_A(v)\ge\sigma^{\mathrm{virt}}_V(v).
\]
Consequently, simultaneously with high probability, every still-uncolored
sparse vertex has effective slack $\Omega(\Delta)$ relative to $A$,
and every still-uncolored marked vertex satisfies
\begin{equation}
 \sigma_A(v)\ge a_{\mathrm{sg}}\zeta_v,
 \qquad
 \zeta_v\ge(1-2\alpha)e_D(v)\ge e_0/3.
 \label{eq:pc-marked-slack}
\end{equation}
The hidden constant for sparse vertices may depend on $\varepsilon$.
\end{lemma}
\begin{proof}
Let $U^{\mathrm{virt}}$ be the uncolored set of the virtual coloring.
Its uncolored vertices in $A$ are exactly the actually uncolored
vertices of $A$. Undoing colors on $F$ can only enlarge the available
palette. Hence
\begin{align*}
 \sigma_A(v)
 &=|\Psi^{\mathrm{act}}(v)|-|N(v)\cap A\cap U^{\mathrm{virt}}|\\
 &\ge |\Psi^{\mathrm{virt}}(v)|-|N(v)\cap U^{\mathrm{virt}}|
 =\sigma^{\mathrm{virt}}_V(v).
\end{align*}
Apply Lemma~\ref{lem:pc-slack-generation}, Lemma~\ref{lem:pc-sparsity}, and
\eqref{eq:pc-classification}. Their logarithmic hypotheses follow from
$e_0=\Omega(C_{\mathrm{pre}}\ell^4)$, taking the theorem's constant $C_{\mathrm{pre}}$ sufficiently large.
\end{proof}

We first finish all uncolored vertices of $S$, keeping the uncolored
vertices of $R\cup F$ inactive. To finish $R$ in $O(\log^* n)$ rounds,
we then regularize it and perform one synchronized trial before the
last ordered-trial call. Already colored vertices still assist in
communication.

\begin{lemma}[Initial slack and survival of the marked reserve]
\label{lem:pc-two-phases}
With high probability, every uncolored vertex of $S$ initially has
effective slack at least $a_1\Delta$ relative to $S$, for some
$a_1=a_1(\varepsilon)>0$. After finishing $S$, every remaining
vertex $v\in R$ has effective slack at least
$a_{\mathrm{sg}}\zeta_v$ relative to $R$.
Moreover, writing $R_i$ for the then-uncolored vertices of $H_i$
in a removed $D_i$, simultaneously
\begin{equation}
 |R_i|\ge0.9|H_i|>4.5\alpha\Delta.
 \label{eq:pc-reserve-size}
\end{equation}
\end{lemma}
\begin{proof}
Consider the three types in $S$.
\begin{enumerate}
\item A sparse vertex has effective slack $\Omega(\Delta)$ relative
to $A$ by Lemma~\ref{lem:pc-virtual}. Passing from $A$ to $S$ only
increases its effective slack.
\item A marked vertex in a retained $D_i$ has at least
\[
 |N(v)\cap F_i|\ge(1-\alpha)\Delta-5\alpha\Delta
 =(1-6\alpha)\Delta
\]
neighbors that will remain uncolored in $F$.
Equation~\eqref{eq:pc-temporary-slack} gives at least this much effective
slack relative to $S$.
\item An unmarked vertex $v$ in a removed $D_i$ has at least
\[
 |N(v)\cap H_i|\ge |H_i|-2\alpha\Delta>3\alpha\Delta
\]
marked neighbors. Here we used the anti-degree bound
$|D_i|-1-|N(v)\cap D_i|\le2\alpha\Delta-1$.
Condition on the classification, which was computed independently of
the slack-generation randomness. Among this fixed set of neighbors,
each activates with probability $1/20$. With probability
$1-\exp(-\Omega(\alpha\Delta))$, at least half never activate and
thus remain uncolored. They belong to $R$ and are inactive throughout
the $S$ phase. Their number is at least $3\alpha\Delta/2$.
Again apply \eqref{eq:pc-temporary-slack}.
\end{enumerate}
A union bound proves the first assertion. Effective slack relative to
$S$ is monotone during its coloring.

Every vertex of $R$ is marked. Immediately after virtual slack
generation, Lemma~\ref{lem:pc-virtual} gives it effective slack
at least $a_{\mathrm{sg}}\zeta_v$ relative to the fixed set $A$.
This slack never decreases
while vertices of $A$ are colored. After $S$ is finished, the uncolored
part of $A$ is precisely the uncolored part of $R$, giving the second
assertion.

Finally, conditional on the classification, the number of activated
vertices in $H_i$ is binomial with mean $|H_i|/20$.
Chernoff's bound implies that at least $0.9|H_i|$ never activate,
except with probability $\exp(-\Omega(|H_i|))$.
Only activated vertices can receive virtual colors, and the $S$ call
does not color any vertex of $R$. Since $|H_i|>5\alpha\Delta$ in
every removed almost-clique, a union bound proves
\eqref{eq:pc-reserve-size}.
\end{proof}

The first call to Lemma~\ref{lem:pc-high-slack} colors $S$ with
analysis parameters $s_v=a_1\Delta$ and
$C_{\mathrm{rel}}\ge1/a_1$. A direct call on the remaining $R$
would not suffice: its degrees can be $\Theta(\Delta)$ even when
its slack is only $\Theta(e_0)$. Section~\ref{sec:pc-leaders} supplies
the constant-relative-slack hypothesis for the final call.

\subsection{Leaders, outliers, and the synchronized trial} %
\label{sec:pc-leaders}

\paragraph{Estimating sparsity and selecting leaders.}
Choose a sufficiently large constant $K_{\mathrm{probe}}$ and put
\begin{equation}
 D_{\mathrm{probe}}=\lceil K_{\mathrm{probe}}\eta^2\ell\rceil,
 \qquad p_{\mathrm{probe}}=D_{\mathrm{probe}}/\Delta.
 \label{eq:pc-probe-rate}
\end{equation}
Here $D_{\mathrm{probe}}=O(\log^3 n)$ since $\eta=O(\log n)$.
The degree hypothesis ensures $p_{\mathrm{probe}}\le1$ for
sufficiently large $C_{\mathrm{pre}}$.
Each still-uncolored $v\in R$ independently queries each neighbor
$u$ with this probability. The queried $u$ returns a uniformly
random entry of its neighbor-ID list padded with dummy symbols to
length $\Delta$. All query decisions and reply samples for distinct
ordered pairs $(v,u)$ are independent and use fresh randomness.
Let $X_v$ count replies that are dummy symbols or are not in $N(v)$.
Since $v$ knows its neighbor identifiers, it can compute
\begin{equation}
 \widehat\zeta_v
 =\frac12\left(\Delta-1-d(v)+\frac{X_v}{p_{\mathrm{probe}}}\right),
 \qquad d(v)=|N(v)|.
 \label{eq:pc-sparsity-estimate}
\end{equation}

\begin{lemma}[Sparsity estimates]
\label{lem:pc-sparsity-estimates}
With high probability, simultaneously for all queried vertices,
$|\widehat\zeta_v-\zeta_v|\le e_0/10$.
The estimates take two rounds and $O(n\eta^2\ell^2)$ total bits
with high probability.
\end{lemma}
\begin{proof}
Conditional on the history before these probes, the indicators
defining $X_v$ are independent, with total mean at most
$p_{\mathrm{probe}}\Delta$. For each neighbor $u$, its padded
sample belongs to $N(v)$ with probability
$|N(u)\cap N(v)|/\Delta$. Therefore
\[
 \E[X_v]=p_{\mathrm{probe}} %
       \left(d(v)-\frac{2|E(G[N(v)])|}{\Delta}\right),
 \qquad \E[\widehat\zeta_v]=\zeta_v. %
\]
Apply the additive Chernoff bound with deviation
$p_{\mathrm{probe}}e_0/5$ to $X_v$. Since $e_0\le\Delta$,
the probability of a larger deviation is at most
\[
 2\exp\!\left(-\Omega\!\left(
       \frac{p_{\mathrm{probe}}e_0^2}{\Delta}\right)\right)
 \le2\exp(-\Omega(K_{\mathrm{probe}}\ell)).
\]
A union bound proves the accuracy claim. Each vertex initiates
$O(D_{\mathrm{probe}})$ queries with high probability.
Each query and reply has $O(\ell)$ bits, and each directed edge
carries at most one packet in each of the two rounds.
\end{proof}

Gather estimates and uncolored-membership flags on the original
routes. In each removed $D_i$, its original leader selects
\[
 w_i=\arg\min_{v\in R_i}\widehat\zeta_v,
 \qquad z_i=\widehat\zeta_{w_i}+e_0,
\]
breaking ties by vertex ID. On the preceding success events,
\begin{equation}
 z_i\ge0.9e_0,\qquad
 \zeta_{w_i}\le z_i,\qquad
 \zeta_v\ge z_i/5\quad(v\in R_i).
 \label{eq:pc-leader-scale}
\end{equation}
Indeed, the first two assertions follow from the estimation error
and $\zeta_{w_i}\ge0$. For every $v\in R_i$,
\[
 z_i\le\widehat\zeta_v+e_0
     \le\zeta_v+1.1e_0
     \le4.3\zeta_v<5\zeta_v,
\]
where~\eqref{eq:pc-marked-slack} gives $\zeta_v\ge e_0/3$.
All communicated estimates and $z_i$ have $O(\log n)$-bit
rational encodings because $D_{\mathrm{probe}},\eta$, and
$\Delta$ are integers of polynomial size.

Announce $w_i$ and $z_i$ on the original routes, keeping $w_i$
uncolored. Apply Lemmas~\ref{lem:acd-membership}
and~\ref{lem:acd-balanced-routing} to the original removed
almost-cliques with the newly designated leaders $w_i$ and routing
parameter $\alpha$. All original members, including colored ones,
continue to assist. The new leaders obtain the full membership
lists of $D_i$ and routes to every original member. One gather
then identifies the current sets $R_i$. These operations take
$O(1)$ rounds and $O(n\ell^2)$ bits with high probability.

\paragraph{Identifying and coloring outliers.}
For $v\in R_i$, define
\[
 B_v=\Delta-|N(v)\cap N(w_i)|.
\]
Using fresh independent edge samples at rate $p_{\mathrm{probe}}$,
$v$ asks each sampled neighbor $u$ whether $w_i\in N(u)$.
Let $Y_v$ count negative replies and set
\[
 \widehat B_v=\Delta-d(v)+Y_v/p_{\mathrm{probe}}.
\]
The expectation of $Y_v$ is
$p_{\mathrm{probe}}(d(v)-|N(v)\cap N(w_i)|)$.
The same additive Chernoff calculation as in
Lemma~\ref{lem:pc-sparsity-estimates}, with deviation
$p_{\mathrm{probe}}e_0/10$, gives
\begin{equation}
 |\widehat B_v-B_v|\le e_0/10\quad(v\in R_i)
 \label{eq:pc-intersection-estimate}
\end{equation}
simultaneously with high probability. This costs two rounds and
$O(n\eta^2\ell^2)$ bits with high probability.

Put $C_{\mathrm{out}}=100/\alpha$ and define
\begin{align*}
 M_i&=\{v\in R_i\setminus\{w_i\}:
            v\in N(w_i),\ \widehat B_v\le C_{\mathrm{out}}z_i\},\\
 O_i&=R_i\setminus(M_i\cup\{w_i\}),\qquad
 O=\bigcup_{i:\,D_i\text{ removed}}O_i.
\end{align*}
The leader learns $M_i$ through one gather of membership flags.

\begin{lemma}[Main sets and outliers]
\label{lem:pc-main-set}
On the preceding success events, for every removed $D_i$,
\begin{enumerate}[label=(\roman*)]
 \item $|M_i|\ge2.3\alpha\Delta$;
 \item every $u\in O_i$ has at least $\alpha\Delta/5$ neighbors
 in $M_i$;
 \item every $v\in M_i$ satisfies
 \[
 B_v\le(C_{\mathrm{out}}+1)z_i,
 \qquad z_i/5\le\zeta_v\le(C_{\mathrm{out}}+2)z_i.
 \]
\end{enumerate}
\end{lemma}
\begin{proof}
Write $w=w_i$. Lemma~\ref{lem:pre-sparsity-comparison}, applied
to neighborhoods in the original graph, gives
\[
 \sum_{v\in N(w)}\bigl(\Delta-|N(v)\cap N(w)|\bigr)
 =\Delta\bigl(2\zeta_w+1-(\Delta-d(w))\bigr)
 \le3z_i\Delta.
\]
Here $\zeta_w\le z_i$ and $z_i\ge1$, since
$z_i\ge0.9e_0$ and $e_0\ge C'\ell^4$ for a sufficiently large
constant $C'$. Any adjacent vertex rejected by the threshold
has $B_v>(C_{\mathrm{out}}-1)z_i$, by
\eqref{eq:pc-intersection-estimate}. Thus there are at most
\[
 \frac{3\Delta}{C_{\mathrm{out}}-1}\le\alpha\Delta/10
\]
such vertices. Equation~\eqref{eq:pc-input} bounds the number of
distinct nonneighbors of any vertex inside $D_i$ by $2\alpha\Delta$.
Together with~\eqref{eq:pc-reserve-size}, and subtracting the
reserved leader, this gives
\[
 |M_i|\ge4.5\alpha\Delta-2\alpha\Delta
                    -\alpha\Delta/10-1\ge2.3\alpha\Delta.
\]
The last inequality follows by increasing the theorem's degree
constant. Every $u\in O_i$ consequently has at least
$|M_i|-2\alpha\Delta\ge\alpha\Delta/5$ neighbors in $M_i$.

For (iii), the estimation error is at most $e_0/10\le z_i$,
which proves the bound on $B_v$. Apply the comparison in
Lemma~\ref{lem:pre-sparsity-comparison} with $u=w_i$ and use
$|N(w_i)\setminus N(v)|\le B_v$ and $\zeta_{w_i}\le z_i$.
The lower bound is~\eqref{eq:pc-leader-scale}.
\end{proof}

The second call to Lemma~\ref{lem:pc-high-slack} colors $O$,
leaving all main sets $M_i$, all reserved leaders $w_i$, and all
protected cores $F$ inactive and uncolored. By
Lemma~\ref{lem:pc-main-set}(ii) and
\eqref{eq:pc-temporary-slack}, this call has analysis parameters
$s_v=\alpha\Delta/5$ and constant
$C_{\mathrm{rel}}\ge5/\alpha$.
Throughout these operations, effective slack relative to the fixed
original set $A$ remains at least $a_{\mathrm{sg}}\zeta_v$ at
every still-uncolored marked vertex.

\paragraph{The leader palette and sampled synchronized sub-lists.}
After $O$ is colored, each reserved leader $w_i$ queries all its
neighbors for their permanent colors or an uncolored flag. It
thereby learns its exact current palette $\Gamma_i=\Psi(w_i)$.
There are $O(n/\Delta)$ such leaders, so these queries and replies
take two rounds and $O(n\ell)$ total bits. As
$M_i\subseteq N(w_i)$ is still uncolored,
\begin{equation}
 |\Gamma_i|\ge|M_i|+1,
 \qquad |\Gamma_i|\ge2.3\alpha\Delta.
 \label{eq:pc-leader-palette}
\end{equation}

Use the ordered sub-lists $P_{1,\mathrm{syn}}(v)$ of
Section~\ref{sec:pre-sampling}, each with
$J_{\mathrm{syn}}=\lceil C_{\mathrm{syn}}\ell\rceil$ fresh samples.
The leader constructs the bipartite graph
\[
 \mathcal B_i=(M_i,\Gamma_i,E_i^{\mathrm{syn}}),
 \qquad
 vc\in E_i^{\mathrm{syn}}
 \quad\Longleftrightarrow\quad
 c\in P_{1,\mathrm{syn}}(v)\cap\Gamma_i.
\]
It knows both sides and all these edges from its membership
information, its palette, and shared randomness. Repetitions give
one graph edge, but the original sub-list order is retained.
Each vertex has its own sub-list of $O(\log n)$ samples.

\begin{lemma}[Existence of a synchronized matching]
\label{lem:pc-syn-existence}
With high probability, every $\mathcal B_i$ has a matching
covering $M_i$.
\end{lemma}
\begin{proof}
Condition on the ideal history before these sub-lists. Write
$m_i=|M_i|$ and $q_i=|\Gamma_i|$.
For $X\subseteq M_i$ of size $k$ and
$Y\subseteq\Gamma_i$ of size $k-1$, the independent color draws give
\[
 \Prob[E_i^{\mathrm{syn}}(X,\Gamma_i\setminus Y)=\varnothing]
 \le\exp\!\left(-\frac{J_{\mathrm{syn}}k(q_i-k+1)}{\Delta+1}\right).
\]
If $k\le q_i/2$, the exponent is $\Omega(C_{\mathrm{syn}}\alpha k\ell)$,
whereas there are at most $n^{2k}$ choices of $X,Y$.
If $k>q_i/2$, put $r'=q_i-k+1$.
There are at most
\[
 \binom{m_i}{m_i-k}\binom{q_i}{r'}
 \le n^{m_i-k+r'}\le n^{2r'-1}
\]
choices, and the exponent is
$\Omega(C_{\mathrm{syn}}\alpha r'\ell)$.
Summing the two bounds over $k$, and then over clusters, makes
the probability of any violation of Hall's condition arbitrarily
small polynomially in $n$, for sufficiently large $C_{\mathrm{syn}}$.
\end{proof}

\paragraph{Selecting the first extendable color.}
The leader fixes the vertex order by increasing ID before exposing
the synchronized sub-lists. It then computes the assignment by the
following deterministic procedure.
\begin{enumerate}
 \item Test whether $\mathcal B_i$ has a matching covering $M_i$.
 If not, declare failure for this trial and assign no candidates.
 Otherwise write $M_i=\{v_1,\ldots,v_{m_i}\}$ in the fixed order
 and initialize the used-color set $U_0=\varnothing$.
 \item For $j=1,\ldots,m_i$, scan $P_{1,\mathrm{syn}}(v_j)$ in
 its original sampling order. Skip colors outside $\Gamma_i$,
 colors already in $U_{j-1}$, and repeated occurrences of colors
 already examined at this step.
 \item For each remaining candidate $c$, test whether
 \[
 \mathcal B_i\bigl[\{v_{j+1},\ldots,v_{m_i}\},
                \Gamma_i\setminus(U_{j-1}\cup\{c\})\bigr]
 \]
 has a matching covering its left side; an empty left side passes.
 Accept the first candidate that passes, set $f_i(v_j)=c$ and
 $U_j=U_{j-1}\cup\{c\}$, and proceed to the next vertex.
\end{enumerate}
Each feasibility test is an ordinary bipartite-matching computation.
Only its yes/no answer is used, so internal matching tie-breaking
does not affect the rule. Candidate colors are scanned by sample
position, without preferring their numerical values. The procedure
uses neither the main vertices' palettes nor external candidates.
Availability and conflict checks occur afterward.

\begin{lemma}[Correctness and symmetry of the synchronized assignment]
\label{lem:pc-syn-assignment}
Let $\mathcal E_i$ be the event that $\mathcal B_i$ has a matching
covering $M_i$. On $\mathcal E_i$, the procedure returns an injection
\begin{equation}
 f_i:M_i\longrightarrow\Gamma_i,
 \qquad f_i(v)\in P_{1,\mathrm{syn}}(v)\cap\Gamma_i.
 \label{eq:pc-syn-support}
\end{equation}
It uses at most $1+|M_i|J_{\mathrm{syn}}$ matching-feasibility
tests and polynomial local computation, with no further messages.
Conditional on the preceding ideal history and on $\mathcal E_i$,
the output is uniform over all injections $M_i\to\Gamma_i$,
with randomness coming from the fresh ordered sub-lists.
\end{lemma}
\begin{proof}
Inductively, the accepted prefix extends to a covering matching.
In any such extension, the edge incident to the next vertex
supplies an unused sampled candidate passing the feasibility test.
Thus every step accepts a candidate, preserving the invariant and
proving~\eqref{eq:pc-syn-support}. There is one initial test and at
most $J_{\mathrm{syn}}$ tests per vertex. The graph has at most
$|M_i|J_{\mathrm{syn}}$ edges, and each test is polynomial-time,
for example by augmenting paths. All data are already at the leader.

Fix the preceding ideal history, let $\mathcal A_i(\mathcal L_i)$
denote the output injection for the ordered sub-lists $\mathcal L_i$,
and let $\pi$ be any permutation
of $\Gamma_i$, extended to fix $Q\setminus\Gamma_i$.
Apply $\pi$ to every sample entry without changing its position.
The vertex order depends only on IDs, so the two executions process
the same vertices in the same order. Used colors are relabeled by
$\pi$, candidate positions are unchanged, and each feasibility graph
is relabeled on its right side. Induction on the vertex order gives
\[
 \mathcal A_i(\pi\mathcal L_i)=\pi\circ\mathcal A_i(\mathcal L_i)
 \quad\text{on }\mathcal E_i,
 \qquad
 \mathcal L_i=(P_{1,\mathrm{syn}}(v))_{v\in M_i}.
\]
The ordered sub-lists $\mathcal L_i$ and $\pi\mathcal L_i$ have the
same distribution, and $\mathcal E_i$ is invariant under $\pi$.
The conditional output law is consequently invariant under every
permutation of $\Gamma_i$. These permutations act transitively
on all injections $M_i\to\Gamma_i$, so each has probability
\[
 \frac1{(q_i)_{m_i}},
 \qquad
 (q_i)_{m_i}=q_i(q_i-1)\cdots(q_i-m_i+1).
\]
This proves uniformity over the fresh sub-lists. For fixed realized
sub-lists the procedure is deterministic; it need not sample uniformly
among matchings of a fixed realized bipartite graph.
\end{proof}

For analysis only, extend the experiment on $\neg\mathcal E_i$
by selecting an independent uniform injection $M_i\to\Gamma_i$.
Lemma~\ref{lem:pc-syn-assignment} makes the extended assignment
uniform conditional on the preceding history, without conditioning
on $\mathcal E_i$. Extended assignments in different clusters are
independent because their sub-lists and hypothetical fallback choices
are independent. The actual algorithm never uses this fallback:
every assigned candidate belongs to its vertex's synchronized sub-list.
Lemma~\ref{lem:pc-syn-existence} bounds the discrepancy event.

\paragraph{The synchronized trial and its survivors.}
This step adapts \textnormal{\textsc{SynchColorTrial}} and its
progress analysis from~\cite[Algorithm~5 and Lemma~6]{HNT21}.
Here Lemma~\ref{lem:pc-syn-assignment} realizes the required
uniform injection using candidates supported on the synchronized sub-lists.
Scatter each candidate $f_i(v)$ to its vertex on the installed
routes. A vertex $v\in M_i$ tries this candidate only if it belongs
to its own current palette, and keeps it only if no participating
neighbor tries the same color. Internal candidates are distinct,
so only external candidates can conflict. The sparse implementation
of both checks is given in Section~\ref{sec:pc-implementation}.
All $w_i$ and $F$ remain inactive.

\begin{lemma}[Progress of the synchronized trial]
\label{lem:pc-syn-progress}
With high probability, the synchronized trial leaves $O(z_i)$
uncolored vertices in each $M_i$, simultaneously over removed
almost-cliques.
\end{lemma}
\begin{proof}
Fix the preceding ideal history and arbitrary candidate colors
outside $D_i$ in the extended experiment. For $v\in M_i$,
\[
 |\Gamma_i\setminus\Psi(v)|
 \le |N(v)\setminus N(w_i)|
 \le B_v\le(C_{\mathrm{out}}+1)z_i.
\]
A color available at $w_i$ but unavailable at $v$ must occur on
a colored neighbor of $v$ outside $N(w_i)$, which proves the first
inequality. All external participants belong to other original
almost-cliques. Lemmas~\ref{lem:pc-sparsity}
and~\ref{lem:pc-main-set} give
\[
 e_D(v)\le\frac{\zeta_v}{1-2\alpha}
       \le\frac{C_{\mathrm{out}}+2}{1-2\alpha}\,z_i.
\]
For each $v$, the colors unavailable at $v$ and the candidate colors
of its external participating neighbors therefore form a fixed
forbidden set of at most $C_{\mathrm{bad}}z_i$ colors, where
$C_{\mathrm{bad}}=C_{\mathrm{out}}+1+(C_{\mathrm{out}}+2)/(1-2\alpha)$. Avoiding %
this set guarantees success, even if some external candidates
are themselves unavailable.

Partition $M_i$ into two fixed halves \emph{only for the analysis}.
The algorithm does not process these halves separately: every vertex
of $M_i$ participates in the same synchronized trial. Analyze each
half without exposing the assignments in the other half, keeping a
sufficiently large unexposed palette for each concentration argument.
Expose assignments within the chosen half in any fixed order.
At each step the assigned color is uniform among at least
\[
 |\Gamma_i|-\lceil|M_i|/2\rceil+1\ge\alpha\Delta
\]
remaining colors, by~\eqref{eq:pc-leader-palette}.
Conditional on every exposure history, the probability that a
vertex's candidate is forbidden is at most
$\min\{1,C_{\mathrm{bad}}z_i/(\alpha\Delta)\}$.
The large-parameter case is deterministic, since
\[
 \frac{C_{\mathrm{bad}}z_i}{\alpha\Delta}\ge1
 \quad\Longrightarrow\quad
 |M_i|\le(1+\alpha)\Delta
 \le\frac{(1+\alpha)C_{\mathrm{bad}}}{\alpha}\,z_i.
\]
Thus even if every vertex survives, there are only $O(z_i)$ survivors.
Otherwise Lemma~\ref{lem:acd-chernoff}(ii)
bounds the number of forbidden candidates in the half by
$O(z_i+\ell)$ with high probability. A union bound over the two
halves and all clusters gives the same bound everywhere.
Finally, $z_i\ge0.9e_0=\Omega(\ell^4)$ absorbs the additive
term. Matching-construction failures are charged separately.
\end{proof}

Let $R'$ consist of all survivors in the $M_i$, together with all
reserved leaders $w_i$. On the preceding success events, each
$v\in R'\cap D_i$ has $O(z_i)$ participating neighbors inside
$D_i$. Its participating degree outside $D_i$ is at most
$e_D(v)=O(z_i)$: use Lemma~\ref{lem:pc-main-set}(iii) for a
nonleader, and $\zeta_{w_i}\le z_i$ for the leader, together
with Lemma~\ref{lem:pc-sparsity}.
All vertices of $A\setminus R'$ have now been colored. Monotonicity
of effective slack relative to $A$ and
\eqref{eq:pc-leader-scale} imply
\[
 \sigma_{R'}(v)=\sigma_A(v)
       \ge a_{\mathrm{sg}}\zeta_v
       \ge(a_{\mathrm{sg}}/5)z_i.
\]
The third call to Lemma~\ref{lem:pc-high-slack}, with
$s_v=(a_{\mathrm{sg}}/5)z_i$, thus colors all of $R'$.

Choose a fixed positive
\[
 \kappa\le\min\{a_1,\alpha/5,9a_{\mathrm{sg}}/50\},
 \qquad s_0=\kappa e_0.
\]
All three calls have $s_v\ge s_0$, and a single sufficiently
large constant $C_{\mathrm{rel}}$ covers their degree-to-slack
ratios. The degree hypothesis makes $s_0\ge C'\ell^4$, for any
needed fixed $C'$ after increasing $C_{\mathrm{pre}}$, and
$(\Delta+1)/s_0=O(\eta)$.
We may therefore use one fixed schedule for all three calls.
Their total number of iterations is $O(\log^* n)$; every
intermediate operation takes $O(1)$ rounds. Only vertices of
$A=S\mathbin{\dot\cup}R$ receive permanent colors, and all of
them are colored on the success event.

\subsection{The CONGEST implementation and total communication}
\label{sec:pc-implementation}

We implement the three applications of
Lemma~\ref{lem:pc-high-slack} and the synchronized trial using color
lists drawn with shared randomness. Recall that
\[
 Q=[\Delta+1],\qquad \ell=\lceil\log n\rceil,\qquad
 s_0=\kappa\Delta/\eta,\qquad k_{\max}=O(\ell).
\]
Here $s_0\ge C'\ell^4$, $(\Delta+1)/s_0=O(\eta)$, and
$\eta=\Theta(\ell)$. Let $r=O(\log^* n)$ be the total
number of ordered-trial iterations in the three fixed schedules,
including their initial single-color iterations. Empty iterations
are allowed. Different steps use disjoint portions of the shared
random tape.

\paragraph{Size and use of the sampled color lists.}
Use the independently sampled sub-lists $P_{1,t}(v)$ and
$P_{1,\mathrm{syn}}(v)$ and the lists $P_1(v)$ defined in
Section~\ref{sec:pre-sampling}. The schedule parameters above and
\eqref{eq:pc-list-size} give $J=O(\eta\ell)$.
Every permanent color assigned to $v$ during preconditioning
belongs to this list. For synchronized assignments this is
\eqref{eq:pc-syn-support}. By~\eqref{eq:pc-pool-size}, the number of
color draws per vertex, counting repetitions, satisfies
\[
 M=1+rJ+J_{\mathrm{syn}}=O(\eta\ell r)=\polylog(n).
\]
The preconditioning lists are independent under the original sampling
law, before conditioning on selected colors or matching existence.

\paragraph{Exact availability queries.}
Let $P_{1,j}(v)$ be the current sampled sub-list, with
$j\in[r]\cup\{\mathrm{syn}\}$. Use $j=t$ in ordered-trial iteration $t$
and $j=\mathrm{syn}$ after the leader sends its synchronized candidate.
An active vertex $v$ queries precisely the neighbors $u$ satisfying
\[
 P_{1,j}(v)\cap P_1(u)\ne\varnothing.
\]
In the next round, each queried neighbor returns its permanent
color or an uncolored flag. An unqueried neighbor cannot have a
permanent color in $P_{1,j}(v)$, because its color belongs to
$P_1(u)$. Thus two rounds determine exactly which
sub-list entries belong to the current palette $\Psi(v)$, without
communicating that whole palette. Each directed edge carries at
most one query and one reply, each of $O(\ell)$ bits.

\paragraph{Obtaining independent uniform available colors.}
Fix the history $\mathcal H$ of the ideal coloring and structural
process before a scheduled ordered-trial iteration. This history
fixes its participants and available palettes, without exposing
the current or future sampled sub-lists. For an active vertex $v$, put
\[
 p_v=\frac{|\Psi(v)|}{\Delta+1},\qquad
 X_v=\sum_{j=1}^J\mathbf 1_{\{c_{t,j}(v)\in\Psi(v)\}}.
\]
Conditional on $\mathcal H$, $X_v$ is binomial and has mean
$\mu_v=Jp_v\ge C_J(k_{\max}+\ell)$. Taking $C_J\ge2$,
\begin{equation}
 \Prob[X_v<k_{\max}\mid\mathcal H]
 \le\exp(-\mu_v/8)\le n^{-(c+12)}
 \label{eq:pc-offer-availability}
\end{equation}
for sufficiently large $C_J$. In an iteration with $k\le k_{\max}$
offers, use the first $k$ available entries, with repetitions.
If fewer than $k$ exist, offer nothing and charge a truncation failure.

To verify the sampling law, expose only the vector of indicators
of membership in $\Psi(v)$. At its successful positions, the
entries remain independent uniform colors of $\Psi(v)$.
The event $X_v\ge k$ depends only on this indicator vector.
Consequently, for every $(z_1,\ldots,z_k)\in\Psi(v)^k$,
\begin{equation}
 \Prob[(y_1(v),\ldots,y_k(v))=(z_1,\ldots,z_k)
              \mid\mathcal H,\ X_v\ge k]=|\Psi(v)|^{-k},
 \label{eq:pc-offer-uniformity}
\end{equation}
where $y_1(v),\ldots,y_k(v)$ are those first available entries.
The same statement with $k=1$ implements
\textnormal{\textsc{OrderedColorTrial}}. Different vertices'
sampled sub-lists are independent given $\mathcal H$, and conditioning on
their separate local availability events preserves that independence.
The requirement is $k$ available entries, rather than $k$ distinct
colors. The coupling below avoids conditioning the full execution
on every sub-list having enough available entries.

\paragraph{Communicating the ordered multicolor offers.}
Let $T(v)$ be the set of offered colors, using $T(v)=\varnothing$
when $v$ is inactive or its sub-list contains fewer than $k$ available
entries. Then
$|T(v)|\le k\le k_{\max}$ and $T(v)\subseteq P_{1,t}(v)$.
Vertex $v$ sends to each lower-ID neighbor $u$ the nonempty set
\[
 T(v)\cap P_{1,t}(u),
\]
encoding each color by the index of its first occurrence in the
receiver's ordered sub-list $P_{1,t}(u)$. Silence represents an empty intersection.

We bound packet length in the experiment using the ideal history
$\mathcal H$ and the length-$J$ sub-lists for the current iteration.
Given $\mathcal H$, $T(v)$ depends only on $P_{1,t}(v)$ and is
independent of $P_{1,t}(u)$ for $u\ne v$. Conditional on $\mathcal H$
and $T(v)$,
the number of positions of $P_{1,t}(u)$ belonging to $T(v)$ is
\[
 Z_{v\to u}\sim\operatorname{Bin}
             \left(J,\frac{|T(v)|}{\Delta+1}\right),
 \qquad
 \E[Z_{v\to u}\mid\mathcal H,T(v)]
 \le\frac{Jk_{\max}}{\Delta+1}
 =O(\ell^2/s_0)=O(\ell^{-2}).
\]
This calculation does not condition on the availability event at
$u$. The number of transmitted indices is at most $Z_{v\to u}$.
For $h_{\mathrm{enc}}=\lceil C_{\mathrm{enc}}
\ell/\log(2+\ell)\rceil$ and an upper bound
$\mu=O(\ell^{-2})$ on the mean,
\[
 \Prob[Z_{v\to u}\ge h_{\mathrm{enc}}\mid\mathcal H,T(v)]
 \le(e\mu/h_{\mathrm{enc}})^{h_{\mathrm{enc}}}
 \le n^{-(c+12)}
\]
for a sufficiently large constant $C_{\mathrm{enc}}$.
Each index uses $O(\log(2+\ell))$ bits, since
$J=O(\eta\ell)=O(\ell^2)$.
Thus the index list, including its length, fits in an $O(\ell)$-bit
packet with high probability. A union bound over directed edges
and scheduled iterations gives the simultaneous bandwidth bound.

Every conflicting offer from a higher-ID neighbor is received,
because any offered color of $u$ belongs to $P_{1,t}(u)$.
Vertex $u$ keeps the first of its sampled offers absent from these
received lists, as required by
\textnormal{\textsc{OrderedMultiTrial}}.
This uses one proposal round after the two availability rounds.
To respect the bandwidth limit on every outcome, replace an
oversized list by a fixed-size failure flag. Its sender and any
active recipient of such a flag stay uncolored in that iteration.
Permanent colors are learned by subsequent availability queries,
so no degree or color-update broadcast is needed.

\paragraph{Communicating the synchronized candidates.}
After receiving $f_i(v)$, vertex $v\in M_i$ tests its availability
using $P_{1,\mathrm{syn}}(v)$ in the two-round query procedure.
If available, it sends the candidate to every neighbor $u$ such
that $f_i(v)\in P_{1,\mathrm{syn}}(u)$, in both ID directions.
It keeps the color exactly when no received candidate equals it.
Any two adjacent vertices trying the same color receive each
other's message, by~\eqref{eq:pc-syn-support}. Each message
contains only one color, so the bandwidth is $O(\ell)$ bits
deterministically; independence between candidates inside a cluster
is unnecessary for this communication bound. Candidate delivery
uses one scatter, followed by two availability rounds and one
proposal round.

\paragraph{Coupling and conditioning.}
Extend every ordered-trial sub-list by an independent infinite sequence
of uniform colors. Define the ideal ordered trial by taking its
first $k$ available entries from this extended sequence.
Conditional on the preceding ideal history, these are precisely
the independent uniform palette samples used in
Lemma~\ref{lem:pc-high-slack}.
For the synchronized trial, use the extended uniform-injection
experiment described after Lemma~\ref{lem:pc-syn-assignment}.
The implemented and ideal processes agree until a sub-list contains too few
available entries, an encoding exceeds its size cap, or a matching or
structural operation fails. Availability tests are exact, and every possible
conflict with a candidate or offer is detected.
The conditional bounds above, summed over all vertices and
iterations, make the implementation discrepancy probability
arbitrarily small polynomially in $n$.

As stipulated in Section~\ref{par:pc-ideal-history}, later parts of the
shared tape only choose communication edges.
Coloring and classification decisions ignore the communication
transcript beyond the prescribed palette tests, proposals, and
structural measurements. In particular, ideal histories do not
expose future sampled sub-lists. The synchronized symmetry argument
conditions on the participant set and leader palette, then averages
over the fresh ordered sub-lists; it does not condition on the realized
sub-lists or their bipartite graph. Own-palette and external-conflict
tests take place only after the assignment has been chosen.
Estimation, routing, matching, truncation, and bandwidth failures
are bounded separately, without conditioning future sampling laws
on their simultaneous absence.

\paragraph{Total communication.}
All trial availability queries, replies, proposals, and overflow
flags use $\widetilde{E}_{\mathrm{pre}}$ from~\eqref{eq:pre-sampled-edges}.
Applying Lemma~\ref{lem:pre-sampled-edges} with $B=M$ and
$\rho=M/(\Delta+1)$ gives
\eqref{eq:pre-pre-edge-bound}. This application uses the original
sampling law of the independent preconditioning lists, before
conditioning on the colors or assignments computed from them.

There are $r$ ordered-trial iterations and one synchronized trial,
each using $O(1)$ rounds with $O(\ell)$-bit packets.
The classification and structural probes contribute
$O(n\eta^2\ell^2)$ additional bits; the exact leader-palette
queries contribute $O(n\ell)$ bits. Membership construction,
route installation, and a constant number of gathers and scatters,
including residual-cluster initialization below, cost
$O(n\ell^2)$ bits with high probability. Combining these costs
with $M=O(\eta\ell r)$ and $\eta=\Theta(\ell)$ gives the total bit
bound
\begin{equation}
 \begin{aligned}
 &O\!\left(n(M^2+\ell)r\ell
                    +n\eta^2\ell^2+n\ell^2\right)\\
 &\hspace{2em}=O\!\left(n(\log n)^5(\log^* n)^3\right)
 =\widetilde O(n)
 \end{aligned}
 \label{eq:pc-bit-cost}
\end{equation}
with high probability. The round bound is $O(\log^* n)$.
The matching-feasibility tests at the leaders are local computations
and add no communication rounds.

\paragraph{Compatibility with final palette isolation.}
After this stage the uncolored vertices are exactly the cores $F_i$. Section~\ref{sec:finishing} fixes this partial coloring
before sampling its fresh palettes. Its notation $P_2(v)$ refers to
those finishing lists, independently of $P_1(v)$.
For a residual vertex, already colored neighbors forbid only their
actual permanent colors through $\Psi_0(v)$ in
\eqref{eq:fin-pruning}; this includes vertices colored by the
synchronized trial. The lists excluded for uncolored neighbors
in other residual clusters are their finishing lists.
Thus the palette-retention and isolation arguments of
Section~\ref{sec:finishing} apply conditional on the resulting
partial coloring, regardless of how its permanent colors were chosen.

\subsection{Completing the preconditioning proof}
\label{sec:pc-proof}

We first record how to supply the finishing stage with leaders and
routes for the residual clusters.

\begin{lemma}[Initializing the residual clusters]
\label{lem:pc-residual-setup}
Suppose the coloring phases have finished, leaving precisely the
cores $C=D_i\setminus H_i$ of retained almost-cliques uncolored,
and these cores satisfy~\eqref{eq:pc-size}--\eqref{eq:pc-density}.
Using the original almost-cliques' stored routes, in $O(1)$
additional $\CONGEST$ rounds and $O(n\log^2 n)$ total bits with
high probability, we can establish the following information:
\begin{enumerate}[label=(\roman*)]
 \item every residual vertex knows its cluster identifier and
 the identifier of a leader $\ell_C\in C$;
 \item each leader knows the complete membership list of $C$;
 \item the routes of Lemma~\ref{lem:acd-balanced-routing} are
 installed inside every residual cluster.
\end{enumerate}
\end{lemma}

\begin{proof}
Let $w_i$ be the original leader of a retained almost-clique $D_i$.
Its core is nonempty, since
\[
 |D_i\setminus H_i|
 \ge(1-\alpha)\Delta-5\alpha\Delta
 =(1-6\alpha)\Delta>0.
\]
Each member of $D_i$ reports its identifier if it belongs to the
core and a special symbol otherwise.
A two-round gather on the original routes delivers these reports
to $w_i$, which also includes its own report locally.
The original leader selects the minimum reported identifier as
$\ell_C$ and announces it to all members of $D_i$ with a two-round
scatter. This works even if $w_i$ or one of its relays has already
been colored, since colored vertices continue to relay messages.
The residual vertices keep their original cluster identifier and
store the newly announced leader identifier.

Now apply Lemma~\ref{lem:acd-membership} to the residual clusters.
Colored vertices report that they belong to no residual cluster;
every residual member reports its own cluster identifier.
The leader $\ell_C$ belongs to $C$ and knows that identifier, so the
lemma supplies its complete membership list.
Finally, apply Lemma~\ref{lem:acd-balanced-routing}, using fresh
randomness, to install distinct-relay routes inside $C$.
Both lemmas apply with $\varepsilon_{\mathrm r}=\varepsilon$,
and the degree hypothesis follows from the preconditioning
assumption.

The first gather and scatter use $O(n)$ messages in total.
Membership construction and route installation each take
$O(1)$ rounds and $O(n\log^2 n)$ bits with high probability.
Choosing their failure exponents sufficiently large and taking a
union bound proves all three claims within the stated bounds.
\end{proof}

\begin{proof}[Proof of Theorem~\ref{thm:preconditioning}]
On the simultaneous success event, all of $A=S\cup R$ is colored
and all of $F$ is uncolored. The nonempty residual clusters are
exactly
\[
 F_i=D_i\setminus H_i \qquad(D_i\text{ retained}).
\]
Relabel these sets as $C_1,\ldots,C_t$. First,
\[
 |F_i|\le |D_i|\le(1+\alpha)\Delta\le(1+\varepsilon)\Delta.
\]
Second, for $v\in F_i$,
\[
 |N(v)\cap F_i|
 \ge |N(v)\cap D_i|-|H_i|
 \ge(1-\alpha)\Delta-5\alpha\Delta
 =(1-3\varepsilon/5)\Delta
 \ge(1-\varepsilon)\Delta.
\]
This is slightly stronger than the requested density bound.
Third, $v\notin H$ implies $e_D(v)\le e_0$, and all residual
external neighbors belong to other original almost-cliques. Hence
\[
 \left|N(v)\cap\bigcup_{\substack{j\ne i\\D_j\text{ retained}}}F_j\right|
 \le e_D(v)\le e_0=\Delta/\eta.
\]
Sparse vertices have all been colored.
Apply Lemma~\ref{lem:pc-residual-setup} to these cores.
Every residual vertex retains its original cluster label, learns a
leader belonging to the core, and receives its route; each leader
obtains the complete membership list.
This supplies all initialization information promised by the theorem.

Every installed coloring is proper. Virtual slack generation installs
a restriction of a proper coloring. Ordered trials use available
colors and resolve every possible simultaneous conflict by ID.
The synchronized trial assigns distinct candidates inside each
removed almost-clique, tests their availability, and rejects every
external conflict.

The first two calls to Lemma~\ref{lem:pc-high-slack} apply to $S$
with slack at least $a_1\Delta$ and to $O$ with slack at least
$\alpha\Delta/5$, respectively. The third call runs on all of $R'$.
For each $v\in R'\cap D_i$, take $s_v=(a_{\mathrm{sg}}/5)z_i$.
Its effective slack $\sigma_{R'}(v)$ is at least $s_v$, and its
participating degree in $G[R']$, including neighbors in other
almost-cliques, is $O(z_i)$. All three calls have the common lower
bound $s_0=\kappa e_0\ge C'\ell^4$.
Their fixed schedules use $O(\log^* n)$ iterations altogether.
Initial membership and routing, classification, aggregation,
structural probes, leader changes, the synchronized trial, and
residual-cluster initialization use $O(1)$ further rounds.
Section~\ref{sec:pc-implementation} implements each trial iteration
in $O(1)$ rounds, and~\eqref{eq:pc-bit-cost} bounds all transmitted
bits, including initialization.

For probability bookkeeping, choose all logarithmic constants for
failure exponent, for example, $c+12$, and then increase
$C_{\mathrm{pre}}(\varepsilon,c,C_\eta)$ as necessary.
Initial membership and routing, classification, virtual slack
generation, reserve survival, the two estimation steps, leader-route
installation, ordered-trial progress, synchronized matching existence
and progress, insufficient available sub-list entries, bandwidth caps, the
bound on list-intersecting edges, and residual-cluster initialization involve only polynomially many
events. Apply the stated estimates conditional on the preceding
ideal history wherever appropriate, and then take a union bound.
The total failure probability is at most $n^{-c}$.
Every schedule has a fixed round budget. A vertex without a valid
route skips the routed exchange in its scheduled rounds. A vertex or
leader that lacks a required packet or local input skips the operation
that needs it. In particular, a leader with no eligible member report
to select from skips the leader change. A detected construction failure
leaves the affected vertices without new assignments, and an oversized
encoding is replaced by a fixed-size flag. The route checks in
Section~\ref{sec:acd-routing} and these packet-size limits ensure that
every outcome respects the $\CONGEST$ bandwidth. On the simultaneous
success event all of $A$ is colored within the claimed bit bound,
proving the theorem.
\end{proof}

\begin{remark}[Parameters for the finishing routine]
\label{rem:pc-finishing-parameters}
Section~\ref{sec:finishing} uses the residual-cluster conditions
\eqref{eq:pc-size}--\eqref{eq:pc-external} and the leader information
and routes supplied by Theorem~\ref{thm:preconditioning}.
It also requires $\eta\ge L/\varepsilon$, where
$L=\lceil C_L\log n\rceil$. Section~\ref{sec:composition} chooses
$C_\eta$ to meet this inequality after fixing the finishing constants.
\end{remark}

\section{Finishing: coloring the residual clusters} %
\label{sec:finishing}

The third stage extends the partial coloring from
Section~\ref{sec:preconditioning} to all vertices.
Fix that partial coloring and its residual clusters, which satisfy
\eqref{eq:pc-size}--\eqref{eq:pc-external}, before sampling any
palettes for this stage.
Use the fixed $\varepsilon$ from Section~\ref{sec:pre-sampling}, and suppose
$\Delta\ge C_0\log^4 n$ for a sufficiently large constant $C_0$.

By Theorem~\ref{thm:preconditioning}, every residual vertex knows
its cluster label and leader identifier, each leader $\ell_C\in C$
knows the full membership list of $C$, and the gather and scatter
routes of Lemma~\ref{lem:acd-balanced-routing} are already installed.
The preceding stage includes the cost of constructing this information.
The remaining routing primitive applies with
$\varepsilon_{\mathrm r}=\varepsilon$.

Use the notation of Sections~\ref{sec:pre-acd}--\ref{sec:pre-sampling}:
$a_C(v)$ and $\bar a_C$ are the anti-degrees, $\Psi_0(v)$ is the
available palette at the start of this stage, and
$P_{2,1}(v),\ldots,P_{2,T}(v),P_{2,*}(v),P_{2,F}(v)$ are the independently
sampled color sets for finishing, with rates~\eqref{eq:pre-fin-sampling-rates}.
Their union is $P_2(v)$. Lemma~\ref{lem:pre-fin-sampling} supplies the simultaneous
size and multiplicity bounds~\eqref{eq:fin-sampling-event}, with
$L=\lceil C_L\log n\rceil$. We invoke that lemma with exponent
$c+4$ when its failure probability is used in the finishing proof.
The communication-edge bounds~\eqref{eq:pre-fin-edge-bound} are
obtained with any correspondingly larger exponent needed for the
final union bound.
Leaders can reconstruct their members' sampled color sets from shared
randomness, but are not assumed to know the edges of $G[C]$.
The isolation procedure below determines sampled availability
without communicating the full palettes $\Psi_0(v)$.
Assume $\eta\ge L/\varepsilon$.

Probabilistic statements about the chosen matchings refer to the ideal
combinatorial execution. Oversized encodings or failed communication
are handled by fixed-size failure flags and charged to a separate
failure event; we do not condition the palette distributions on the
absence of such failures.

\subsection{Palette isolation} %
\label{sec:fin-pruning}

Recall the full admissible palettes $A(v)$ and sampled admissible
palettes $S_j(v)$ from~\eqref{eq:fin-pruning}. We first prove
that isolation retains enough colors, then implement it with sparse
communication. All subsequent color choices use the $S_j(v)$.

\begin{lemma}[Palette retention at a fixed vertex]
\label{lem:fin-retention}
Fix $v\in C$ and the finishing lists $P_2(u)$ for all vertices
$u\notin C$, assuming each list has size at most $L$. Then
\begin{equation}
 |A(v)|\ge(1-2\varepsilon)(\Delta+1).
 \label{eq:fin-full-retention}
\end{equation}
Suppose $P_{2,j}(v)$ is sampled independently of the outside lists
by including each color with probability $p$, independently across colors.
Then
\begin{equation}
 \Prob\bigl[
 |P_{2,j}(v)\cap A(v)|<(1-3\varepsilon)p(\Delta+1)
 \mid\text{outside palettes}
 \bigr]
 \le \exp\bigl(-\varepsilon^2p(\Delta+1)/2\bigr).
 \label{eq:fin-sampled-retention}
\end{equation}
In particular, for sufficiently large sampling constants, the admissible
sampled palettes $S_*(v)$ and $S_F(v)$ each contain $\Omega(\log n)$ colors
at every vertex with high probability. Moreover, no color in any $S_j(v)$
can conflict with a color in any $S_{j'}(u)$ across an edge joining different residual clusters.
\end{lemma}

\begin{proof}
By~\eqref{eq:pc-density}, $v$ has at most $\varepsilon\Delta$ neighbors
outside $C$, including its already colored neighbors.
Those colored neighbors forbid at most $\varepsilon\Delta$ colors.
By~\eqref{eq:pc-external}, the uncolored external neighbors forbid at most
\[
 \sum_{u\in N_{\mathrm{ext}}(v)}|P_2(u)|
 \le L\Delta/\eta
 \le\varepsilon\Delta
\]
additional colors. Thus
$|A(v)|\ge\Delta+1-2\varepsilon\Delta$, which implies
\eqref{eq:fin-full-retention}.

After conditioning only on the outside palettes, $A(v)$ is fixed and
the indicators of membership in $P_{2,j}(v)$ remain independent.
Consequently $|P_{2,j}(v)\cap A(v)|$ is binomial with mean
$\mu=p|A(v)|\ge(1-2\varepsilon)p(\Delta+1)$.
The threshold in~\eqref{eq:fin-sampled-retention} is at least
$\varepsilon p(\Delta+1)$ below this mean. Since
$\mu\le p(\Delta+1)$, the lower-tail Chernoff bound proves the claim.
Taking $p(\Delta+1)\ge C\varepsilon^{-2}\log n$ and a union bound
proves the simultaneous statement.

Finally, suppose $uv$ joins different residual clusters and
$c'\in S_j(v)$. Since $S_j(v)$ avoids all of $P_2(u)$, and
$S_{j'}(u)\subseteq P_2(u)$, we have $c'\notin S_{j'}(u)$.
Already colored neighbors are excluded by $\Psi_0(v)$.
\end{proof}

Palette isolation takes two rounds. In the first round, the endpoints of
each edge in $\widetilde E_{\mathrm{fin}}$ exchange residual cluster IDs,
with a special symbol for a colored vertex. Shared randomness gives each
vertex its neighbors' lists. An uncolored $v$ can therefore identify every
color in $P_2(v)$ sampled by an uncolored neighbor in another cluster.

In the second round, each colored vertex $u$ sends $\chi(u)$ to every
neighbor $v$ with $\chi(u)\in P_2(v)$. This also covers edges whose
endpoints have disjoint finishing lists, since $u$ received its color
before these lists were sampled. Colored recipients ignore the message.
Each residual vertex removes the colors identified in the two rounds
from its sampled sets, obtaining exactly $S_j(v)$ for every $j$.

The first round uses two messages per edge of $\widetilde E_{\mathrm{fin}}$.
The second uses one message per directed edge of $\widetilde F_\chi$.
By~\eqref{eq:pre-fin-edge-bound}, these sets have sizes $O(n\log^2 n)$
and $O(n\log n)$, respectively, with high probability.
Each message fits in $O(\log n)$ bits, giving $O(n\log^3 n)$ bits in total.

Each member sends its leader a mask in a fixed ordering of its sampled
sets, using Lemma~\ref{lem:acd-balanced-routing}. If the mask length
$\sum_j|P_{2,j}(v)|$ exceeds $L$, the member sends a failure flag in the
same packet slot. Throughout finishing, a leader that receives a failure
flag or misses a required packet declares failure for its cluster and
withholds its final assignments. All exchanges use their scheduled rounds.

\subsection{The finishing theorem} %
\label{sec:fin-overview}

After isolation, every color in an admissible sampled palette is safe
with respect to already colored neighbors and to vertices in other
residual clusters, by Lemma~\ref{lem:fin-retention}. It therefore
remains to choose colors that form a proper coloring inside each
cluster. Our final step will be to find a \emph{palette matching}:
a matching between the remaining vertices and their admissible
sampled colors that assigns a distinct color to every remaining
vertex.

An assignment of distinct colors need not exist for the entire
cluster; in particular, the assumptions allow $|C|>\Delta+1$.
We first reserve common colors for selected pairs of nonadjacent
vertices. This is the role of a \emph{colorful matching}.
Using the definition in Section~\ref{sec:pre-slack}, represent
a colorful matching $M_C$ by triples $(u,v,c')$, where $uv$ is
the anti-edge and $c'$ is its assigned color. The construction in
Section~\ref{sec:fin-colorful} uses the admissible sampled palettes
$S_1,\ldots,S_T,S_*$ for these triples, reserving $S_F$ for the
final palette matching.

For the colorful matching returned by that construction, put
\[
 \begin{gathered}
 t_C=|M_C|,\qquad U_C=C\setminus V(M_C),\\
 D_C=\{c':(u,v,c')\in M_C\},\qquad
 R_C(v)=S_F(v)\setminus D_C\quad(v\in U_C).
 \end{gathered}
\]
The $t_C$ pairs account for $2t_C$ vertices while using only $t_C$
colors. Thus they save $t_C$ colors compared with assigning distinct
colors to those vertices. This saving provides the room needed to
assign distinct colors to the remaining vertices.

The relevant amount of saving is measured by the average anti-degree
$\bar a_C$. Theorem~\ref{thm:fin-colorful} gives
$t_C\ge K_{\mathrm{mat}}\bar a_C\ge4\bar a_C$ with high probability whenever
$\bar a_C\ge1/1000$. Section~\ref{sec:fin-ack} proves that this
guarantee suffices for the final palette matching. It also handles
clusters with $\bar a_C<1/1000$, including those for which the
colorful matching is empty.

More precisely, define the bipartite palette graph $H_C$ with left
side $U_C$, right side $Q\setminus D_C$, and an edge $vc'$ exactly
when $c'\in R_C(v)$. A matching covering $U_C$ assigns distinct
colors to all remaining vertices, avoiding every color reserved by
$M_C$. Together with assigning color $c'$ to both endpoints of each
triple $(u,v,c')\in M_C$, this gives a proper coloring of $C$.
By Hall's theorem, such a palette matching exists exactly when
\[
 \left|\bigcup_{v\in X}R_C(v)\right|\ge|X|
 \qquad\text{for every }X\subseteq U_C.
\]
We therefore define the simultaneous event
\begin{equation}
 \begin{gathered}
 \mathcal E_{\mathrm H}:\quad
 \left|\bigcup_{v\in X}R_C(v)\right|\ge|X|\\
 \text{for every residual cluster $C$ and every $X\subseteq U_C$}.
 \end{gathered}
 \label{eq:fin-hall}
\end{equation}
The analysis below proves that $\mathcal E_{\mathrm H}$ holds with
high probability and that each leader can obtain the information
needed to compute its palette matching within the claimed
communication bounds.

\begin{theorem}[Finishing the coloring]
\label{thm:fin-main}
Given the residual clusters and leader information supplied by
Theorem~\ref{thm:preconditioning}, and under the degree and sampling
conditions above, for every fixed $c\ge1$ and sufficiently large
constants in the algorithm, there is a randomized algorithm in the
stated model that runs in $O(1)$ rounds and, with probability at least
$1-n^{-c}$, extends the given partial coloring to a proper
$[\Delta+1]$-coloring of $G$ while using $O(n\log^3 n)$ total bits.
\end{theorem}

We use the communication primitives from
Section~\ref{sec:acd-routing}. Section~\ref{sec:fin-colorful}
constructs the colorful matchings. Section~\ref{sec:fin-ack} proves the required
Hall condition and completes the proof of
Theorem~\ref{thm:fin-main}.

\subsection{Constructing colorful matchings}
\label{sec:fin-colorful}

We construct colorful matchings as defined in
Section~\ref{sec:pre-slack}, using the admissible sampled palettes
for the current phase.

\begin{theorem}[Colorful matching with near-linear communication]
\label{thm:fin-colorful}
Under the assumptions of this section, with probability at least
$1-n^{-c}$, all clusters with $\bar a_C\ge1/1000$ obtain colorful
matchings of size at least $K_{\mathrm{mat}}\bar a_C$ whose colors belong to their
admissible sampled palettes. The construction takes $O(1)$
$\CONGEST$ rounds and $O(n\log^3 n)$ total bits with high probability.
For clusters below this anti-degree threshold, the construction still
returns a valid colorful matching, but no positive size is asserted.
Conditional on the outside finishing lists, the matching chosen in
the ideal combinatorial execution is independent of the final sampled
color sets $P_{2,F}(v)$ for $v\in C$.
\end{theorem}

The two sampling regimes follow~\cite[Section~7]{FGHKN23}, building on
the colorful-matching argument of~\cite[Lemma~3.2]{ACK19}. The high
anti-degree routine uses the singleton proposals of~\cite[Algorithm~8]{FGHKN23}.
For low anti-degree, the leader greedily selects compatible records.
Appendix~\ref{app:fin-matching} proves that, with high probability, every
maximal colorful matching in the full low-case sample meets the target.

\paragraph{Availability after isolation.}
Fix a cluster $C$ and the outside finishing lists, each of size at
most $L$. The full admissible palettes $A(v)$, $v\in C$, are then
fixed, and the Bernoulli color-inclusion trials inside $C$ remain
mutually independent.
For a set $F\subseteq\overline E(C)$ of anti-edges and a set
$D\subseteq Q$ of colors, define
\[
 \operatorname{avail}_D(F)
   =\sum_{uv\in F}|A(u)\cap A(v)\cap D|.
\]
This counts the anti-edge--color pairs that are admissible before
sampling. It is the availability quantity used in
\cite[Section~7]{FGHKN23}.

The analogue of \cite[Lemma~7.1]{FGHKN23} follows from
Lemma~\ref{lem:fin-retention}: for every anti-edge $uv$ in $C$,
\[
 |A(u)\cap A(v)|
 \ge |A(u)|+|A(v)|-(\Delta+1)
 \ge(1-4\varepsilon)(\Delta+1).
\]
Since $C$ has $|C|\bar a_C/2$ anti-edges,
\begin{equation}
 \operatorname{avail}_Q(\overline E(C))
 \ge \frac{|C|\bar a_C}{2}(1-4\varepsilon)(\Delta+1)
 \ge \frac{\bar a_C\Delta^2}{3}.
 \label{eq:fin-anti-availability}
\end{equation}
The same availability estimate applies after deleting endpoints and colors.
Write $a=\bar a_C$. Fix sets $W\subseteq C$ and $D\subseteq Q$ of sizes
$2t$ and $t$, respectively, and let $F_W$ consist of the anti-edges
with both endpoints outside $W$. By~\eqref{eq:pc-size}--\eqref{eq:pc-density},
every vertex has anti-degree at most $2\varepsilon\Delta$.
Deleting $W$ thus removes at most $4t\varepsilon\Delta$ anti-edges,
each contributing at most $\Delta+1$ colors. Each deleted color costs
at most $|C|a/2\le 2\varepsilon\Delta^2$ further incidences.
Consequently, whenever $t<K_{\mathrm{mat}}a$,
\begin{equation}
 \operatorname{avail}_{Q\setminus D}(F_W)
 \ge a\Delta^2/3-10t\varepsilon\Delta^2
 \ge a\Delta^2/6,
 \label{eq:fin-residual-availability}
\end{equation}
where the last inequality uses $K_{\mathrm{mat}}<1/(1000\varepsilon)$.
This bound holds for every choice of the deleted sets.

\paragraph{High average anti-degree.}
Every cluster first runs the following routine; its high-probability
size guarantee applies when $\bar a_C\ge\beta$.
The leader starts with an empty tentative matching $M$.
It knows the sampled color sets from shared randomness and all admissible
sampled palettes from the masks gathered using
Lemma~\ref{lem:acd-balanced-routing}.
In particular, it can test membership in every $S_i(v)$.
For each $i=1,\ldots,T$, it declares $v$ active precisely when
\begin{enumerate}[label=(\roman*)]
 \item $v$ is not an endpoint of an earlier pair;
 \item $P_{2,i}(v)$ consists of exactly one color, say $c_v$;
 \item $c_v\in S_i(v)$ and $c_v$ has not been used by an earlier pair.
\end{enumerate}
Before scattering the active bits by Lemma~\ref{lem:acd-balanced-routing},
the leader forms the active color classes
$A_{i,c'}=\{v\in C:v\text{ is active and }c_v=c'\}$.
It declares failure if any class exceeds $L$ and sends inactive bits in
that case. The multiplicity bounds in~\eqref{eq:fin-sampling-event}
ensure that every active class fits.

Vertices exchange their active bits only on edges $uv$ for which
$P_{2,i}(u)=P_{2,i}(v)=\{c\}$ for some color $c$. Shared randomness
makes these edges locally recognizable. An active vertex $v$ with proposal $c_v$
then knows $N(v)\cap A_{i,c_v}$: active equal-color external neighbors
are impossible by Lemma~\ref{lem:fin-retention}.
With fresh independent shared random vectors of
$L+\lceil(c+10)\log_2 n\rceil$ bits, it sends the sketch
\[
 y_v=\bigoplus_{u\in N(v)\cap A_{i,c_v}}z_{i,\ell_C,v,u,c_v}
\]
to its leader in the one-packet gather. For each active $v$ the leader
decodes over the candidate set $A_{i,c_v}\setminus\{v\}$. It declares
failure if the column matrix lacks full column rank or the sketch is
inconsistent. By~\eqref{eq:acd-rank-bound}, the leader recovers every
adjacency row with high probability. For each class containing an anti-edge,
it selects one such anti-edge, using a fixed ID order, and adds its
endpoints with that class's color to $M$.

Different classes cannot produce pairs sharing an endpoint, because
each active vertex has exactly one proposal. Previously used colors
and endpoints were excluded. Thus all additions are valid.
The leader keeps these as tentative assignments; vertices need not
announce or commit their colors during this construction.

Lemma~\ref{lem:fin-high-progress} gives at least $\bar a_C/5000$
new pairs in a phase except with probability
$B_{\mathrm H}e^{-b_{\mathrm H}\bar a_C}$, provided the remaining
availability is at least $\bar a_C\Delta^2/6$.
Apply~\eqref{eq:fin-residual-availability} with $W=V(M)$ and $D$ the
colors of $M$. This gives the required availability at the start of
every phase with $|M|<K_{\mathrm{mat}}\bar a_C$.
Condition on the local history of $C$ at the start of phase $i$, defined in
Appendix~\ref{app:fin-high}. The sets %
$P_{2,i}(v)$, $v\in C$, are sampled independently of that history, and the routine
above uses the singleton-proposal selection rule. The availability
invariant permits the progress estimate in each phase before the
target is reached. If all these phases succeed, the routine adds
at least $T\bar a_C/5000\ge K_{\mathrm{mat}}\bar a_C$ pairs over
$T=\lceil5000K_{\mathrm{mat}}\rceil$ phases or reaches the target earlier.
A union bound over the fixed number of phases therefore gives
\begin{equation}
 \Prob[|M|<K_{\mathrm{mat}}\bar a_C\mid\text{outside palettes}]
       \le T B_{\mathrm H}e^{-b_{\mathrm H}\bar a_C}.
 \label{eq:fin-high-success}
\end{equation}
For $\bar a_C\ge\beta=C_\beta\log n$, the right side is at most
$T B_{\mathrm H}n^{-b_{\mathrm H}C_\beta/\ln2}$.
Choosing $C_\beta$ sufficiently large makes this at most
$n^{-(c+4)}$. The gathers, scatters, and sketches implement this
combinatorial routine; their failure probabilities are added separately.

Each phase uses a constant number of one-packet gathers, scatters,
and direct exchanges. The equal-proposal communication graph has
degree at most $L$ on~\eqref{eq:fin-sampling-event}.
Thus the constant number of phases costs $O(1)$ rounds and
$O(n\log^2 n)$ bits, including their short encodings.

\paragraph{Low average anti-degree: candidate records.}
Set $h=\lceil K_{\mathrm{mat}}\beta\rceil$.
If the high-case routine returns at least $h$ pairs, the cluster keeps
that matching. Otherwise it discards the tentative matching and uses
the independently sampled color sets $P_{2,*}$ as follows.
This decision depends only on the observed matching size and does not
require knowledge of $\bar a_C$.
The procedure below is well-defined for every value of $\bar a_C$;
the range $1/1000\le\bar a_C\le\beta$ is needed only for its
high-probability size guarantee.

A candidate triple, also called a record, is a triple $(v,u,c')$ with
\[
 \ID(v)<\ID(u),\qquad uv\notin E(G),\qquad
 c'\in S_*(v)\cap S_*(u),\qquad u,v\in C.
\]
The record is owned by $v$, its endpoint of smaller ID.
Two records are \emph{compatible} if their endpoint sets are disjoint
and their colors are different; otherwise they \emph{conflict}.
A family of pairwise compatible records is exactly a colorful
matching using the admissible sampled palettes $S_*$.
Write $\mathcal F_C$ for the full family of these records.
By~\eqref{eq:fin-sampling-event}, there are at most $L^2$ records
containing a specified endpoint and at most $\binom L2$ records with
a specified color. Consequently the record conflict graph has
maximum degree at most
\[
 D_0=2L^2+\binom L2.
\]
In particular, any collection of at least
\begin{equation}
 B_0=(D_0+1)h=O(\log^3 n)
 \label{eq:fin-record-threshold}
\end{equation}
records contains $h$ compatible records: repeatedly choose one record
and delete it and its at most $D_0$ conflicts.
This deletion includes records sharing its color, even when their
endpoints are disjoint.

\paragraph{Counting records without listing nonneighbors.}
The leader computes
\[
 T_v=\{(u,c'):u\in C,\ \ID(u)>\ID(v),\
                    c'\in S_*(v)\cap S_*(u)\}.
\]
The leader computes $T_v$ from the admissible palettes and checks
$|T_v|\le L^2$ for every $v$ before selecting owners. It declares
failure if the check fails. On edges $uv$ where the two $P_{2,*}$
sets intersect, endpoints exchange their admissible $*$-palette masks.
Each endpoint sends one $O(\log n)$-bit packet, using an empty mask
for a colored vertex and a failure flag for an oversized mask. A vertex
that needs a flagged mask relays the flag to its leader in its count
packet. These exchanges use a subset of $\widetilde E_{\mathrm{fin}}$,
so~\eqref{eq:pre-fin-edge-bound} bounds their total cost by
$O(n\log^3 n)$ bits with high probability.
Vertex $v$ computes
\[
 d_v=\sum_{\substack{u\in N(v)\\\ID(u)>\ID(v)}}
                    |S_*(v)\cap S_*(u)|
\]
and sends this count to the leader using
Lemma~\ref{lem:acd-balanced-routing}.
External neighbors contribute zero because their admissible palettes
are disjoint from $S_*(v)$.
Therefore
\begin{equation}
 b_v=|T_v|-d_v
 \label{eq:fin-record-count}
\end{equation}
is exactly the number of records owned by $v$.
Neither this count nor the subsequent encoding requires $v$ to know
its nonneighbors or the membership list of its cluster.

If $\sum_v b_v<B_0$, the leader selects every vertex with $b_v>0$.
Otherwise it selects positive-count vertices in ID order until the
sum of their counts is at least $B_0$.
Because each $b_v\le L^2$, the selected vertices own at most
$B_0+L^2$ records and there are at most $B_0+L^2=O(\log^3 n)$ selected
vertices.
The leader sends one selection bit to each vertex.

\paragraph{Recovering the selected records.}
Let $b'=L^2+\lceil(c+10)\log_2 n\rceil$.
Use independent shared random vectors
$z_{\ell_C,v,u,c'}\in\mathbb F_2^{b'}$, independent also of the
selection of owners.
A selected vertex sends
\[
 y_v=
 \bigoplus_{\substack{u\in N(v)\\\ID(u)>\ID(v)}}
 \ \bigoplus_{c'\in S_*(v)\cap S_*(u)}z_{\ell_C,v,u,c'}.
\]
For each selected owner $v$, the leader decodes the adjacent
candidates over the columns indexed by $T_v$ and takes their complement
to obtain its records. It declares failure if the columns lack full
column rank or the sketch is inconsistent. Since $|T_v|\le L^2$ and
selection precedes the sketch randomness,~\eqref{eq:acd-rank-bound}
bounds the probability of a decoding failure.

An encoding has $O(\log^2 n)$ bits, so it is split into
$O(\log n)$ packets. There are $O(\log^3 n)$ selected vertices;
hence the total number of packets in a cluster is $O(\log^4 n)$.
The leader knows every packet count from the selected-owner set and
the fixed encoding length.
For sufficiently large $C_0$, this number is at most $\rho\Delta$
for, say, $\rho=(1-3\varepsilon)/4$.
Lemma~\ref{lem:acd-concentrated-routing} gathers all encodings in
$O(1)$ rounds. Sending an entire encoding over a single parent edge
would not give this round bound.

\paragraph{Greedy selection.}
The leader scans the recovered records in lexicographic order of their
endpoint IDs and color. It accepts a record if both endpoints and its
color are unused, stopping after $h$ acceptances or at the end of the
scan. This takes polynomial local time.

If at least $B_0$ records were recovered, each acceptance eliminates at
most $D_0+1$ records, including itself. Thus the scan reaches $h$.
Otherwise all of $\mathcal F_C$ was recovered. If the scan ends before
reaching $h$, every rejected record conflicts with an accepted record,
so the output is maximal in $\mathcal F_C$. The sampling bound in
Lemma~\ref{lem:fin-low-maximal} applies to every such maximal output.

\begin{proof}[Proof of Theorem~\ref{thm:fin-colorful}]
Put $a=\bar a_C$. If $a\ge\beta$,~\eqref{eq:fin-high-success} gives at
least $K_{\mathrm{mat}}a$ pairs except with probability $n^{-(c+4)}$
for fixed outside lists of size at most $L$. On success the integer
output size is at least $h=\lceil K_{\mathrm{mat}}\beta\rceil$, so the
leader keeps it.

If $1/1000\le a<\beta$, any output of size at least $h$ meets the
target. On~\eqref{eq:fin-sampling-event} and after correct record
recovery, a smaller greedy output is maximal in $\mathcal F_C$. Its
failure to meet the target therefore requires the event bounded in
Lemma~\ref{lem:fin-low-maximal}. Fixing the outside lists leaves the
internal singleton-proposal, $*$ and final samples mutually independent.
The branch decision uses only the singleton proposals, so the lemma
applies also when the low-case routine is invoked. The ideal greedy
scan uses only $*$ records. Thus under the same conditioning the
chosen matching is independent of $P_{2,F}(C)$ in either branch.
Every accepted triple uses a fresh common admissible color on two
previously unused endpoints, so the output is valid also when $a<1/1000$.

The sparse mask exchange costs $O(n\log^3 n)$ bits by
\eqref{eq:pre-fin-edge-bound}.
The counts, flags, high-case encodings, and route setup cost at most
$O(n\log^2 n)$ further bits.
For a low-case cluster, the concentrated gather costs
$O(\log^6 n)$ bits by Lemma~\ref{lem:acd-concentrated-routing}.
There are $O(n/\Delta)$ clusters, since every nonempty residual cluster
has size at least $(1-\varepsilon)\Delta$.
Thus all concentrated gathers use
\[
 O\!\left(\frac n\Delta\log^6 n\right)=O(n\log^2 n)
\]
bits when $\Delta\ge C_0\log^4 n$.
Every communication stage has constant length and there are only a
constant number of high-case phases. Hence the round bound is $O(1)$.
A union bound, with the sampling and encoding constants chosen for
failure exponent $c+O(1)$, proves the theorem.
\end{proof}

\subsection{The final palette matching}
\label{sec:fin-ack}

We prove that the final sampled palettes satisfy
\eqref{eq:fin-hall} with high probability, including in clusters with
$\bar a_C<1/1000$. The proof uses independence across colors in the
Bernoulli color-inclusion trials, together with the external-degree bound
at both endpoints of an inter-cluster edge.

Throughout this subsection, the partial coloring and residual clusters
are fixed before sampling the finishing color sets, as stipulated at
the beginning of Section~\ref{sec:finishing}. We continue to analyze the
ideal combinatorial execution; communication failures are included
separately in the final probability bound.

\paragraph{Parameters and notation.}
Put $p=p_F$ and recall the marginal inclusion probability $q$
from Section~\ref{sec:pre-sampling}. It is the same for every
vertex and color.
Recall that $q\Delta\le L$ was already ensured by
\eqref{eq:pre-q-bound} and Lemma~\ref{lem:pre-fin-sampling}.
The assumption $\eta\ge L/\varepsilon$ then implies
\begin{equation}
 p\frac{\Delta}{\eta}\le q\frac{\Delta}{\eta}\le\varepsilon.
 \label{eq:fin-hall-pruning-scale}
\end{equation}
Increase $C_0$ if necessary so that $p\le1/2$, and write
\[
 p_{\mathrm{keep}}=(1-2\varepsilon)p,\qquad C_{\mathrm{Hall}}=8(c+10).
\]
We choose $C_F$ sufficiently large that
\begin{equation}
 \frac{p\Delta}{5}\ge C_{\mathrm{Hall}}\ln n,
 \qquad
 p_{\mathrm{keep}}\frac{(1-\varepsilon)\Delta}{2}
       \ge 2C_{\mathrm{Hall}}\ln n.
 \label{eq:fin-hall-sampling-scale}
\end{equation}
These conditions concern constants only, since
$p\Delta=C_F\log n$. The constants can be selected in the order
$C_F,C_L,C_0$, after those required by the matching construction.
All earlier concentration and routing requirements can still be met
by increasing the relevant constants.

For a fixed cluster $C$, write
\[
 m=|C|,\qquad a=\bar a_C,\qquad
 Z_C(X)=\left|\bigcup_{v\in X}S_F(v)\right|
 \quad(X\subseteq C).
\]
The quantity $Z_C(X)$ counts colors before the removal of the matching
colors $D_C$.

\begin{lemma}[Probability of missing one color]
\label{lem:fin-hall-one-color}
Fix $C$, a set $X\subseteq C$ independently of the palette sampling,
and a color $c'\in Q$. Define
\[
 W_{c'}=\{v\in X:c'\in\Psi_0(v)\},\qquad
 d_{c'}=|W_{c'}|.
\]
Then
\begin{equation}
 \Prob\!\left[c'\notin\bigcup_{v\in X}S_F(v)\right]
       \le \exp(-p_{\mathrm{keep}} d_{c'}).
 \label{eq:fin-hall-one-color}
\end{equation}
For fixed $C,X$, the events on the left-hand side are independent as
$c'$ ranges over $Q$.
\end{lemma}

\begin{proof}
Both $\Psi_0$ and $W_{c'}$ are fixed before sampling. For every
initially uncolored vertex $u\notin C$, put
\[
 b_u=|N(u)\cap W_{c'}|,\qquad
 I_u=\mathbf 1_{\{c'\in P_2(u)\}}.
\]
Only vertices with $b_u>0$ are relevant. Such a vertex belongs to a
different residual cluster. Applying~\eqref{eq:pc-external} at $u$
gives $b_u\le \frac{\Delta}{\eta}$. Applying the same bound at vertices of $W_{c'}$
gives
\begin{equation}
 \sum_{u\notin C\,:\,u\text{ initially uncolored}}b_u
 =\sum_{v\in W_{c'}}|N_{\mathrm{ext}}(v)|
 \le d_{c'}\frac{\Delta}{\eta}.
 \label{eq:fin-hall-external-incidences}
\end{equation}
The variables $I_u$ are independent Bernoulli variables with parameter
$q$ and are independent of the final sampled color sets $P_{2,F}(v)$
for $v\in C$.

Let $H_{c'}\subseteq W_{c'}$ consist of the vertices that lose $c'$
because $c'$ belongs to the finishing list of an uncolored external
neighbor.
Then $|H_{c'}|\le\sum_u b_u I_u$. Conditional on the outside trials
for $c'$, that color is absent from $\bigcup_{v\in X}S_F(v)$ exactly
when no vertex $v\in W_{c'}\setminus H_{c'}$ includes $c'$ in its final
sampled color set $P_{2,F}(v)$. With $\lambda=-\ln(1-p)$, it follows that
\begin{align*}
 \Prob\!\left[c'\notin\bigcup_{v\in X}S_F(v)\right]
 &=\E\!\left[(1-p)^{d_{c'}-|H_{c'}|}\right]\\
 &\le e^{-\lambda d_{c'}}
       \E\!\left[e^{\lambda\sum_u b_u I_u}\right]\\
 &=e^{-\lambda d_{c'}}
       \prod_u\left(1-q+q e^{\lambda b_u}\right)\\
 &\le\exp\!\left(-\lambda d_{c'}
                  +q\sum_u(e^{\lambda b_u}-1)\right).
\end{align*}
The product uses independence of the variables $I_u$, and the
last inequality uses $1+x\le e^x$.
Since $p\le1/2$, we have $p\le\lambda\le2p$. Therefore
\eqref{eq:fin-hall-pruning-scale} implies
$\lambda b_u\le\lambda \frac{\Delta}{\eta}\le2\varepsilon$. Using
$e^x-1\le xe^{2\varepsilon}$ for $0\le x\le2\varepsilon$ and
\eqref{eq:fin-hall-external-incidences}, we obtain
\[
 q\sum_u(e^{\lambda b_u}-1)
 \le q\lambda e^{2\varepsilon}d_{c'}\frac{\Delta}{\eta}
 \le2\varepsilon\lambda d_{c'}.
\]
The last inequality uses $q\frac{\Delta}{\eta}\le\varepsilon$ and
$e^{2\varepsilon}\le2$. Substituting this estimate into the
preceding bound gives
\[
 \Prob\!\left[c'\notin\bigcup_{v\in X}S_F(v)\right]
 \le e^{-(1-2\varepsilon)\lambda d_{c'}}
 \le e^{-(1-2\varepsilon)p d_{c'}},
\]
which proves~\eqref{eq:fin-hall-one-color}.

For each $c'$, the event under consideration depends only on the
color-inclusion trials for $c'$ in $P_{2,F}(v)$ for $v\in C$ and in
all sampled color sets for uncolored external vertices. Trials for
distinct colors are mutually independent. This proves the last assertion.
\end{proof}

\begin{lemma}[Uniform expansion for large subsets]
\label{lem:fin-hall-large}
With probability at least $1-n^{-(c+6)}$, the following holds for every
residual cluster $C$. For every $X\subseteq C$ of size $k>m/2$ and
every integer $t\ge0$ such that $2t\le m-k$ and $4a\le t+1$,
\[
 Z_C(X)\ge k+t.
\]
\end{lemma}

\begin{proof}
Fix $C,X,t$ before exposing any finishing samples, and put $d=m-k$.
For $c'\in Q$, let $d_{c'}$ count the vertices $v\in X$ with
$c'\in\Psi_0(v)$. Each $v$ has at most
$\Delta-m+1+a_C(v)$ neighbors outside $C$, so $|\Psi_0(v)|\ge m-a_C(v)$.
Summing over $X$ gives
\[
 u:=\frac1k\sum_{c'\in Q}d_{c'}
 =\frac1k\sum_{v\in X}|\Psi_0(v)|
 \ge m-\frac{ma}{k}\ge m-2a.
\]
Also $u\le |Q|\le n$.

Let $Y_{c'}$ indicate that $c'$ occurs in $\bigcup_{v\in X}S_F(v)$.
Lemma~\ref{lem:fin-hall-one-color} gives independent $Y_{c'}$ with
$\Prob[Y_{c'}=0]\le e^{-p_{\mathrm{keep}}d_{c'}}$.
Set $x=n^{-C_{\mathrm{Hall}}}$. By~\eqref{eq:fin-hall-sampling-scale} and
$k>m/2\ge(1-\varepsilon)\Delta/2$, we have $e^{-p_{\mathrm{keep}}k}\le x^2$.
The function $g(z)=\ln(x+(1-x)e^{-p_{\mathrm{keep}}z})$ is convex.
Since $g(0)=0$, the chord inequality on $[0,k]$ gives
$g(d_{c'})\le (d_{c'}/k)g(k)$. Exponentiating yields
\[
 \E[x^{Y_{c'}}]\le x+(1-x)e^{-p_{\mathrm{keep}}d_{c'}}
 \le [x(1+x)]^{d_{c'}/k}.
\]
Taking the product and using $(1+x)^n\le e^{nx}\le2$, we obtain
$\E[x^{Z_C(X)}]\le x^u(1+x)^u\le 2x^{m-2a}$.

If $Z_C(X)<k+t$, integrality gives $x^{Z_C(X)}\ge x^{k+t-1}$.
By Markov's inequality,
\[
 \Prob[Z_C(X)<k+t]\le 2x^{d-t-2a+1}
 \le 2n^{-C_{\mathrm{Hall}}(d/4+1/2)}.
\]
Indeed, $2a\le(t+1)/2$ and $t\le d/2$. For each $d$ there are at most
$n$ clusters, $n^d$ choices of $X$ per cluster and $n$ choices of $t$.
The probability of any violation is therefore at most
\[
 2n^{2-C_{\mathrm{Hall}}/2}\sum_{d=0}^{n}n^{-(C_{\mathrm{Hall}}/4-1)d}
 \le 4n^{2-C_{\mathrm{Hall}}/2}\le n^{-(c+6)}
\]
for $C_{\mathrm{Hall}}=8(c+10)$ and $n\ge2$.
\end{proof}

\begin{lemma}[Hall's condition after the colorful matching]
\label{lem:fin-hall}
For the ideal matching construction, put $t_C=|M_C|$ and define
\begin{equation}
 \mathcal E_{\mathrm M}
 =\{\,4\bar a_C\le t_C+1\ \text{for every residual cluster }C\,\}.
 \label{eq:fin-hall-matching-event}
\end{equation}
For sufficiently large constants in the sampling probabilities,
\[
 \Prob[\mathcal E_{\mathrm M}\cap\neg\mathcal E_{\mathrm H}]
 \le n^{-(c+2)}.
\]
\end{lemma}

\begin{proof}
Fix a cluster $C$ and abbreviate $t=t_C$, $U=U_C$, and $D=D_C$.
The matching is colorful, so $|U|=m-2t$ and $|D|=t$.
We prove Hall's condition separately for small and large subsets of
$U$. The conditioning used in these two parts is different.

\paragraph{Small subsets.}
Fix any realization of the outside finishing lists in which each
list has size at most $L$. Conditional on these lists, the admissible
sets $A(v)$, $v\in C$, are fixed. Next condition on any realization
of $M_C$ of positive conditional probability. By the independence
assertion in Theorem~\ref{thm:fin-colorful}, the trials in $P_{2,F}(C)$
remain mutually independent with their original probabilities.
Thus $U,D,t$ are fixed, and
Lemma~\ref{lem:fin-retention} gives
$|A(v)|\ge(1-2\varepsilon)(\Delta+1)$.

Let $X\subseteq U$ have size $1\le k\le m/2$ and let
$Y\subseteq Q\setminus D$ have size $k-1$. The inequalities
$k\le m/2$ and $k\le m-2t$ imply $t+k\le3m/4$.

Therefore every $v\in X$ satisfies
\begin{align*}
 |A(v)\setminus(D\cup Y)|
 &\ge(1-2\varepsilon)(\Delta+1)-t-(k-1)\\
 &\ge(1-2\varepsilon)(\Delta+1)-3m/4+1\\
 &\ge\left(\tfrac14-\tfrac{11}{4}\varepsilon\right)\Delta
 \ge\Delta/5.
\end{align*}
The penultimate inequality uses $m\le(1+\varepsilon)\Delta$.
For $\bigcup_{v\in X}R_C(v)$ to be contained in $Y$, all final
trials indexed by these remaining vertex--color pairs must fail.
Consequently,
\[
 \Prob\!\left[\bigcup_{v\in X}R_C(v)\subseteq Y
   \,\middle|\,\text{outside palettes},M_C\right]
 \le e^{-pk\Delta/5}\le n^{-C_{\mathrm{Hall}}k}. %
\]
There are at most $n^k$ choices of $X$ and at most $n^{k-1}$ choices
of $Y$. If Hall's condition fails for $X$, its color neighborhood is
contained in some such $Y$. There are enough colors to extend that
neighborhood to size $k-1$: indeed,
$|Q\setminus D|\ge(1-2\varepsilon)(\Delta+1)-t>k-1$
by the same inequalities above. A union bound thus bounds the
conditional probability of a small-subset failure by
\[
 \sum_{k=1}^{n}n^{-(C_{\mathrm{Hall}}-2)k}.
\]
This bound is uniform over the fixed outside palettes and the
realization of $M_C$, so it remains valid after averaging over them.
A union bound over clusters gives at most $n^{-(c+6)}$ for a
small-subset failure while all outside palette sizes are at most $L$.
The probability that any finishing list exceeds this size is at most
$n^{-(c+4)}$ by Lemma~\ref{lem:pre-fin-sampling}, invoked with
exponent $c+4$.

\paragraph{Large subsets.}
On $\mathcal E_{\mathrm M}$, every $X\subseteq U$ of size $k>m/2$
satisfies $4a\le t+1$ and $2t\le m-k$. The simultaneous event of
Lemma~\ref{lem:fin-hall-large} applies to these $X,t$ even though the
matching was chosen from the samples. Removing its $t$ colors gives
\[
 \left|\bigcup_{v\in X}R_C(v)\right|
 =\left|\left(\bigcup_{v\in X}S_F(v)\right)\setminus D\right|
 \ge Z_C(X)-t\ge k.
\]
This includes the case $t=0$. Adding the large-set, small-set and
list-size failure probabilities gives
\[
 \Prob[\mathcal E_{\mathrm M}\cap\neg\mathcal E_{\mathrm H}]
 \le 2n^{-(c+6)}+n^{-(c+4)}\le n^{-(c+2)}.
\]
\end{proof}

\paragraph{The leader's final computation.}
Each leader knows $M_C$ and all admissible sampled palettes from the
masks gathered earlier. It constructs the bipartite graph with left
side $U_C$, right side $Q\setminus D_C$, and an edge $vc'$ exactly
when $c'\in R_C(v)$. It computes a maximum matching locally.
If this matching does not cover $U_C$, the cluster reports failure.
Otherwise, the leader assigns each vertex of $U_C$ its matched color
and assigns both endpoints of every triple in $M_C$ the color of that
triple. A single scatter using
Lemma~\ref{lem:acd-balanced-routing} sends the resulting color to
each vertex. No knowledge of the remaining edges of $G[C]$ is needed
for this computation.

\begin{proof}[Proof of Theorem~\ref{thm:fin-main}]
Choose the constants in the preceding matching and communication
lemmas for failure exponent $c+2$, increasing them further as needed
for the bounds in this subsection. When $\bar a_C\ge1/1000$,
Theorem~\ref{thm:fin-colorful} supplies $t_C\ge4\bar a_C$ with high
probability simultaneously over these clusters. When $\bar a_C<1/1000$,
we have $4\bar a_C<1\le t_C+1$, even if the matching is empty. Thus
\[
 \Prob[\neg\mathcal E_{\mathrm M}]\le n^{-(c+2)}.
\]
Lemma~\ref{lem:fin-hall} therefore gives
\[
 \Prob[\neg\mathcal E_{\mathrm H}]
 \le \Prob[\neg\mathcal E_{\mathrm M}]
      +\Prob[\mathcal E_{\mathrm M}\cap\neg\mathcal E_{\mathrm H}]
 \le2n^{-(c+2)}.
\]
On $\mathcal E_{\mathrm H}$, Hall's theorem supplies a matching
covering $U_C$ in every leader's bipartite graph, so the local maximum
matching computation finds one.

The resulting coloring is proper. Vertices of $U_C$ receive distinct
colors, all outside $D_C$. The triples of $M_C$ use distinct colors,
and the only two vertices sharing any one of those colors are the
nonadjacent endpoints of that triple. Every assigned color belongs
to one of the vertex's admissible sampled palettes. Hence
Lemma~\ref{lem:fin-retention} excludes conflicts across residual
clusters and conflicts with already colored vertices.

The final bipartite matching is a local computation. Its input
palettes were already gathered, and the final scatter adds two
rounds and $O(n\log n)$ bits. Together with
Theorem~\ref{thm:fin-colorful}, the total bounds remain $O(1)$ rounds
and $O(n\log^3 n)$ bits. All failures of the implemented matching
construction, routing, encodings, and fixed-size communication are
covered by the preceding failure events; their total probability
can be made at most $n^{-(c+2)}$ by the same constant choices.
On the complement of these events the implemented execution agrees
with the ideal execution analyzed above and respects the claimed
communication bound. The overall failure probability is at most
$3n^{-(c+2)}\le n^{-c}$ for $n\ge2$. This proves the theorem.
\end{proof}

\section{Proof of the main theorem} %
\label{sec:composition}

We now combine the three stages, including their initialization
costs, handle the degree range outside the preconditioning
hypothesis, and prove Theorem~\ref{thm:main}, which we restate.

\begin{restatedmain}[Main result]
For every fixed $c\ge1$ and $\delta>0$, there is a randomized algorithm in the
shared-randomness $KT_1$-$\CONGEST$ model that, with probability at least
$1-n^{-c}$, computes a proper $[\Delta+1]$-coloring while using
$\widetilde O(n)$ total bits. Let $C_\star$ be a sufficiently large constant
depending on $c$. The algorithm runs in
\begin{enumerate}[label=(\roman*)]
\item $O(\log^* n)$ rounds if $\Delta\ge C_\star\log^5 n$;
\item $O(\log^* n)$ rounds if $\log^{2+\delta}n\le\Delta<C_\star\log^5 n$;
\item $O(\log^3\log n)$ rounds in all other cases.
\end{enumerate}
In case~(i) it is the algorithm of
Sections~\ref{sec:acd}--\ref{sec:finishing}; in cases~(ii) and~(iii) it runs
the algorithms of~\cite{HNT21}.
\end{restatedmain}

\begin{proof}[Proof of Theorem~\ref{thm:main}]
Fix the desired failure exponent $c\ge1$, and choose all
subroutines' constants for failure exponent $c+10$.
If $\Delta=0$, every vertex outputs color $1$ without communication.
Assume henceforth that $\Delta\ge1$.

\paragraph{Large degrees.}
Fix $\varepsilon$ as in Section~\ref{sec:pre-sampling} and set
$K_{\mathrm{mat}}=4$ in the finishing routine.
Choose the finishing constants and its palette bound
$L=\lceil C_L\log n\rceil$ as in Section~\ref{sec:finishing}.
Set
\[
 \eta=\lceil C_\eta\log n\rceil,
 \qquad C_\eta\ge (C_L+1)/\varepsilon.
\]
Since $\log n\ge1$, we have $L\le(C_L+1)\log n$ and hence
$\eta\ge L/\varepsilon$. Let $C_{\mathrm{pre}}$, $C_0$, and $K_0$ be the
degree-threshold constants for preconditioning, finishing, and
decomposition, respectively, and take
$C_\star\ge\max\{C_{\mathrm{pre}},C_0,K_0\}$. Then
$\Delta\ge C_\star\log^5 n$ meets all three degree thresholds.

Run Algorithm~\ref{alg:acd} with
decomposition parameter $\varepsilon/270$.
Theorem~\ref{thm:acd-main} produces an
$(\varepsilon/10,\varepsilon/1080)$-almost-clique decomposition.
By Lemma~\ref{lem:acd-leader}, each accepted label identifies a
leader belonging to its almost-clique, as required by
Theorem~\ref{thm:preconditioning}.
Apply that theorem, including the construction of the original
routes and the residual-cluster initialization.
Its output satisfies all structural and information requirements
of Theorem~\ref{thm:fin-main}.
Use fresh randomness for the finishing routine, which extends
the partial coloring to a proper $[\Delta+1]$-coloring.

The decomposition takes $O(1)$ rounds, preconditioning takes
$O(\log^* n)$ rounds,
and finishing takes $O(1)$ rounds.
Their total bit costs are, respectively,
\[
 O(n\log^2 n),\qquad
 O\!\left(n(\log n)^5(\log^* n)^3\right),\qquad
 O(n\log^3 n).
\]
The middle estimate follows from~\eqref{eq:pc-bit-cost} and includes
the smaller initialization costs.
Thus the large-degree branch takes $O(\log^* n)$ rounds and
$\widetilde O(n)$ total bits.
The later-stage guarantees hold conditional on any valid output
of the preceding stage, since their randomness is fresh.
A union bound over correctness and communication in the three stages
gives overall failure probability at most $6n^{-(c+10)}$.

\paragraph{Small degrees.}
Assume $1\le\Delta<C_\star\log^5 n$. The algorithms below use private
randomness; each vertex reads its private random bits from the portion of the
common tape indexed by its identifier. They assume that all vertices know
$\Delta$ and a polynomial bound on $n$~\cite[Section~2.1]{HNT21}, which holds
in our model.
If $\Delta\ge\log^{2+\delta}n$, run the randomized $(\Delta+1)$-coloring
algorithm of~\cite[Corollary~2]{HNT21}, which takes $O(\log^* n)$ $\CONGEST$
rounds on graphs with $\Delta=\Omega(\log^{2+\delta'}n)$, for any constant
$\delta'>0$. We apply it with $\delta'=\delta/2$; for all sufficiently large
$n$, $\log^{2+\delta}n$ exceeds any fixed constant multiple of
$\log^{2+\delta/2}n$.
Otherwise, run the randomized $(\Delta+1)$-coloring algorithm
of~\cite[Theorems~2 and~4]{HNT21}, which takes $O(\log^3\log n)$ $\CONGEST$
rounds.
Both algorithms succeed with the desired polynomial failure bound.
Let $R$ be the round bound of the selected algorithm, so that
$R=O(\log^* n)$ or $R=O(\log^3\log n)$.
Stop after a fixed round budget of order $R$; any vertex that
has not produced its color declares failure.
Each round transmits at most $O(|E|\log n)$ bits, and $|E|\le n\Delta/2$, so
this branch uses at most
\[
 O\!\left(n\Delta\log n\cdot R\right)
 \subseteq O\!\left(n(\log n)^6\log^3\log n\right)
 =\widetilde O(n)
\]
bits. The budget makes the round and communication upper bounds
hold even when the coloring routine fails.
All vertices choose the same branch from their common knowledge
of $n$ and $\Delta$.

Both branches therefore satisfy the claimed bounds and succeed
with probability at least $1-n^{-c}$, after absorbing the fixed
constants and finitely many small instances.
Since $\log^3\log n=o(\log n)$, the overall round bound is
sublogarithmic.
\end{proof}

\section*{AI Disclosure}
Discussions with ChatGPT Astra were helpful for this project. In particular, GPT-6 Astra assisted with parts of the proofs. In
Section~\ref{sec:preconditioning}, the coloring approach was proposed by the authors, and GPT-6 Astra was used, under the authors' direction, to prove the guarantees of its sparse implementation. It also proposed using sparsity estimates to find a leader of approximately minimum sparsity (Section~\ref{sec:pc-leaders}). GPT-6 Astra was further used to prove Lemma~\ref{lem:acd-membership} (Constructing membership lists) in Section~\ref{sec:acd-routing}.
GPT-6.3 Astra was used to review an initial draft of
the manuscript. It found two minor gaps in the proofs and proposed a simplification of the proof of the finishing theorem (Theorem~\ref{thm:fin-main}).
Claude Opus 5.5 was used, through detailed prompts from the authors, to write and revise the manuscript.
The authors take full responsibility for the content of the manuscript and for the correctness of its results.

\appendix
\section{Proof of the generalized Chernoff bound}
\label{app:pre-probability}

We restate and prove Lemma~\ref{lem:acd-chernoff} from
Section~\ref{sec:pre-probability}.

\begin{restatedchernoff}[Generalized Chernoff bound]
Let $X_1,\ldots,X_r\in\{0,1\}$, let $X=\sum_{i=1}^r X_i$, and let
$q\in[0,1]$.
\begin{enumerate}[label=(\roman*)]
  \item If, for every $i$ and every history of positive probability,
  \[
    \Prob[X_i=1\mid X_1=x_1,\ldots,X_{i-1}=x_{i-1}]\ge q,
  \]
  then, for every $\xi\in(0,1)$,
  \[
    \Prob[X\le(1-\xi)qr]\le \exp(-\xi^2qr/2).
  \]
  \item If, for every $i$ and every history of positive probability,
  \[
    \Prob[X_i=1\mid X_1=x_1,\ldots,X_{i-1}=x_{i-1}]\le q,
  \]
  then, for every $\xi>0$,
  \[
    \Prob[X\ge(1+\xi)qr]
       \le \exp\bigl(-\min\{\xi^2,\xi\}qr/3\bigr).
  \]
\end{enumerate}
\end{restatedchernoff}

\begin{proof}
Expose the variables in order and realize each conditional Bernoulli trial
using a fresh independent uniform random variable on $[0,1]$. Using the same
uniform variables to generate independent Bernoulli variables of parameter
$q$ gives coordinatewise domination in the appropriate direction.
Consequently, $X$ stochastically dominates a $\operatorname{Bin}(r,q)$
variable in~(i), and is stochastically dominated by one in~(ii). The usual
binomial Chernoff bounds give the stated inequalities.
\end{proof}

\section{Correctness of the almost-clique decomposition}
\label{app:acd-correctness}

We prove the correctness claim of Theorem~\ref{thm:acd-main}.
The analysis follows Algorithm~\ref{alg:acd} from vertex sampling
through verification. The argument through label adoption adapts
Section~9.1 of~\cite{HKMT21}.

\subsection{Vertex sampling}

The following vertex-sampling bound extends Lemma~A.2 of~\cite{HKMT21}
with an additive estimate for sets of size at most $\Delta$.

\begin{lemma}[Concentration under vertex sampling]
\label{lem:acd-sampling}
Let $S\subseteq V$ be obtained by including each vertex independently with
probability $q$. For every fixed set $T\subseteq V$ and $\gamma\in(0,1)$,
\begin{equation}
 \Prob\bigl[\bigl||T\cap S|-q|T|\bigr|>\gamma q|T|\bigr]
    \le 2\exp(-\gamma^2q|T|/3).
 \label{eq:acd-multiplicative}
\end{equation}
In particular, if $|T|=\alpha\Delta$ and
$\gamma^2\alpha q\Delta\ge 3\ln(2n^c)$, then
\[
 (1-\gamma)q\alpha\Delta\le |T\cap S|
                  \le(1+\gamma)q\alpha\Delta
\]
with probability at least $1-n^{-c}$.
Moreover, for every fixed $T$ with $|T|\le\Delta$,
\begin{equation}
 \Prob\bigl[\bigl||T\cap S|-q|T|\bigr|>\gamma q\Delta\bigr]
    \le 2\exp(-\gamma^2q\Delta/3).
 \label{eq:acd-additive}
\end{equation}
Both conclusions can be made simultaneous over any predetermined
polynomial-size family of sets by increasing the constant in the
logarithmic lower bound.
\end{lemma}

\begin{proof}
The variable $Y=|T\cap S|$ is a sum of independent Bernoulli variables with
mean $\mu=q|T|$. Applying Lemma~\ref{lem:acd-chernoff} to both tails proves
\eqref{eq:acd-multiplicative}. If $|T|=\alpha\Delta$ and
$\gamma^2\alpha q\Delta\ge3\ln(2n^c)$, its right-hand side is at
most $2e^{-\ln(2n^c)}=n^{-c}$, proving the stated high-probability
consequence.
For~\eqref{eq:acd-additive}, put $t=\gamma q\Delta$ and note that
$\mu\le q\Delta$. If $\mu=0$, there is nothing to prove. Otherwise, the
upper-tail exponent is at least
\[
 \frac13\min\{t^2/\mu,t\}\ge\frac{\gamma^2q\Delta}{3}.
\]
If $t\ge\mu$, the strict lower-tail event is impossible; otherwise its
probability is at most
$\exp(-t^2/(2\mu))\le\exp(-\gamma^2q\Delta/2)$.
A union bound proves the simultaneous statement.
\end{proof}

To apply this bound to Algorithm~\ref{alg:acd}, fix the following
family of sets determined by the input graph:
\begin{align*}
 \mathcal T=\{&N(x),\ N(x)\cap N(y),\ R_{\psi/2}(x),\ R_{4\psi}(x),\\
              &R_{\psi/4}(x)\cap N(y),\
               R_{\psi/4}(x)\cap N(y)\cap N(z):x,y,z\in V\}.
\end{align*}
It has $O(n^3)$ sets, each of size at most $\Delta$. By
Lemma~\ref{lem:acd-sampling} and~\eqref{eq:acd-scales}, with high
probability the event
\begin{equation}
 \mathcal E_S:\qquad
 \bigl||T\cap S|-p|T|\bigr|\le\psi \bar{d}
       \quad\text{for every }T\in\mathcal T
 \label{eq:acd-good-sampling}
\end{equation}
holds. In particular,
\begin{equation}
 d_S(x)\le(1+\psi)\bar{d}\qquad\text{for every }x\in V.
 \label{eq:acd-sampled-degree}
\end{equation}
This simultaneous event permits later choices of vertices based on the
random execution: concentration has already been established for every
possible choice of their indices.

\subsection{Friendship and density detection}

\begin{lemma}[Detection of sampled friend edges]
\label{lem:acd-friends}
With high probability, every $\psi$-friend edge with both endpoints in
$S$ belongs to $F$, and every edge of $F$ is a $4\psi$-friend edge.
\end{lemma}

\begin{proof}
Condition on any sampled set $S$ satisfying $\mathcal E_S$, and fix
distinct $u,v\in S$. For every $x\in N(u)\cap N(v)$, we have $d_S(x)>0$
and, by~\eqref{eq:acd-sampled-degree}, $q_x=d_S(x)/(2\bar{d})$. Therefore
\[
 \Prob[x\text{ sends }\ID(u)\text{ to }v\mid S]
     =\frac{1}{d_S(x)}\frac{d_S(x)}{2\bar{d}}=\frac{1}{2\bar{d}}.
\]
These events are independent over the distinct common neighbors $x$.
Thus the number $X_{u\to v}$ of copies received by $v$ has mean
\[
 \mu_{u,v}=\E[X_{u\to v}\mid S]
          =\frac{|N(u)\cap N(v)|}{2\bar{d}}.
\]
If $u,v$ are $\psi$-friends, then
$\mu_{u,v}\ge(1-\psi)/(2p)$, whereas the detection threshold is
$(1-2\psi)/(2p)$. The lower-tail bound gives
\[
 \Prob[X_{u\to v}<\tau_{\mathrm{sim}}\mid S]
       \le\exp\bigl(-\psi^2/(4p)\bigr),
\]
using $\mu_{u,v}\le1/(2p)$ and
$\mu_{u,v}-\tau_{\mathrm{sim}}\ge\psi/(2p)$.

If $u,v$ are not $4\psi$-similar, then
$\mu_{u,v}<(1-4\psi)/(2p)$ and
$\tau_{\mathrm{sim}}-\mu_{u,v}>\psi/p$.
If $\mu_{u,v}=0$, the test cannot succeed. Otherwise, writing
$t=\tau_{\mathrm{sim}}-\mu_{u,v}$, the upper-tail bound gives
\[
 \Prob[X_{u\to v}\ge\tau_{\mathrm{sim}}\mid S]
 \le\exp\!\left(-\frac13\min\{t^2/\mu_{u,v},t\}\right)
 \le\exp\bigl(-2\psi^2/(3p)\bigr).
\]
The same estimate holds in the other direction. Since
$\psi^2/p\ge C_{\mathrm{dec}}\log n$, a union bound over all ordered adjacent pairs,
together with the probability of $\mathcal E_S$, proves both claims.
\end{proof}

For the remainder of the structural argument, assume $\mathcal E_S$ and
the conclusions of Lemma~\ref{lem:acd-friends}. Under these events, the
following statements hold deterministically.

\begin{lemma}[Detection of dense sampled vertices]
\label{lem:acd-dense}
Every $\psi/2$-dense vertex in $S$ belongs to $\Sd$.
Every vertex of $\Sd$ is $4\psi$-dense.
\end{lemma}

\begin{proof}
If $v\in S$ is $\psi/2$-dense, all edges from $v$ to
$R_{\psi/2}(v)\cap S$ belong to $F$, by
Lemma~\ref{lem:acd-friends}. Moreover,
\[
 |R_{\psi/2}(v)\cap S|
 \ge p|R_{\psi/2}(v)|-\psi \bar{d}
 \ge(1-3\psi/2)\bar{d}>(1-2\psi)\bar{d}.
\]
Thus $v\in\Sd$.
Conversely, if $v$ is not $4\psi$-dense, then
$|R_{4\psi}(v)|<(1-4\psi)\Delta$. Every $F$-neighbor of $v$ belongs
to $R_{4\psi}(v)\cap S$, and hence
\[
 \deg_F(v)\le |R_{4\psi}(v)\cap S|
 \le p|R_{4\psi}(v)|+\psi \bar{d}
 <(1-3\psi)\bar{d}<(1-2\psi)\bar{d}.
\]
Therefore $v\notin\Sd$.
\end{proof}

\subsection{Label proposals and adoption}

Before analyzing label agreement, observe that each vertex receives at
most $(1+\psi)\bar{d}$ proposals, by~\eqref{eq:acd-sampled-degree}. Since
\begin{equation}
 2(1-11\psi)\bar{d}>(1+\psi)\bar{d}
 \label{eq:acd-unique-label}
\end{equation}
for $\psi<1/80$, at most one label can meet its adoption threshold.

\begin{lemma}[Agreement around a dense vertex]
\label{lem:acd-agreement}
If $v$ is $\psi/4$-dense, then every vertex of
$R_{\psi/4}(v)\cup\{v\}$ adopts the same provisional label.
\end{lemma}

\begin{proof}
Write $R=R_{\psi/4}(v)$ and fix $v'\in R$. Define
\[
 R'=R\cap N(v'),\qquad T=R'\cap S.
\]
Because $R\subseteq N(v)$, $|R|\ge(1-\psi/4)\Delta$, and $v'$ is
a $\psi/4$-friend of $v$, we have
\begin{equation}
 |R'|\ge(1-\psi/2)\Delta.
 \label{eq:acd-Rprime}
\end{equation}
Every vertex of $R$ is $\psi/2$-dense by
Lemma~\ref{lem:acd-dense-friends}, so $R\cap S\subseteq\Sd$ by
Lemma~\ref{lem:acd-dense}. In particular, $T\subseteq\Sd$.

For every $z\in R$, intersecting $R'\subseteq N(v)$ with
$N(z)\cap N(v)$ gives
\[
 |N(z)\cap R'|\ge(1-3\psi/4)\Delta\ge(1-\psi)\Delta.
\]
The relevant triple intersections belong to $\mathcal T$; consequently,
\begin{equation}
 |N(z)\cap T|\ge(1-2\psi)\bar{d}.
 \label{eq:acd-neighbors-in-T}
\end{equation}
Also, $|T|\ge(1-3\psi/2)\bar{d}>0$. Adjacent vertices of $R$ are
$\psi/2$-friends by Lemma~\ref{lem:acd-dense-friends}; if sampled,
their edges are in $F$. Thus every $z\in T$ has a neighbor in $T$ in
the graph $H$, and $N_H(T):=\bigcup_{z\in T}N_H(z)$ is nonempty.

Let $u$ have minimum ID in $N_H(T)$, and choose
$z\in T\cap N_H(u)$. Since $\{u,z\}\in F$, the vertices $u,z$ are
$4\psi$-friends. Sampling concentration therefore gives
\[
 |N(z)\cap N(u)\cap S|\ge(1-5\psi)\bar{d}.
\]
Together with~\eqref{eq:acd-neighbors-in-T} and
$|N(z)\cap S|\le(1+\psi)\bar{d}$, this implies
\begin{align*}
 |N(u)\cap T|
 &\ge |N(z)\cap N(u)\cap T|\\
 &\ge |N(z)\cap N(u)\cap S|+|N(z)\cap T|-|N(z)\cap S|\\
 &\ge(1-8\psi)\bar{d}.
\end{align*}
Because $u\in\Sd$, it has more than $(1-2\psi)\bar{d}$ $F$-neighbors, all
in $N(u)\cap S$, which has size at most $(1+\psi)\bar{d}$. Hence fewer
than $3\psi \bar{d}$ sampled neighbors of $u$ fail to be $F$-neighbors. It follows that
\[
 |X|\ge(1-11\psi)\bar{d},
 \qquad X:=T\cap N_H(u).
\]
For each $x\in X$, every $H$-neighbor of $x$ lies in $N_H(T)$.
The minimality of $u$ therefore implies $b(x)=u$. Since
$X\subseteq N(v)\cap N(v')$, both $v$ and $v'$ receive at least
$(1-11\psi)\bar{d}$ copies of $u$ and adopt $u$.
This holds for every $v'\in R$; uniqueness of the eligible label at $v$,
from~\eqref{eq:acd-unique-label}, makes all these labels identical.
\end{proof}

\begin{lemma}[Similarity to the label holder]
\label{lem:acd-leader}
Every nonempty provisional class $D_w$ contains its label holder $w$.
For every $v\in D_w$,
\[
 |N(v)\cap N(w)|\ge(1-13\psi)\Delta.
\]
\end{lemma}

\begin{proof}
Every vertex that proposes $w$ is a sampled neighbor of $w$.
If $v$ adopts $w$, at least $(1-11\psi)\bar{d}$ such vertices also neighbor
$v$. Therefore
\[
|N(v)\cap N(w)\cap S|\ge(1-11\psi)\bar{d}.
\]
All these proposers also send $w$ to $w$ itself. Hence $w$ is eligible
to adopt its own label, and uniqueness from~\eqref{eq:acd-unique-label}
implies $w\in D_w$.
If $|N(v)\cap N(w)|<(1-13\psi)\Delta$, the sampling event gives
\[
 |N(v)\cap N(w)\cap S|
 \le p|N(v)\cap N(w)|+\psi \bar{d}
 <(1-12\psi)\bar{d},
\]
a contradiction. The argument also applies when $v=w$.
\end{proof}

\subsection{Verification and reporting}

\begin{lemma}[Correctness of verification]
\label{lem:acd-verification}
The verification phase has the following properties:
\begin{enumerate}[label=(\roman*)]
 \item Every provisional class containing a $\psi/4$-dense vertex is accepted.
 \item Every accepted class $D_w$ satisfies
 \[
 (1-27\psi)\Delta\le |D_w|\le(1+27\psi)\Delta
 \quad\text{and}\quad
 |N(v)\cap D_w|\ge(1-27\psi)\Delta\quad(v\in D_w).
 \]
\end{enumerate}
\end{lemma}

\begin{proof}
First, the counts used by the verification are exact. Each vertex of $D_w$
sends one unit to exactly one relay $r(v)$ with $b(r(v))=w$. Every relay
combines only counts for its own proposed label and forwards their sum to
that label holder. Thus $w$ obtains exactly $|D_w|$. Its subsequent
neighbor queries count exactly $|N(w)\cap D_w|$, because the provisional
labels remain fixed until verification is complete.

We record a size bound valid for every nonempty provisional class. By
Lemma~\ref{lem:acd-leader} and double counting adjacency incidences,
\begin{align*}
 |D_w|(1-13\psi)\Delta
 &\le\sum_{v\in D_w}|N(v)\cap N(w)|\\
 &=\sum_{x\in N(w)}|N(x)\cap D_w|\le |N(w)|\Delta\le\Delta^2.
\end{align*}
Therefore
\begin{equation}
 |D_w|\le\frac{\Delta}{1-13\psi}\le(1+25\psi)\Delta,
 \label{eq:acd-size-upper}
\end{equation}
where the last inequality holds for $\psi<1/80$.
This argument does not assume $N(w)\subseteq D_w$ or $w\in D_w$.

For~(i), let $u\in D_w$ be $\psi/4$-dense and put
$R=R_{\psi/4}(u)$. Lemma~\ref{lem:acd-agreement} gives $R\subseteq D_w$,
and hence
\[
 |D_w|\ge |R|\ge(1-\psi/4)\Delta>(1-\psi)\Delta.
\]
Together with~\eqref{eq:acd-size-upper}, this shows that $D_w$ passes
the size test. Also, $R\subseteq N(u)$ and
Lemma~\ref{lem:acd-leader} imply
\begin{align*}
 |N(w)\cap D_w|
 &\ge |N(w)\cap R|\\
 &\ge |N(w)\cap N(u)|+|R|-|N(u)|\\
 &\ge(1-13\psi-\psi/4)\Delta
 \ge(1-14\psi)\Delta.
\end{align*}
Thus the class also passes the label holder's degree test.

For~(ii), an accepted class passes both explicit tests, so
\[
 (1-\psi)\Delta\le |D_w|\le(1+27\psi)\Delta,
 \qquad |N(w)\cap D_w|\ge(1-14\psi)\Delta.
\]
For any $v\in D_w$, Lemma~\ref{lem:acd-leader} and $|N(w)|\le\Delta$
give $|N(w)\setminus N(v)|\le13\psi\Delta$. Consequently,
\begin{align*}
 |N(v)\cap D_w|
 &\ge |N(w)\cap D_w|-|N(w)\setminus N(v)|\\
 &\ge(1-14\psi)\Delta-13\psi\Delta
  =(1-27\psi)\Delta.
\end{align*}
The size lower bound $(1-27\psi)\Delta$ follows from the stronger
explicit check $(1-\psi)\Delta$.
\end{proof}

\begin{proof}[Correctness part of Theorem~\ref{thm:acd-main}]
Every vertex adopts at most one provisional label, and the accepted
classes together with the remaining vertices form a partition. By
Lemma~\ref{lem:acd-agreement}, every $\psi/4$-dense vertex adopts a
label, and Lemma~\ref{lem:acd-verification}(i) shows that its class is
accepted. Thus $\Vs$ contains no $\theta$-dense vertex for
$\theta=\psi/4$.
The remaining ACD properties follow from
Lemma~\ref{lem:acd-verification}(ii) with
$\alpha=27\psi$.
The reporting phase gives every vertex its final status and label.

All structural conclusions above follow on the intersection of
$\mathcal E_S$ and the friend-detection event. There are $O(n^3)$ sampling
events and $O(n^2)$ directed detection events, whose failure probabilities
are bounded by $2e^{-\psi^2\bar{d}/3}$ and $e^{-\psi^2/(4p)}$, respectively.
Choosing $C_{\mathrm{dec}}$ in~\eqref{eq:acd-scales} sufficiently large as a function of
$c$ makes their total failure probability at most $\tfrac12 n^{-c}$.
Section~\ref{sec:acd-messages} bounds the probability of exceeding the
communication budget by the remaining $\tfrac12 n^{-c}$.
\end{proof}

\section{Proofs for preconditioning}
\label{app:preconditioning}

\label{app:pc-ordered-trials} %

We restate and prove the two ordered-trial guarantees from
Section~\ref{sec:pc-slack}.

\begin{restatedpcprogress}[Constant progress for an ID-ordered color trial]
In a degree-plus-one list-coloring instance, perform one \textnormal{\textsc{OrderedColorTrial}}:
each participating vertex independently chooses a uniform available
color, retaining it if no participating neighbor with a larger ID
chose the same color.
There is a constant $\rho>0$ such that, for any set $X$ of at least
$K\log n$ participating vertices, fixed before the random choices of
this trial and all with available palettes of size at least $K\log n$,
at least $\rho|X|$ vertices of $X$ are colored with high probability.
Here $K$ is sufficiently large for the desired failure exponent.
\end{restatedpcprogress}

\begin{proof}
Fix the ideal history before the trial, so that the participating
vertices, their palettes, and $X$ are fixed. Write $C(v)$ for the
uniform color proposed by a participant $v$. These proposals are
independent. Let $L_v=|\Psi(v)|$, let $d_v$ be the participating
degree, and let $N^+(v)$ be the participating neighbors with larger
IDs. Put $m_v=|N^+(v)|$, so $m_v\le d_v<L_v$.
We first show that many colors usually remain unblocked at each
vertex, and then convert this into progress over the whole set $X$.

\smallskip\noindent
\emph{Expected number of unblocked colors.}
For $z\in\Psi(v)$, put
\[
 w_v(z)=\sum_{\substack{u\in N^+(v)\\z\in\Psi(u)}}\frac1{L_u}.
\]
Every $u\in N^+(v)$ has a participating neighbor, namely $v$, so
$L_u\ge2$. Independence and $1-x\ge e^{-2x}$ for $0\le x\le1/2$
give
\[
 \Prob[C(u)\ne z\text{ for every }u\in N^+(v)]
 =\prod_{\substack{u\in N^+(v)\\z\in\Psi(u)}}
                  \left(1-\frac1{L_u}\right)
 \ge e^{-2w_v(z)}.
\]
Also,
\[
 \sum_{z\in\Psi(v)}w_v(z)
 =\sum_{u\in N^+(v)}\frac{|\Psi(v)\cap\Psi(u)|}{L_u}
 \le m_v\le L_v.
\]
Let $Y_v$ count the colors in $\Psi(v)$ not proposed by any vertex
of $N^+(v)$. Linearity of expectation and Jensen's inequality for
the convex function $x\mapsto e^{-2x}$ imply
\[
 \E[Y_v]\ge\sum_{z\in\Psi(v)}e^{-2w_v(z)} %
 \ge L_v\exp\!\left(-\frac2{L_v}\sum_{z\in\Psi(v)}w_v(z)\right)
 \ge L_v e^{-2}.
\]

\smallskip\noindent
\emph{Concentration at a single vertex.}
We apply the bounded-differences inequality of
Lemma~\ref{lem:pre-bounded-differences}.
The individual indicators whose sum defines $Y_v$ need not be
independent; the independent inputs here are the neighbors' proposals.

For $Y_v$, each sensitivity bound is $a_j=1$. To see this precisely,
fix the proposals of all vertices in $N^+(v)$ except one vertex $u$,
and let $T\subseteq\Psi(v)$ be the colors not blocked by those fixed
proposals. As a function of $C(u)$ alone,
\[
 Y_v=|T|-\mathbf 1_{\{C(u)\in T\}}.
\]
Changing $C(u)$ therefore changes $Y_v$ by at most one. Equivalently,
unblocking the old color and blocking the new one have opposite
effects on the count, so their changes do not add to two.

Put $\rho_0=e^{-2}/2$. Since $\E[Y_v]\ge2\rho_0 L_v$, a value %
$Y_v<\rho_0 L_v$ is a downward deviation of at least $\rho_0 L_v$
from its mean. For $m_v\ge1$, the inequality with $t=\rho_0 L_v$
therefore yields
\[
 \Prob[Y_v<\rho_0 L_v]
 \le\exp\!\left(-\frac{2\rho_0^2L_v^2}{m_v}\right)
 \le e^{-2\rho_0^2L_v}=e^{-c_0L_v},
 \qquad c_0=2\rho_0^2=e^{-4}/2.
\]
If $m_v=0$, then $Y_v=L_v$ deterministically and the same probability
bound holds. Let $\mathcal B$ be the event that $Y_v<\rho_0 L_v$
for at least one $v\in X$, and put $L_{\min}=\min_{v\in X}L_v$.
A union bound, requiring no independence between different $Y_v$,
gives
\[
 \Prob[\mathcal B]\le |X|e^{-c_0L_{\min}}
                         \le n e^{-c_0L_{\min}}.
\]

\smallskip\noindent
\emph{From unblocked colors to many successful vertices.}
Successes at different vertices are not necessarily independent.
Expose first all proposals outside $X$, and order
$X=\{v_1,\ldots,v_r\}$ by decreasing ID. Reveal $C(v_j)$ at step
$j$. Let $\mathcal H_{j-1}$ denote the information revealed before
that step. Every proposal in $N^+(v_j)$ is then known, so
$Y_{v_j}$ is fixed by $\mathcal H_{j-1}$, whereas $C(v_j)$ remains
uniform on its palette. If $I_j$ is the indicator that $v_j$
retains its proposal, then
\[
 \Prob[I_j=1\mid\mathcal H_{j-1}]=Y_{v_j}/L_{v_j}.
\]
This is at least $\rho_0$ whenever $Y_{v_j}\ge\rho_0 L_{v_j}$.
To obtain a lower bound valid for \emph{every} exposure history,
define the analysis-only auxiliary indicator
\[
 Z_j=\begin{cases}
       I_j,&Y_{v_j}\ge\rho_0 L_{v_j},\\
       1,&Y_{v_j}<\rho_0 L_{v_j}.
     \end{cases}
\]
In either case $\Prob[Z_j=1\mid\mathcal H_{j-1}]\ge\rho_0$.
The same inequality holds when conditioning only on
$Z_1,\ldots,Z_{j-1}$, by averaging over the finer exposure history.
Lemma~\ref{lem:acd-chernoff}(i), with $q=\rho_0$ and $\xi=1/2$,
now gives
\[
 \Prob\left[\sum_{j=1}^r Z_j<\frac{\rho_0}{2}r\right]
 \le e^{-\rho_0 r/8}.
\]
On $\mathcal B^c$, all auxiliary indicators agree with the actual
success indicators. Consequently,
\[
 \left\{\sum_{j=1}^r I_j<\frac{\rho_0}{2}r\right\}
 \subseteq\mathcal B\ \cup\
        \left\{\sum_{j=1}^r Z_j<\frac{\rho_0}{2}r\right\},
\]
and hence
\[
 \Prob\left[\sum_{j=1}^r I_j<\frac{\rho_0}{2}|X|\right]
 \le n e^{-c_0L_{\min}}+e^{-\rho_0|X|/8}.
\]
We have not conditioned on $\mathcal B^c$: doing so could change the
distribution of unrevealed proposals. The auxiliary indicators and
the union bound avoid that issue.

Finally, $L_{\min},|X|\ge K\log n$. For desired failure probability
$n^{-c}$, it suffices to choose
\[
 K\ge\ln2\cdot\max\left\{\frac{c+2}{c_0},
                                    \frac{8(c+1)}{\rho_0}\right\}.
\]
Since $\log$ is base two, each term in the preceding probability
bound is then at most $n^{-(c+1)}$, and their sum is at most
$n^{-c}$ for $n\ge2$. Taking $\rho=\rho_0/2=e^{-2}/4$ proves the
progress assertion.
The retained coloring is proper because the smaller-ID endpoint of
a monochromatic proposed edge always rejects its proposal.
\end{proof}

\begin{restatedpchighslack}[Fast ordered trials with constant relative slack]
Suppose only vertices in a fixed set $W$ are to be colored.
For every initially uncolored $v\in W$, let $s_v$ be a fixed
analysis parameter such that
\[
 \sigma_W(v)\ge s_v\ge s_0,
 \qquad d_v\le C_{\mathrm{rel}}s_v,
 \qquad s_0\ge C_{\mathrm{fast}}\ell^2,
\]
where $d_v$ is its initial participating degree and
$C_{\mathrm{rel}}$ is a constant. For sufficiently large
$C_{\mathrm{fast}}$, there is an ideal procedure coloring all
uncolored vertices of $W$ with high probability in
$O(\log^* n)$ iterations. Each iteration offers at most
$k_{\max}=O(\ell)$ independent uniform available colors per vertex.
The schedule depends only on $n,C_{\mathrm{rel}}$, and the failure
exponent; vertices need not know $s_v$ or their current degrees.
\end{restatedpchighslack}

\begin{proof}
Use the fixed schedule from Section~\ref{sec:pc-slack}.
Effective slack is monotone during the call. In each of the first $r_0$
\textnormal{\textsc{OrderedColorTrial}} iterations, proceed as follows.
For each initially participating $w$, apply
Lemma~\ref{lem:pc-progress}, conditional on the past, to its current
participating neighborhood whenever that neighborhood has more than
$s_w/64$ vertices. All participating palettes have size at least
$s_0$, and $s_w/64$ exceeds the lemma's logarithmic threshold for
sufficiently large $C_{\mathrm{fast}}$.
A union bound gives the recurrence
\[
 d_{j+1}(w)\le\max\{s_w/64,(1-\rho)d_j(w)\}.
\]
The recurrence and $(1-\rho)^{r_0}C_{\mathrm{rel}}\le 1/64$ give
$d_v\le s_v/64$ for all remaining participants after $r_0$ iterations,
with high probability.

Each \textnormal{\textsc{OrderedMultiTrial}}$(k)$ preserves properness.
The smaller-ID endpoint of an edge cannot keep a color offered by
the larger-ID endpoint, and both choose from their available palettes.

Suppose $d_v\le s_v/b$ for every participant, with $b\ge64$, and
put $k=\lfloor b/2\rfloor$. Conditional on all higher-ID neighbors'
offers, at most $kd_v\le s_v/2$ colors are blocked. Thus
\begin{equation}
 \Prob[v\text{ fails}\mid\text{higher-ID offers}]
 \le\left(\frac{kd_v}{|\Psi(v)|}\right)^k\le2^{-k}.
 \label{eq:pc-ordered-failure}
\end{equation}
For a fixed current participating neighborhood $X$ of a vertex $w$,
first expose all offers outside $X$, and then those inside $X$ in
decreasing ID order. A vertex's failure indicator depends only on
its own offers and the already exposed higher-ID offers.
Equation~\eqref{eq:pc-ordered-failure} holds for every such exposure
history. Lemma~\ref{lem:acd-chernoff}(ii) consequently gives
\begin{equation}
 d'_w\le2\cdot2^{-k}d_w+h,
 \qquad h=C_h\ell,
 \label{eq:pc-fast-degree}
\end{equation}
simultaneously for all initially participating $w$, with high
probability, for a sufficiently large constant $C_h$. For example, %
 the additive upper-tail form applied at
$2\cdot2^{-k}d_w+h$ has exponent at least $h/3$.
We have not conditioned on the neighbors' eventual success.

In the fixed sequence from Section~\ref{sec:pc-slack}, every
nonfinal offer count is $\lfloor b_j/2\rfloor$ with $b_j\ge64$, so
\[
 \frac{2\cdot2^{-\lfloor b_j/2\rfloor}}{b_j}
 \le\frac1{2b_{j+1}}.
\]
Take $C_{\mathrm{fast}}$ large enough that $s_0\ge4hk_{\max}$.
Then $h\le s_w/(2b_{j+1})$, so~\eqref{eq:pc-fast-degree}
preserves the invariant $d_w\le s_w/b_{j+1}$.
The sequence reaches $2k_{\max}$ in $O(\log^* n)$ iterations.
One final \textnormal{\textsc{OrderedMultiTrial}}$(k_{\max})$
leaves any particular vertex uncolored with probability at most
$2^{-k_{\max}}$. A union bound completes the call.
\end{proof}

\section{Sampling bounds for colorful matchings}
\label{app:fin-matching}

We prove the sampling guarantees for the two cases of the
colorful-matching construction in Section~\ref{sec:fin-colorful}.
Fix the input partial coloring and residual clusters, a residual cluster
$C$, and the raw finishing lists of all vertices outside $C$, each of size at
most $L$. The admissible %
palettes $A(v)$ for $v\in C$ are fixed by~\eqref{eq:fin-pruning}.
The trials inside $C$ remain independent.

\subsection{High average anti-degree}
\label{app:fin-high}

In the high anti-degree routine, the conditioning is local to $C$. Before
phase $i$, in addition to the data fixed above, we expose only the sets
$P_{2,1}(v),\ldots,P_{2,i-1}(v)$ for $v\in C$ and the tentative matching $M$
that the ideal execution builds from them inside $C$. We call this the
\emph{local history} of $C$ before phase $i$. In particular, we do not
condition on matching decisions in other clusters, which may depend on the
finishing lists of vertices of $C$ through palette isolation, or on the
communication transcript. Under this conditioning, the admissible palettes
$A(v)$, $v\in C$, are fixed, and the sets $P_{2,i}(v)$, $v\in C$, retain
their original independent distribution.

\begin{lemma}[Progress in a singleton-proposal phase]
\label{lem:fin-high-progress}
Fix the local history of $C$ before a high anti-degree phase, with %
$F$ the anti-edges on unmatched vertices and $D$ the unused colors.
If $\operatorname{avail}_D(F)\ge\bar a_C\Delta^2/6$, then the phase
adds at least $\bar a_C/5000$ pairs except with probability at most
$B_{\mathrm H}e^{-b_{\mathrm H}\bar a_C}$ for absolute constants
$B_{\mathrm H},b_{\mathrm H}>0$.
\end{lemma}

\begin{proof}
Let $m=|C|$ and $p=1/(4\Delta)$. For each vertex, its proposal is
the unique color in its current sample if the sample has size one,
and is empty otherwise. The proposals are independent across
vertices, and the probability of proposing a particular color is
\[
 \pi=p(1-p)^\Delta\in
       \left[\frac{3}{16\Delta},\frac{1}{4\Delta}\right].
\]
The lower bound uses $(1-p)^\Delta\ge1-\Delta p$.

For $c'\in D$, let $Z_{c'}$ indicate that an anti-edge in $F$
has both endpoints proposing $c'$ and admitting $c'$ in their
palettes $A(\cdot)$. The phase adds exactly $Z=\sum_{c'\in D}Z_{c'}$
pairs. For a fixed color, the events that a specified admissible
anti-edge supplies the only two proposers of that color are disjoint
over the anti-edges. Each has probability
$\pi^2(1-\pi)^{m-2}$. Since $m\le(1+\varepsilon)\Delta\le2\Delta$,
we have $(1-\pi)^{m-2}\ge 1/2$. Consequently
\[
 \mu:=\E[Z] %
 \ge \pi^2(1-\pi)^{m-2}\operatorname{avail}_D(F)
 \ge \frac{9}{3072}\bar a_C
 \ge \frac{\bar a_C}{500}.
\]

Changing one proposal can destroy a witness for its old color and
create a witness for its new color. These changes have opposite
signs, so $Z$ changes by at most one. To certify $Z\ge j$, it
suffices to exhibit the two endpoint proposals of a witnessing
anti-edge for each of $j$ distinct colors. Thus $Z$ is
$1$-Lipschitz and $2$-certifiable in the independent vertex
proposals. Talagrand's inequality in the form of
\cite[Lemma~A.3]{FGHKN23} gives
$\Prob[Z<\mu/2]\le 4e^{-\Omega(\mu)}$ for sufficiently large
$\mu$. Since $\mu/2\ge\bar a_C/1000$, this proves the claim
for large $\bar a_C$. Increasing $B_{\mathrm H}$ covers the
remaining bounded values of $\bar a_C$.
\end{proof}

\subsection{Low average anti-degree}

\begin{lemma}[Maximal colorful matchings in the low anti-degree range]
\label{lem:fin-low-maximal}
Suppose $1/1000\le a=\bar a_C\le\beta$. For sufficiently large
$\gamma$ and $C_0$, with probability at least $1-n^{-(c+4)}$ every
maximal colorful matching in $\mathcal F_C$ has size at least
$K_{\mathrm{mat}}a$. The probability is conditional on the fixed
outside lists of size at most $L$.
\end{lemma}

\begin{proof}
Write $K=K_{\mathrm{mat}}$, $s=\gamma\beta$ and $p_*=s/\Delta$.
Choose $\gamma$ so that $\varepsilon s\ge1$. Since $a\le C_\beta\log n$
and $\Delta\ge C_0\log^4 n$, we may take $C_0$ large enough that
$as/\Delta\le\varepsilon$ and $p_*\le1$.

A maximal matching of size $t<Ka$ would leave no record avoiding both
its $2t$ endpoints and its $t$ colors. Fix prospective sets
$W\subseteq C$ and $D\subseteq Q$ of these sizes before exposing the
internal $P_{2,*}$ trials. For each $z\in Q\setminus D$, let $r_z$ count
the anti-edges outside $W$ whose endpoints both admit $z$ in their
full palettes $A(\cdot)$. Equation~\eqref{eq:fin-residual-availability}
gives $\sum_{z\notin D}r_z\ge a\Delta^2/6$.

Let $X_z$ count the $r_z$ anti-edges with both endpoints sampling $z$,
and put $\mu_z=r_zp_*^2$. Disjoint pairs of anti-edges give independent
indicators. Each anti-edge meets at most $4\varepsilon\Delta$ others,
and the probability that two intersecting anti-edges both sample $z$
at all their endpoints is $p_*^3$. Hence
\[
 \E[X_z^2]\le \mu_z^2+\mu_z+4\varepsilon\Delta r_zp_*^3
             =\mu_z^2+(1+4\varepsilon s)\mu_z.
\]
Since $r_z\le |C|a/2\le a\Delta$, we have
$\mu_z\le as^2/\Delta\le\varepsilon s$. For $\mu_z>0$,
Cauchy--Schwarz gives
\[
 \Prob[X_z>0]\ge\frac{\mu_z^2}{\E[X_z^2]}
 \ge\frac{\mu_z}{1+4\varepsilon s+\mu_z}
 \ge\frac{\mu_z}{6\varepsilon s}.
\]
The last lower bound also holds when $\mu_z=0$.
The $X_z$ use independent trials for distinct colors. The probability
that no record avoids $W$ and $D$ is therefore at most
\[
 \prod_{z\notin D}\bigl(1-\Prob[X_z>0]\bigr)
 \le \exp\!\left(-\frac{p_*^2\sum_{z\notin D} r_z}{6\varepsilon s}\right)
 \le e^{-as/(36\varepsilon)}.
\]
There are at most $n^{3t}$ choices of $W,D$ for each $t$ and at most
$n$ feasible values of $t$. A union bound gives
$n^{1+3Ka}e^{-as/(36\varepsilon)}$. Choose $\gamma$ large enough that
$s/(36\varepsilon)\ge (3K+1000(c+5))\ln n$ and then choose $C_0$ as
above. Since $a\ge1/1000$, the bound is at most $n^{-(c+4)}$.
\end{proof}

\end{document}